\documentclass[10pt]{article}
\usepackage[T1]{fontenc}
\usepackage{lmodern}
\usepackage[a4paper,textwidth=151mm,textheight=237mm,centering]{geometry}
\usepackage{amsmath,amssymb,amsthm,mathtools,mathrsfs}
\usepackage{microtype,booktabs,enumitem,graphicx,adjustbox}
\usepackage{xcolor,tikz}
\usetikzlibrary{arrows.meta,calc,decorations.markings}
\definecolor{ink}{HTML}{183C55}
\definecolor{link}{HTML}{146577}
\usepackage[hidelinks,pdfencoding=auto,psdextra]{hyperref}
\usepackage{bookmark}
\hypersetup{pdftitle={An Alternative Proof of Bartnik’s Cosmological Splitting Conjecture via Busemann Functions and Center Manifolds},pdfauthor={Rong-Zhen Guo, Bao-Zong Wang, Kai Liu},pdfkeywords={Lorentzian splitting, Busemann functions, center manifolds}}
\allowdisplaybreaks[2]
\setlist{leftmargin=2em,itemsep=2pt,parsep=0pt}
\bookmarksetup{depth=2}
\numberwithin{equation}{section}
\newtheorem{theorem}{Theorem}[section]
\newtheorem{lemma}[theorem]{Lemma}
\newtheorem{prop}[theorem]{Proposition}

\makeatletter
\renewcommand\paragraph{\@startsection{paragraph}{4}{\z@}{2.6ex plus .5ex minus .2ex}{-1em}{\normalfont\normalsize\itshape}}
\makeatother
\newcommand{\R}{\mathbb R}
\newcommand{\Ric}{\operatorname{Ric}}
\newcommand{\tr}{\operatorname{tr}}
\newcommand{\Div}{\operatorname{div}}
\newcommand{\supp}{\operatorname{supp}}
\newcommand{\esssup}{\operatorname*{ess\,sup}}
\newcommand{\Qtm}{Q_{\mathrm{tm}}}
\newcommand{\Qsp}{Q_{\mathrm{sp}}}
\newcommand{\Um}{\mathscr{U}}
\newcommand{\Fm}{\mathscr{F}}
\newcommand{\Uh}{\widehat{\mathscr{U}}}
\newcommand{\Fh}{\widehat{\mathscr{F}}}
\newcommand{\cD}{\mathcal D}
\newcommand{\cN}{\mathcal N}
\newcommand{\cE}{\mathcal E}
\newcommand{\cJ}{\mathcal J}
\newcommand{\norm}[1]{\left\|#1\right\|}
\newcommand{\dd}{\,\mathrm d}
\newcommand{\eps}{\varepsilon}

\title{\Large An Alternative Proof of Bartnik's Cosmological Splitting Conjecture\\
via Busemann Functions and Center Manifolds}
\author{Rong-Zhen Guo\textsuperscript{\(\dagger,*\)}\qquad
        Bao-Zong Wang\textsuperscript{\(\dagger\)}\qquad
        Kai Liu}
\date{}
\begin{document}
\maketitle
\begingroup
\renewcommand{\thefootnote}{\fnsymbol{footnote}}
\footnotetext[2]{Rong-Zhen Guo and Bao-Zong Wang contributed equally to this work.}
\footnotetext[1]{Corresponding author. Email: \href{mailto:grzgrqc@gmail.com}{\texttt{grzgrqc@gmail.com}}}
\endgroup
\begin{abstract}
We give an alternative proof of Bartnik's cosmological splitting conjecture. A globally hyperbolic spacetime with a compact Cauchy hypersurface and nonnegative timelike Ricci curvature splits isometrically as $(\R\times\Sigma,-dt^2+h_\Sigma)$ if it is timelike geodesically complete in both time directions. The difficulty in constructing a timelike line is that a limit of maximizing timelike segments may be null. We first obtain a future timelike ray from each point of a minimal terminal indecomposable past set $P$. To determine which of these rays can be extended to the past as a line, we fix a ray generating $P$ and compare its Busemann function $b$ with the joint upper limit $A$ of normalized distances from points receding to the past. We prove that $A-b$ has a finite supremum on $P$ and attains it. To bound the supremum, we compare the two distances on an early Cauchy hypersurface. When the principal eigenvalue of the stability operator of a cut of the horizon vanishes, a center manifold reduction furnishes a foliation on which the divergent terms in the two estimates cancel. To prove attainment, we make a second comparison on a timelike tube through a slightly later cut. If the principal eigenvalue there vanishes, we apply the same reduction to the expansion equation on the tube and construct strict barriers on finite cylinders. The construction allows the squared velocity of the reduced trajectory to vanish to infinite order as a function of position. We give the proof first in four spacetime dimensions, extend it to all dimensions $n\ge3$, and deduce the two-dimensional case by taking a product with a flat torus.

\medskip
\noindent\emph{Keywords.} Lorentzian splitting, Busemann functions, marginally outer trapped surfaces, center manifolds.

\smallskip
\noindent\emph{2020 Mathematics Subject Classification.} 53C50, 53C24, 35B50.
\end{abstract}

\clearpage
\begingroup
\small
\tableofcontents
\endgroup
\clearpage

\section{Introduction}\label{sec:plan}
\subsection{The splitting problem}

Consider a spatially compact, globally hyperbolic spacetime satisfying the timelike convergence condition. By the Hawking singularity theorem, if a smooth spacelike Cauchy hypersurface has everywhere positive or everywhere negative mean curvature, the spacetime must be timelike geodesically incomplete~\cite{HE,Wald}. Thus, by requiring all timelike geodesics to be complete both to the past and to the future, we rule out this form of overall expansion or contraction. How much more does completeness tell us about the geometry of the spacetime?

In 1988 Bartnik~\cite{Bartnik} conjectured that under these conditions the spacetime must split isometrically as the product of a timelike line and a compact Riemannian manifold. Global hyperbolicity alone gives a topological product~\cite{Geroch70}, and one can choose a smooth time function for which the metric takes an orthogonal form~\cite{BS}. In general, the spatial metric in such a decomposition may still depend on time. Bartnik's conjecture asserts that one can always find a family of timelike geodesics, all orthogonal to the same initial Cauchy hypersurface, such that the spatial metric is independent of time when proper time along these geodesics is used as the time coordinate.

Our main result is the following.

\begin{theorem}[Four-dimensional splitting]\label{thm:main}
Let $(M,g)$ be a smooth, connected, time-oriented Lorentzian four-manifold without boundary. Suppose that
\begin{enumerate}[label=\textup{(\roman*)}]
\item $M$ is globally hyperbolic and has a compact Cauchy hypersurface,
\item $\Ric_g(X,X)\ge0$ for every timelike vector $X$ \textup{(}the timelike convergence condition\textup{)}, and
\item every timelike geodesic is complete in both time directions.
\end{enumerate}
Then there exist a smooth, compact, connected Riemannian three-manifold $(\Sigma,h_\Sigma)$ without boundary and a time-orientation-preserving diffeomorphism $\Phi:\R\times\Sigma\to M$ such that
\[
\Phi^*g=-dt^2+h_\Sigma.
\]
\end{theorem}

We first prove the theorem in four spacetime dimensions. In Section~\ref{sec:dimensions} we explain how the proof extends to other dimensions.\footnote{For work on the splitting problem under assumptions of conformal symmetry, see~\cite{CFH}. For an approach using low regularity, see~\cite{FHS25}.}

Our opening observation about the Hawking singularity theorem suggests one way of proving the conjecture. Suppose we could find a compact Cauchy hypersurface of constant mean curvature. Timelike geodesic completeness would force this constant to be zero. We would then have a maximal Cauchy hypersurface, and the desired splitting would follow from the theory of maximal hypersurfaces~\cite{Bartnik,Galloway84}.

The problem would thus be to prove the existence of a Cauchy hypersurface of constant mean curvature. Despite the extensive existence and regularity theory for such hypersurfaces~\cite{Bartnik88Acta,Gerhardt83}, it is difficult to establish existence directly under the hypotheses of Theorem~\ref{thm:main}. Indeed, Bartnik~\cite{Bartnik} gave examples showing that if timelike geodesic completeness is dropped, a spatially compact spacetime satisfying the timelike convergence condition need not admit any Cauchy hypersurface of constant mean curvature. For further results and a survey, see~\cite{GSurvey,GLing}.

There is another way to obtain the splitting. It suffices to find a single geodesic with a particular maximizing property.

An inextendible timelike geodesic is called a \emph{timelike line} if it maximizes proper time between each pair of its points. The Lorentzian splitting theorem states that, under the hypotheses of Theorem~\ref{thm:main}, the existence of one timelike line implies the isometric splitting of the entire spacetime. The origins of this theorem go back to the Riemannian splitting theorem of Cheeger and Gromoll~\cite{CG} and a question of Yau~\cite{Yau82}. For its development see~\cite{BEE,Eschenburg,Galloway84,Galloway89,Newman}. We use the formulation of Galloway and Vega~\cite{GV}.

We shall follow this second approach. This leaves us with one question. \emph{Do the three hypotheses of Theorem~\ref{thm:main} suffice to guarantee the existence of a timelike line?}

\subsection{The difficulty in constructing a timelike line}

A natural way to look for a timelike line is to take a limit of maximizing timelike geodesic segments. Choose a timelike curve inextendible in both directions and two sequences of points on it, one receding to the past and the other to the future. Global hyperbolicity gives a timelike geodesic segment maximizing proper time between each corresponding pair of points. Fix a compact spacelike Cauchy hypersurface $S$. Once the endpoints lie on opposite sides of $S$, each segment meets $S$ exactly once. By compactness, a subsequence of the points of intersection converges to some $x\in S$.

What happens to the tangent vectors at these points? Even at a single point the set of future-directed unit timelike vectors is noncompact. We can use a Cauchy temporal function $\tau$ as parameter, so that the tangent $V$ satisfies $d\tau(V)=1$. After passage to a further subsequence the tangents then converge as well. With this normalization, however, a sequence of timelike vectors can converge to a nonzero null vector. Consequently, although the limiting geodesic still maximizes proper time between each pair of its points, it may be null.

We could exclude this possibility if we could show that the null geodesic must contain a pair of conjugate points. Indeed, a segment containing the pair would cease to maximize upon being extended slightly at both ends. The usual focusing arguments require additional hypotheses~\cite{HP}. For example, in ruling out particle horizons in spatially compact spacetimes, Gao and Wald~\cite{GW} used both null geodesic completeness and the null generic condition. Neither is assumed in Theorem~\ref{thm:main}. In fact, we shall have to deal with null geodesics lying entirely in a totally geodesic null hypersurface.

Let us return to the construction. As we let both endpoints recede, their positions determined where each segment crossed $S$. Suppose instead that we first fix a point $x$ and let only the future endpoint recede. Can we choose the endpoints so that the limiting geodesic from $x$ is timelike?

Let the endpoints recede along a future-inextendible timelike curve $\alpha$. For $x$ to be joined to these endpoints by timelike curves it must belong to $I^-(\alpha)$, the set of points from which some point of $\alpha$ can be reached by a future-directed timelike curve. Joining $x$ to the endpoints by maximizing segments and taking a subsequence, we obtain a future causal ray $\gamma$. How is its chronological past related to that of $\alpha$?

If $y\in I^-(\gamma)$, then $y$ chronologically precedes a point of $\gamma$. Since the chronological relation is open, $y$ also precedes the corresponding points on all sufficiently late segments and hence a point of $\alpha$. Thus
\[
I^-(\gamma)\subseteq I^-(\alpha).
\]
Observe that \emph{if equality holds, $\gamma$ must be timelike}. Indeed, since $x\in I^-(\alpha)$, we would have $x\in I^-(\gamma)$. A timelike curve would then join the initial point $x$ of the ray to a later point of the ray. If $\gamma$ were null, its length between the two points would be zero whereas that of the timelike curve would be positive, contradicting maximality.

This observation suggests choosing $\alpha$ so that its chronological past is as small as possible. In the causal boundary theory of Geroch, Kronheimer and Penrose~\cite{GKP}, the chronological past of a future-inextendible timelike curve is called a terminal indecomposable past set, or TIP. The chronological past of a future-inextendible causal curve is also a TIP. Garc\'ia-Heveling~\cite{GH} proved that in a spacetime with a compact Cauchy hypersurface every TIP contains a minimal TIP. Choose $\alpha$ so that $P=I^-(\alpha)$ is such a minimal set. Since $I^-(\gamma)$ is itself a TIP, the inclusion above must be an equality. We have thus obtained a future timelike ray from each point of $P$.

Why not reverse the time orientation and construct a past timelike ray as well? The time reverse of the argument does give a minimal terminal indecomposable future set $F$. If $P$ and $F$ intersect, Garc\'ia-Heveling~\cite{GH} has shown that the spacetime contains a timelike line. The difficulty is to ensure that the sets chosen from the two time directions have a point in common.

The proof of the splitting theorem by Minguzzi, Ohanyan and Takahashi~\cite{MOT} also turns on the intersection of two regions. Given a compact Cauchy hypersurface, let $U^+$ and $U^-$ be the regions on which the associated future and past Cauchy Busemann functions are finite, respectively. Minguzzi~\cite{Minguzzi} had shown that, under timelike completeness, a timelike line exists if these regions intersect. The three authors show that if the regions were disjoint, a suitable deformation of the cuts of the horizon $\partial U^+$ would yield a focal point along a lifted ray in a product spacetime, contradicting maximality~\cite{MOT}.

Do we need to establish such an intersection before we can find a timelike line? Minguzzi~\cite{Minguzzi} has also given a one-sided criterion involving the difference between the future Cauchy Busemann function and the signed Cauchy distance. We too shall start on the future side. Let us return to the minimal past set $P$ and ask whether one of the rays we have constructed is already the future half of a timelike line.

Timelike completeness allows us to extend each ray indefinitely to the past as a geodesic. What we do not know is whether the extension still maximizes proper time between a point before the initial point $x$ and a point after it. To find an $x$ for which it does, we shall use the geometry near $\partial P$ to compare two families of time separations. One is measured from points receding to the past to $x$, the other from $x$ to points receding to the future.

\emph{How can this comparison tell us which point the line should pass through?}

\subsection{Choosing a point on the line}

First consider two fixed points $p$ and $q$, with $q$ in the chronological future of $p$. Among timelike curves from $p$ to $q$ that pass through a prescribed point $x\in I^+(p)\cap I^-(q)$, the greatest possible proper time is
\[
d(p,x)+d(x,q),
\]
where $d$ denotes time separation. This sum is at most $d(p,q)$. If we are free to choose $x$, we can attain equality by taking any interior point of a maximizing geodesic from $p$ to $q$. Conversely, through every point at which the sum attains its maximum there passes a maximizing geodesic from $p$ to $q$.

This elementary observation suggests trying to select $x$ in the same way as $p$ and $q$ recede to the past and future. The difficulty is that both terms in the sum may tend to infinity even for fixed $x$. We are interested, however, in \emph{where} the sum attains its maximum. Subtracting a constant independent of $x$ from each term leaves the maximizing points unchanged.

Consider first the segment to the future. By the preceding construction we may fix a future timelike ray $\beta$, parametrized by proper time, with $I^-(\beta)=P$. Take $q=\beta(j)$. Since $\beta$ is a ray, the time separation from $\beta(0)$ to $\beta(j)$ is exactly $j$. We therefore compare the time separation from $x$ to $\beta(j)$ with $j$ and, with the usual sign convention, set
\[
b_j(x)=j-d(x,\beta(j)).
\]
In Section~\ref{sec:ray} we shall show that $b_j$ converges locally uniformly on $P$ to a finite function $b$, the Busemann function of $\beta$.

For the segment from the past, we have no past timelike ray to play the same role. All we need at this stage is a sequence of points receding to the past. On a sufficiently early Cauchy hypersurface $S$, choose the nonempty compact set $K_0\subset S\cap P$ described in Section~\ref{sec:bounds}. Starting at a fixed point of $K_0$, travel to the past along a fixed unit timelike geodesic for proper time $i$, and denote the point reached by $p_i$. We take as our reference the greatest proper time from $p_i$ to $K_0$ and put
\[
c_i=\max_{y\in K_0}d(p_i,y),\qquad
A_i(x)=d(p_i,x)-c_i.
\]
Since the point at which we started belongs to $K_0$, we have $c_i\ge i$. For $x$ chronologically between the two endpoints,
\[
\begin{aligned}
A_i(x)-b_j(x)
&=d(p_i,x)+d(x,\beta(j))\\
&\quad -(c_i+j).
\end{aligned}
\]
Thus the sum of the two proper times that we originally wished to maximize becomes, after normalization, the difference $A_i-b_j$.

We have no reason to expect $A_i$ to converge. Moreover, as $p_i$ recedes to the past, we want to allow the other endpoint of the segment to vary as well. We therefore take the joint upper limit
\[
A(x)=\limsup_{\substack{i\to\infty\\x'\to x}}A_i(x').
\]
At some points $A$ may equal $-\infty$. The function $b$ depends on the generating ray $\beta$, while $A$ depends on the sequence of past points and the normalization. Both definitions differ from the prescription for the Cauchy Busemann functions $b^\pm$ discussed above.

The conclusion for fixed endpoints need not carry over automatically to the limit. Suppose that $A-b$ attains a finite maximum at $x\in P$. Why must a timelike line pass through $x$?

First note a property of $b$. Let $y,x\in P$ with $x$ in the causal future of $y$, written $y\le x$. By the reverse triangle inequality,
\[
d(y,\beta(j))\ge d(y,x)+d(x,\beta(j))
\]
for all sufficiently large $j$. Letting $j\to\infty$, we obtain
\[
b(x)-b(y)\ge d(y,x).
\]
We shall also prove in Section~\ref{sec:ray} that from each $x\in P$ there is a future timelike ray along which equality holds between any two points. We call such a ray \emph{calibrated by $b$}.

Now approach $x$ from the past. Choose a subsequence and points $x_i\to x$ such that $A_i(x_i)\to A(x)$. Since $d(p_i,x_i)=c_i+A_i(x_i)\to\infty$, we can join $p_i$ to $x_i$ by maximizing timelike segments. Passing to a further subsequence, we obtain a past causal ray ending at $x$. Every point $y$ on this ray belongs to $P$, since $y\le x$ and $P$ is a past set. For corresponding points $y_i\to y$ on the approximating segments, additivity of proper time gives
\[
A_i(x_i)-A_i(y_i)=d(y_i,x_i).
\]
Since $A(y)\ge\limsup_i A_i(y_i)$, passage to the limit yields
\[
A(x)-A(y)\le d(y,x).
\]

Thus, from $y$ to $x$, the increase in $A$ is at most $d(y,x)$, whereas the increase in $b$ is at least $d(y,x)$. On the other hand, maximality of $A-b$ at $x$ gives
\[
A(x)-b(x)\ge A(y)-b(y).
\]
Combining the three inequalities, we find
\[
\boxed{
d(y,x)\le b(x)-b(y)
\le A(x)-A(y)\le d(y,x).
}
\]
Hence equality holds throughout.

Take any point $z$ on a future timelike ray from $x$ calibrated by $b$. We then have
\[
\begin{aligned}
d(y,z)
&\le b(z)-b(y)\\
&=d(y,x)+d(x,z)\\
&\le d(y,z).
\end{aligned}
\]
This is precisely the equality we sought at the beginning of this subsection. Joining the two rays at $x$ gives a curve that maximizes proper time between each pair of its points. Since it contains a timelike segment, it can have neither a corner at $x$ nor a null segment. It is therefore a timelike line.

It remains to show that $A-b$ has a finite supremum on $P$ and that the supremum is attained. In Section~\ref{sec:scale} we shall see that both questions can be settled on $S\cap P$. If $S\cap P$ were compact, upper semicontinuity would ensure that a finite supremum was attained there. But although $S$ is compact, $S\cap P$ need not be closed in $S$. As $x$ approaches $S\cap\partial P$, $b(x)$ tends to positive infinity and $A(x)$ may also become arbitrarily large. We must therefore determine how their difference behaves near this boundary.

\subsection{Behavior near the boundary of the past set}

If $A(x)-b(x)$ tended to negative infinity as $x$ approached the boundary from within $S\cap P$, both questions would be settled at once. We would only have to look for the maximum on a compact subset of $S\cap P$.

We shall encounter a situation, however, in which our upper bound for $A$ and our lower bound for $b$ tend to positive infinity at precisely the same rate. Subtracting the bounds gives a finite upper bound for $A-b$, but it leaves open the possibility that $A(x)-b(x)$ comes arbitrarily close to its supremum only as $x$ approaches the boundary. To settle the two questions in turn, we shall approach the same horizon from two different directions.

\paragraph{Approaching the horizon along a spacelike hypersurface.}
Let $\Gamma$ be a cut of $\partial P$ by $S$. We wish to choose a family of surfaces $\Gamma_r$ in $S\cap P$ approaching $\Gamma$ and to follow the maximum of $A_i$ and the minimum of $b$ on these same surfaces as $r\downarrow0$. We must first determine whether $\Gamma$ itself is smooth.

In general, the boundary of a past set is locally the graph of a Lipschitz function. A familiar way of using a curvature condition to obtain more information is to study the expansion of a congruence of null geodesics along the generators of the boundary. Both the classical null splitting theorem~\cite{Galloway} and Minguzzi's rigidity theorem for intersecting cosmological horizons~\cite{Minguzzi} use null geodesic completeness. Here we have only timelike geodesic completeness.

To see how timelike completeness can help, let $\gamma(s)$ be a timelike geodesic parametrized by proper time. In the product spacetime
\[
(M\times\mathbb R_z,\,g+dz^2)
\]
the curve $(\gamma(s),s)$ is a null geodesic with affine parameter $s$. Thus a maximizing timelike segment of large proper time gives us a long null segment.

We shall use two points of the same segment as vertices of light cones (Figure~\ref{fig:contact}). Why do we need two cones? By taking the vertex near the point of contact, we can control the second derivatives of the supporting hypersurface in a convex normal neighborhood. Moving the vertex to the midpoint of the segment leaves the tangent plane at contact unchanged. The Raychaudhuri equation now gives a one-sided bound on the expansion with error at most $3/D$. Here $D$ is the affine distance to the midpoint after normalizing the tangent at the point of contact, and tends to infinity with the length of the segment.

Combining the information from the two cones, we can apply a maximum principle to show that, under the hypotheses of Lemma~\ref{lem:contact}, if a past set and a future set are disjoint, their boundaries agree locally wherever they meet. We shall deduce in Section~\ref{sec:ray} that if $S$ is sufficiently early, every component of $\partial P$ meeting $S$ is a smooth totally geodesic null hypersurface (Proposition~\ref{prop:early}). In particular, $\Gamma$ is a smooth compact spacelike surface with zero expansion in the direction of the horizon generators.

We can now return to the comparison of distances. Set $\Gamma_0=\Gamma$ and fix an inner leaf $\Gamma_l\subset K_0$, so that $A_i\le0$ there. In Section~\ref{sec:scale} we shall show that, for a suitable choice of the family, we have for each fixed $0<r<l$
\[
\begin{aligned}
\limsup_{i\to\infty}\max_{\Gamma_r} A_i
&\le \int_r^l\frac{dt}{\sqrt{g_-(t)}},\\[6pt]
\min_{\Gamma_r} b
&\ge \min_{\Gamma_l} b
+\int_r^l\frac{dt}{\sqrt{g_+(t)}}.
\end{aligned}
\]
Here $g_-$ and $g_+$ are positive functions. We can now see why it is important to estimate the two quantities on the same leaves. Subtracting the estimates \emph{before} letting $r$ tend to zero gives
\[
-\min_{\Gamma_l} b+\int_r^l
\left(
\frac{1}{\sqrt{g_-(t)}}-
\frac{1}{\sqrt{g_+(t)}}
\right)dt
\]
as an upper bound for $\limsup_{i\to\infty}\max_{\Gamma_r}(A_i-b)$. Even if both original integrals diverge, we obtain a bound independent of $r$ provided the difference of the integrands is integrable near zero.

How can we choose the leaves so that the estimates agree to the required accuracy? Since the expansion vanishes on $\Gamma$, we first ask how it changes under a small deformation of $\Gamma$ within $S$. Its first variation is given by the stability operator $L$ of Andersson, Mars and Simon~\cite{AMS05,AMS}. We shall prove that its principal eigenvalue $\lambda$ is nonnegative (Lemma~\ref{lem:sign}).

If $\lambda>0$, deforming $\Gamma$ in the direction given by the positive principal eigenfunction allows us to take
\[
g_\pm(r)=\lambda r^2\pm A_0r^3,
\]
where $A_0$ is a positive constant. Both integrands then diverge like $1/(\sqrt{\lambda}\,r)$, but their difference remains bounded.

If $\lambda=0$, it is precisely the common leading term in these two functions that disappears. Computing a few more terms in the expansion need not produce a nonzero leading term. We shall use the freedom in choosing the leaves to make the two functions \emph{identical}.

To this end, imagine moving the surfaces as $z$ increases so that they sweep out a graph of zero expansion in $S\times\R_z$. The same equation now relates the shapes of the surfaces to the speed at which they move. By applying the center manifold reduction of Section~\ref{sec:center} to this equation, we obtain both the desired family of surfaces and a single function $g$ for use in the two estimates. Since
\[
g_+=g_-=g,
\]
the integral of the difference is zero for every $r>0$.

In either case we obtain a bound independent of $r$. Extending the estimate on $S\cap P$ to all of $P$ then gives
\[
-\infty<E=\sup_P(A-b)<\infty.
\]

\paragraph{Approaching the horizon along timelike curves.}
Suppose that $A-b$ is everywhere strictly less than $E$ on $P$. We can choose a sequence $y_j\in S\cap P$ such that
\[
E+b(y_j)-A(y_j)\longrightarrow0.
\]
By compactness of $S$ and upper semicontinuity of $A-b$, a subsequence must converge to a point of $S\cap\partial P$.

Can we move these points off $S$ and still keep the values of $A-b$ arbitrarily close to $E$? The calibrated rays of the preceding subsection give us a way to do so. As we move to the future along a ray calibrated by $b$, the increase in $b$ is exactly the elapsed proper time. By the reverse triangle inequality, the increase in $A$ is at least this large. Thus $A-b$ cannot decrease along the ray.

Take a cut $\Gamma'$ of the same horizon by a slightly later Cauchy hypersurface. Through each $x\in\Gamma'$ draw the timelike geodesic orthogonal to this hypersurface. Near the cut these geodesics form a timelike tube. We shall show in Section~\ref{sec:graphs} that the calibrated rays from $y_j$ meet the tube at points $q_j$ approaching $\Gamma'$ (Figure~\ref{fig:tube}).

On the tube we compare the two functions in a different way. On the timelike geodesic through $x$, let the depth $\rho$ be proper time measured to the past from $\Gamma'$. Given a sufficiently large number $z$, we ask at what depths $b$ and $A-E$ reach the value $z$ as we travel to the future along this geodesic.

Denote by $v(x,z)$ the depth at which $b=z$. Since $A$ is only upper semicontinuous, we define $u(x,z)$ to be the greatest depth at which $A-E\ge z$, setting $u=0$ if there is no such point. By assumption $A-E<b$, and $b$ increases strictly to the future along the geodesic. Hence
\[
0\le u(x,z)<v(x,z).
\]
Both depths, however, tend to zero as $z\to\infty$. The strict inequality alone does not rule out our sequence.

Indeed, let $q_j$ lie on the geodesic through $x_j$ and set
\[
z_j=b(q_j),\qquad
\varepsilon_j=E+b(q_j)-A(q_j).
\]
Then $z_j\to\infty$ and $\varepsilon_j\to0$. At $q_j$ the value of $b$ is $z_j$ and that of $A-E$ is $z_j-\varepsilon_j$. Consequently,
\[
u(x_j,z_j-\varepsilon_j)\ge v(x_j,z_j).
\]

This tells us how much stronger an estimate we need. We shall show that there is a \emph{fixed} $d_*>0$ such that for all sufficiently large $z$,
\[
\boxed{u(x,z-d_*)\le v(x,z).}
\]
Once we have this estimate, take $z=z_j+d_*-\varepsilon_j$. For large $j$ we have $z>z_j$. Since $v$ decreases strictly with height, we obtain
\[
\begin{aligned}
v(x_j,z_j)
&\le u(x_j,z_j-\varepsilon_j)\\
&=u(x_j,z-d_*)\\
&\le v(x_j,z)\\
&<v(x_j,z_j),
\end{aligned}
\]
a contradiction.

\paragraph{Why can the translation be kept fixed?}
At any fixed, sufficiently large height, the inequality $u<v$ and compactness of the cut allow us to translate the graph of $u$ a short distance upwards without crossing the graph of $v$ at that height. The difficulty is to ensure that the translation chosen there works on the entire half-cylinder above it.

We shall use the expansion inequalities satisfied by the two graphs. The linearization of the expansion operator at the zero graph is
\[
-\partial_z^2+L,
\]
where $L$ is now the stability operator of the later cut $\Gamma'$. If its principal eigenvalue is positive, the energy estimate of Section~\ref{sec:graphs} suffices to preserve the order at the bottom throughout the half-cylinder.

If the principal eigenvalue vanishes, the positive principal eigenfunction is itself a solution of the linearized equation independent of $z$. In this direction the rate at which a graph approaches zero may therefore depend on nonlinear terms of arbitrarily high order. We shall again use the center manifold reduction of Section~\ref{sec:center}.

This time, however, we have only two graphs satisfying differential inequalities, whereas the reduction applies to solutions of the equation. We shall first construct an exact solution $w$ between the graphs in Section~\ref{sec:middle}, so that
\[
u\le w\le v,
\]
and show that at sufficiently large heights $w$ differs from a solution on the center manifold by an exponentially decaying remainder.

We shall also show that at least one of the inequalities $u<w$ and $w<v$ holds everywhere. On the side where we have strict separation we can then choose the translation at the bottom. If we try to slide the graph of $w$ directly on the half-cylinder, however, the fact that all three graphs approach zero at infinity leaves us unable to ensure a first contact at finite height.

We could avoid this difficulty if we could arrange in advance for the graphs to have the desired order at some finite height. In Section~\ref{sec:barriers} we shall keep the initial position of the corresponding trajectory on the center manifold fixed and vary its initial velocity slightly. A slightly faster trajectory crosses zero. A suitably chosen slower trajectory turns back before reaching zero (Figure~\ref{fig:phase}). After a correction, the two trajectories furnish a strict lower and a strict upper barrier, respectively, with the desired order at the far end of a finite cylinder.

As the change in velocity tends to zero, the lengths of these cylinders tend to infinity, while the translation $d_*$ chosen at the bottom stays fixed. The comparisons on finite cylinders thus give the required translation estimate on the entire half-cylinder. The argument works even if the squared velocity, as a function of position, vanishes to infinite order at the origin.

This excludes the possibility that $A-b$ approaches $E$ only along sequences tending to the boundary. Thus $A-b$ attains its maximum at a point of $P$. By the argument of the preceding subsection, a timelike line passes through this point, proving Theorem~\ref{thm:main}.

\subsection{Graph coordinates and contact conventions}

At two points in the argument just outlined we need to compare the expansions of two graphs at a point of contact. To prove smoothness of the horizon we want to show that two boundaries that meet agree locally. To prove the translation estimate we want to show that a strict barrier cannot make first contact in the interior of the cylinder as we slide it. In both cases we face the same difficulty. At the time we make the comparison we do not yet know whether the graphs have second derivatives at the point of contact.

Consider, for example, the lower barrier $\ell_\vartheta$ of Section~\ref{sec:barriers}, where $\vartheta>0$ is the increase in the square of the initial velocity. Suppose that as we translate the barrier in the $z$ direction it first touches the graph of $v$ in the interior of the cylinder. Denote the translated function again by $\ell_\vartheta$. It agrees with $v$ at the point of contact and satisfies $\ell_\vartheta\le v$ nearby. If $v$ were smooth, we would have
\[
D\ell_\vartheta=Dv,\qquad D^2\ell_\vartheta\le D^2v.
\]
Since the second-order part of the expansion operator $\Qtm$ on the timelike tube carries a minus sign, and the two functions agree to first order at the point of contact, we would have there
\[
Q_{\mathrm{tm}}(\ell_\vartheta)\ge Q_{\mathrm{tm}}(v)\ge0.
\]
This contradicts the strict inequality $\Qtm(\ell_\vartheta)<0$ imposed in constructing the lower barrier.

We can now see what will suffice even when $v$ is not differentiable. We need only require that every $C^2$ function $\varphi$ touching $v$ from below satisfy $\Qtm(\varphi)\ge0$ at the point of contact. Indeed, taking $\varphi=\ell_\vartheta$ gives the same contradiction. This is what we mean by saying that $\Qtm(v)\ge0$ in the viscosity sense~\cite{CIL}.

In general, a $C^2$ function $\varphi$ is a \emph{lower test function} for $f$ at a point if it agrees with $f$ there and $\varphi\le f$ nearby. Reversing this inequality gives the definition of an \emph{upper test function}.

The direction of contact depends on the coordinate used to represent the graph. In Section~\ref{sec:ray} we express Gaussian time $t$ as a function of the spatial coordinates. On the timelike tube in Section~\ref{sec:graphs} we use the depth $\rho=-t$ measured to the past. Thus if $\varphi$ touches the depth graph $v$ from below, $-\varphi$ touches the time graph $-v$ from above. Since $D^2t=-D^2\rho$, the principal part of the expansion operator also changes sign.

In Section~\ref{sec:middle} we shall need to know whether equality at one point in either of the comparisons $u\le w\le v$ implies equality everywhere in that comparison. Put $g_0=w-u$ or $g_0=v-w$. Subtracting the corresponding expansion inequalities and multiplying by $-1$ gives a linear inequality $\mathscr Lg_0\le0$ whose principal part is $+\Div(\mathsf A D)$. We can then apply the weak Harnack inequality~\cite{GT} to the nonnegative function $g_0$.

The table summarizes these conventions. Here $f\le g$ are the two time graphs in Section~\ref{sec:ray}, and $\Theta$ is their expansion operator. In each row $\mathsf A$ denotes the corresponding positive definite principal matrix, with $\mathsf A:D^2\varphi=\sum_{i,j}\mathsf A^{ij}\partial_i\partial_j\varphi$.
\begin{center}
\small
\begin{tabular}{@{}llll@{}}
\toprule
Quantity & Principal part & Test or comparison & Inequality\\
\midrule
$\Theta(f)$ & $+\mathsf A:D^2$ & upper test & $\Theta(\varphi)\ge0$\\
$\Theta(g)$ & $+\mathsf A:D^2$ & lower test & $\Theta(\varphi)\le0$\\
$\Qtm(u)$ & $-\mathsf A:D^2$ & upper test on $u>0$ & $\Qtm(\varphi)\le0$\\
$\Qtm(v)$ & $-\mathsf A:D^2$ & lower test & $\Qtm(\varphi)\ge0$\\
$\mathscr Lg_0$ & $+\Div(\mathsf A D)$ & weak supersolution & $\mathscr Lg_0\le0$\\
$\ell_\vartheta$ & $-\mathsf A:D^2$ & contact with $v$ from below & $\Qtm(\ell_\vartheta)<0$\\
$h_\vartheta$ & $-\mathsf A:D^2$ & contact with $u$ from above & $\Qtm(h_\vartheta)>0$\\
\bottomrule
\end{tabular}
\end{center}
The strict inequalities in the last two rows preclude the contacts indicated. For the upper barrier we also use $h_\vartheta>0$. Indeed, if it touched $u$ from above, we would have $u=h_\vartheta>0$ at the contact point. The third row would then give $\Qtm(h_\vartheta)\le0$, contradicting the last row.

Finally, we use $z$ for the added spacelike coordinate on both cylinders. We label the leaves in the spacelike slice by $r$ and measure depth on the timelike tube by $\rho$. The respective expansion operators $\Qsp$ and $\Qtm$ both have linearizations of the form $-\partial_z^2+L$ at the zero graph, with $L$ the stability operator of the corresponding cut. Thus, when the principal eigenvalue vanishes, we can apply the same center manifold reduction to either equation. In both applications $\Um$ recovers the graph from the position and velocity of the trajectory, and $\Fm$ gives its acceleration. Unless otherwise indicated, constants in local estimates may change from line to line.

\section{Minimal Past Sets and Rigidity of Null Horizons}\label{sec:ray}
\subsection{Minimal past sets and calibrated rays}

In Section~\ref{sec:plan} we used minimality of the past set to rule out a null limit for maximizing segments issuing from a fixed interior point. We now allow the initial point to vary. When it approaches the boundary, the limiting ray is necessarily null. We shall see how this distinction accounts for the different behavior of the Busemann function in the interior of the past set and near its boundary.

We take the signature to be $(-,+,+,+)$ and use the curvature conventions
\[
 R(X,Y)Z=\nabla_X\nabla_YZ-\nabla_Y\nabla_XZ-\nabla_{[X,Y]}Z,\qquad
 \Ric(X,Y)=\tr(Z\mapsto R(Z,X)Y).
\]
We write $x\ll y$ if $y$ lies in the chronological future of $x$ and $x\le y$ if it lies in the causal future of $x$, allowing equality in the latter relation. We denote time separation by $d(x,y)$ and set it equal to zero for $y\notin J^+(x)$.

By the splitting theorem of Bernal and S\'anchez~\cite{BS} (see also~\cite{Geroch70}), we may fix a smooth Cauchy temporal function $\tau$ with range $\R$ and everywhere timelike gradient. Projection along the time lines of this splitting maps the original compact Cauchy hypersurface onto the spatial factor. Hence every closed slab $\{a\le\tau\le b\}$ with finite endpoints is compact. We shall repeatedly use the following consequences of global hyperbolicity~\cite{BEE,MinguzziLRR,ONeill}. Time separation is finite and continuous, the causal relation is closed, and any two causally related points can be joined by a maximizing geodesic segment.

For an open past set $P=I^-(P)$ we have the useful identities
\[
 J^-(P)=P,\qquad I^-(\overline P)=P.
\]
The first follows from the push-up property, according to which $x\le y\ll z$ implies $x\ll z$~\cite{HE,MinguzziLRR}. The second follows from openness of the chronological relation. In particular, a future-directed causal curve starting on $\partial P$ must remain on $\partial P$ as long as it stays in $\overline P$. The time-reversed statements hold for future sets.

Recall that the chronological past of a future-inextendible timelike curve is a terminal indecomposable past set (TIP) in the sense of Geroch, Kronheimer and Penrose~\cite{GKP}. To see that the past of a future-inextendible causal curve $\alpha$ is also a TIP, choose a countable dense set $\{y_i\}$ in $I^-(\alpha)$. Choose $x_i\in I^-(\alpha)$ successively so that $x_{i-1}\ll x_i$, $y_i\ll x_i$ and $\tau(x_i)>i$. This can be done by going far enough along $\alpha$ and then moving a short distance to the past. Joining successive $x_i$ by timelike arcs gives a future-inextendible timelike curve. Its past contains every $y_i$ and hence every $I^-(y_i)$. By density and openness of the chronological relation, the union of these pasts is precisely $I^-(\alpha)$.

Fix a minimal TIP $P$ by the theorem of Garc\'ia-Heveling~\cite{GH}. The limiting procedure we shall use applies to timelike and null geodesics alike. The tangent $V$ to a future-directed causal geodesic parametrized by $\tau$ satisfies
\[
 d\tau(V)=1,\qquad \nabla_{V} V=-\nabla^2\tau(V,V)V.
\]
Over a compact slab the future causal vectors with this normalization form a compact set. The geodesic flow in this parametrization therefore extends across the slab and depends continuously on its initial data. If the endpoints of a sequence of maximizing segments recede in opposite time directions, convergence of the data on one slice implies convergence on every fixed finite slab.

The limit still maximizes.\footnote{For the construction of lines in spacetimes see Eschenburg and Galloway~\cite{EG92}. For the relation between achronal limits and Lorentzian distance spheres see Galloway and Vega~\cite{GV14}.} Indeed, on each compact parameter interval the length integrands $\sqrt{-g(V,V)}$ converge uniformly, even where the limiting integrand vanishes. Thus the lengths converge, and the assertion follows from continuity of $d$. When only one endpoint recedes, the same argument applies to every compact subsegment of the limiting curve. If $\tau$ is unbounded above on this curve, the curve is future inextendible.

\begin{lemma}\label{lem:ray}
There is a future timelike ray $\beta:[0,\infty)\to P$, parametrized by proper time, such that $I^-(\beta)=P$. The functions
\[
 b_j(y)=j-d(y,\beta(j)),\qquad j\in\mathbb N,
\]
converge locally uniformly on $P$ to a finite locally Lipschitz function $b$. For any two points $x\le y$ in $P$,
\begin{equation}\label{eq:steep}
                 b(y)-b(x)\ge d(x,y).
\end{equation}
From each $x\in P$ there is a future unit timelike ray $\delta_x$ in $P$ along which $b(\delta_x(t))=b(x)+t$. If $x_n\in P$ tends to a point of $\partial P$, then $b(x_n)\to+\infty$.
\end{lemma}

\begin{proof}
\emph{Compactness of the initial velocities.}
Let $\alpha$ be a timelike curve generating $P$. First allow the initial points to vary in a fixed compact set $C\subset P$ and let the endpoints recede to the future along $\alpha$. Since the chronological pasts of these endpoints increase to cover $C$, every sufficiently late endpoint lies to the timelike future of every point of $C$. From arbitrary points $x_i\in C$ choose any maximizing segments to the corresponding endpoints. With $\tau$ as parameter, a subsequence converges to a future maximizing ray $\delta$ from some $x\in C$.

If $y$ chronologically precedes a point of $\delta$, it also precedes the corresponding points on all sufficiently late segments. Hence $I^-(\delta)\subset P$. We have just seen that $I^-(\delta)$ is itself a TIP, so minimality gives $I^-(\delta)=P$. In particular, $x\in I^-(\delta)$. On a maximizing null ray the time separation from $x$ to every later point would be zero. Thus $\delta$ is timelike.

It follows that the initial \emph{unit timelike} velocities of all these segments lie in a common compact set, uniformly in the choice of maximizer. Otherwise we could choose an unbounded sequence of unit velocities whose norms in an auxiliary Riemannian metric tend to infinity. Dividing by their respective $\tau$-speeds and taking a subsequence would give a nonzero null limit. Indeed, at any timelike limit direction rescaling to unit length is continuous, so the original unit velocities would also have a convergent subsequence.

By timelike geodesic completeness, proper time along $\delta$ is unbounded. Each point of $\delta$ chronologically precedes a later point of the same ray and hence belongs to $P$. Fix one such ray as $\beta$. We may now repeat the argument with $\alpha=\beta$.

\emph{Convergence of the distance functions.}
On any compact subset of $P$ the reverse triangle inequality gives $b_{j+1}\le b_j$ once the whole subset lies in $I^-(\beta(j))$. We must still exclude a limit of $-\infty$. Suppose that along a subsequence $x_j\to x\in P$ and $b_j(x_j)\to-\infty$. The maximizing segments from $x_j$ to $\beta(j)$ have a limiting ray generating $P$. Since $\beta(0)\in P$, we may choose a point $q\gg\beta(0)$ on this ray. Let $q_j$ be the point on the approximating segment at the same $\tau$ level as $q$. For large $j$, $\beta(0)\ll q_j$, whence
\[
 d(x_j,\beta(j))=d(x_j,q_j)+d(q_j,\beta(j))
 \le d(x_j,q_j)+d(\beta(0),\beta(j)).
\]
The first term on the right tends to $d(x,q)<\infty$ and the second equals $j$. This contradicts $d(x_j,\beta(j))-j\to\infty$.

To see that the convergence is locally uniform, we use the construction of support functions for Busemann functions due to Galloway and Horta~\cite{GHorta} (see also~\cite{BEE}). Enlarge the compact set slightly within $P$ and cut each maximizing segment at the same small positive proper time from its initial point. Write $q'$ for the point of truncation and $\ell_U(y,q')$ for the length of the timelike geodesic from $y$ to $q'$ in a convex normal neighborhood $U$. Since $\ell_U(y,q')\le d(y,q')$, with equality at the initial point, the function
\[
 y\longmapsto \ell_U(y,q')+d(q',\beta(j))
\]
supports $d(\,\cdot\,,\beta(j))$ from below there. By compactness of the unit initial data, finitely many such neighborhoods suffice and the endpoint pairs stay in compact subsets of the timelike normal domains. The supports therefore have uniformly bounded first derivatives. Interchanging two nearby initial points gives a common local Lipschitz bound. Pointwise convergence is therefore locally uniform. Applying the reverse triangle inequality to $x\le y\ll\beta(j)$ and letting $j\to\infty$ gives \eqref{eq:steep}.

\emph{Calibration.}
Fix $x\in P$. A maximizing segment from $x$ to $\beta(j)$ has length $j-b_j(x)$. Thus, for any fixed $t>0$ and all sufficiently large $j$, there is a point $x_j(t)$ at proper time $t$ on the segment. By additivity of length,
\[
 b_j(x_j(t))=b_j(x)+t .
\]
Choose a subsequence on which the initial velocities converge. Then $x_j(t)\to\delta_x(t)\in P$, so local uniform convergence gives $b(\delta_x(t))=b(x)+t$. The ray may depend on the subsequence, but the function $b$ is determined by the full sequence.

\emph{Divergence at the boundary.}
Now let $x_n\to y\in\partial P$. If $b(x_n)<L$ along a subsequence, fix a positive integer $K>\max\{L+1,1\}$. Since we no longer have a common compact subset of $P$, choose $i_n\ge\max(n,K)$ separately for each $x_n$ so that
\[
                    i_n-d(x_n,\beta(i_n))<L+1 .
\]
Then $d(x_n,\beta(i_n))>i_n-L-1>0$. Parametrize the corresponding maximizing segments by $\tau$ and pass to a limiting ray $\eta$. As before, minimality gives $I^-(\eta)=P$. This time, however, $y\notin P$, so $d(y,q)=0$ for every later point $q$ of $\eta$.

On the other hand, $\beta(K)\in P$, and we may choose such a $q$ with $\beta(K)\ll q$. Take points $q_n\to q$ at the same time level on the approximating segments. Eventually $\beta(K)\ll q_n$, so by maximality of $\beta$ the remaining length from $q_n$ to $\beta(i_n)$ is at most $i_n-K$. Hence
\[
 i_n-d(x_n,\beta(i_n))
 \ge K-d(x_n,q_n)\longrightarrow K .
\]
The lower bound tends to $K>L+1$, contrary to the choice of $i_n$.
\end{proof}

\subsection{Lengths of maximizing segments}

Lemma~\ref{lem:ray} tells us that $b$ diverges at $\partial P$. To estimate its rate of growth on a family of surfaces approaching the boundary, we need to know how smooth the boundary itself is. An achronal boundary is locally a Lipschitz time graph~\cite{HE}, and the points of nondifferentiability of a horizon can even be dense~\cite{ChruscielGalloway}. We shall show that the components meeting sufficiently early Cauchy slices are smooth totally geodesic null hypersurfaces.

To control the null expansion we want to integrate the Raychaudhuri inequality along a sufficiently long null segment. Since we cannot assume that the generators of $\partial P$ have infinite affine length, we use Minguzzi's product lift~\cite{Minguzzi}. Denote the metric on $M\times\R_z$ by $\widehat g=g+dz^2$ and its Levi-Civita connection by $\widehat\nabla$. We use the sign convention for the expansion in~\cite{Galloway}.

The affine length available after lifting depends on the proper time of the original segment. The endpoints may be far apart in $\tau$ and yet be separated by very little proper time. The following lemma shows that it suffices to move the fixed endpoint a short timelike distance into the past.

\begin{lemma}\label{lem:diverge}
If $x\ll y$, $z_i\in J^+(y)$ and $\tau(z_i)\to\infty$, then $d(x,z_i)\to\infty$. The time reverse also holds.
\end{lemma}
\begin{proof}
Suppose that along a subsequence $d(x,z_i)\le M_0$. Choose a smooth future unit timelike arc $c:[0,b_0]\to M$ in $I^+(x)\cap I^-(y)$, with $b_0>0$. Put $f_i(s)=d(c(s),z_i)$. For all $s$ we have
\[
 0<\min_{[0,b_0]} d(c(s),y)\le f_i(s)\le M_0 .
\]
We shall show that on this fixed arc $f_i$ decreases almost everywhere at a rate of at least $\kappa_i$, where $\kappa_i\to\infty$. This will contradict the bounds above. We first compute the rate of decrease.

Fix $i$. Along any maximizing segment from $c(s)$ to $z_i$ the unit tangent $U$ satisfies
\[
   \frac{d}{d\tau}\log d\tau(U)=\nabla^2\tau(V,V),\qquad V=U/d\tau(U).
\]
The right-hand side is bounded on the finite slab in question. At some point of the segment $d\tau(U)$ is at most the ratio of the time span to the proper time. Integrating back to the initial point increases this bound by at most the exponential of the slab width times the Hessian bound. The positive lower bound on the lengths thus gives a bound for all unit initial velocities for this $i$.

This bound may depend on $i$. Using short segments to construct lower supports as in Lemma~\ref{lem:ray}, we see that each $f_i$ is Lipschitz. At any point of differentiability, the restriction of a lower support to the arc has the same derivative as $f_i$. The first variation formula therefore gives $f_i'=g(c',U)$ for the initial unit velocity $U$ of every maximizing segment there.

Now let $i$ tend to infinity. We claim that the infimum $\kappa_i$ of $-g(c',U)$ over all these initial data tends to infinity. Otherwise we could choose a sequence of data with $-g(c',U)$ bounded. In an orthonormal frame with time axis $c'$, the unit timelike condition would then bound the spatial components of $U$ as well. Since the arc is compact, these data would lie in a common compact set. By timelike geodesic completeness the image of this set under the proper-time geodesic flow for $0\le s\le M_0$ is compact. Yet it would contain all the endpoints $z_i$ of the selected subsequence, contrary to $\tau(z_i)\to\infty$. We conclude that $f_i'\le-\kappa_i$ almost everywhere. Integration gives $f_i(0)-f_i(b_0)\ge b_0\kappa_i$, contradicting $0<f_i\le M_0$.
\end{proof}

\subsection{A contact principle for null hypersurfaces}\label{sec:boundary}

Consider the chronological past and future of an achronal null geodesic inextendible in both directions. The two open sets are disjoint, but their boundaries meet along the geodesic. We shall allow the two sets to be generated by different causal curves. Provided each curve is inextendible in the appropriate time direction and the resulting open sets are disjoint, we can make the same comparison wherever the two boundaries meet.

\begin{lemma}[Contact between the boundaries of a past set and a future set]\label{lem:contact}
Let $\beta_0$ be a future-inextendible causal curve and $\alpha_0$ a past-inextendible causal curve. Suppose that $P_0=I^-(\beta_0)$ and $F_0=I^+(\alpha_0)$ are disjoint. In a neighborhood of each point of $\overline P_0\cap\overline F_0$ the two boundaries coincide and form a smooth totally geodesic null hypersurface.
\end{lemma}

\begin{figure}[htbp]
\centering
\begin{adjustbox}{max width=\linewidth}
\begin{tikzpicture}[>=Latex, font=\small]
  % Left panel: Two-vertex lifted null support
  \begin{scope}[xshift=0cm]
    \node[anchor=west, font=\small\bfseries, color=ink] at (0.1,4.85) {(a) Two supports on one lift};
    % Axes
    \draw[->, thin, black!65] (0.2,0.4) -- (6.0,0.4) node[below left, font=\footnotesize] {$X=(x,z)$};
    \draw[->, thin, black!65] (0.5,0.2) -- (0.5,4.35) node[left, font=\footnotesize] {$t$};
    % Time graph t = f_j(X)
    \draw[very thick, color=ink] (0.7,1.15) .. controls (1.0,1.34) and (1.3,1.49) .. (1.6,1.62) .. controls (2.38,1.958) and (3.3,2.1) .. (4.2,2.02)
      node[right, font=\footnotesize, color=ink] {$t=f_j(X)$};
    % Near support cone (sharper curvature below f_j, tangent at q=(1.6,1.62))
    \draw[thick, dashed, black!70] (0.75,0.68) .. controls (1,1.18) and (1.3,1.49) .. (1.6,1.62) .. controls (1.9,1.75) and (2.4,1.68) .. (2.95,1.32);
    \node[anchor=north west, font=\footnotesize, black!75] at (1.50,1.14) {near cone ($D^2\ge -KI$)};
    % Midpoint support cone (flatter, between near cone and f_j, tangent at q)
    \draw[thick, color=link] (0.72,0.96) .. controls (1,1.27) and (1.3,1.49) .. (1.6,1.62) .. controls (2.2,1.88) and (3,1.93) .. (3.88,1.65);
    \node[anchor=west, font=\footnotesize, color=link] at (3.92,1.62) {$\theta\ge -3/D$};
    % Lifted null geodesic from q=(1.6,1.62) to (q_j^+, c_j)=(5.4,3.83)
    \draw[thick, ->, color=ink!85] (1.6,1.62) -- (5.4,3.83);
    % Points along lifted geodesic (labels placed cleanly above/below away from curves)
    \fill[color=ink] (1.6,1.62) circle (1.7pt) node[above left, font=\footnotesize] {$q$};
    \fill[black!75] (2.42,2.10) circle (1.5pt);
    \draw[thin, black!45] (2.42,2.10) -- (2.05,2.52) node[above, font=\footnotesize, black!80] {$(y_*,z_*)$};
    \fill[color=link] (3.65,2.81) circle (1.7pt);
    \draw[thin, color=link!65] (3.65,2.81) -- (3.15,3.38) node[above, font=\footnotesize, color=link] {midpoint ($D=c\ell/2$)};
    \fill[color=ink] (5.4,3.83) circle (1.7pt) node[below right, font=\footnotesize, xshift=-2pt] {$(q_j^+,c_j)$};
  \end{scope}

  % Right panel: Exclusion of corners at contact
  \begin{scope}[xshift=7.15cm]
    \node[anchor=west, font=\small\bfseries, color=ink] at (0.1,4.85) {(b) Excluding a corner at contact};
    % Common transverse section curve through o=(2.85,2.15)
    \draw[thick, black!55] (0.45,1.95) .. controls (1.85,2.22) and (3.85,2.18) .. (5.55,1.88)
      node[below left, font=\footnotesize, black!70] {common section $f=g$};
    % Past null segment in \overline{F_0}\times\R
    \draw[very thick, color=link] (0.95,0.75) -- (2.85,2.15);
    % Smooth continuation (dotted)
    \draw[thick, dotted, color=ink!60] (2.85,2.15) -- (4.65,3.48)
      node[below right, font=\footnotesize, color=ink!80, xshift=-4pt] {smooth generator};
    % Hypothetical corner future segment in \overline{P_0}\times\R
    \draw[very thick, color=ink] (2.85,2.15) -- (3.70,3.92);
    % Dashed timelike shortcut p << q
    \draw[thick, dashed, ->, red!70!black] (1.40,1.08) .. controls (2.05,2.35) and (2.75,3.15) .. (3.48,3.62);
    \node[anchor=east, font=\footnotesize, red!70!black] at (2.18,2.78) {push-up $p\ll q$};
    % Points p, o, q
    \fill[color=link] (1.40,1.08) circle (1.7pt) node[below right, font=\footnotesize, color=link] {$p\in\overline{F_0}\times\R$};
    \fill[black] (2.85,2.15) circle (1.8pt) node[below right, font=\footnotesize] {$o$};
    \fill[color=ink] (3.56,3.63) circle (1.7pt) node[above right, font=\footnotesize, color=ink, yshift=1pt] {$q\in\overline{P_0}\times\R$};
  \end{scope}
\end{tikzpicture}
\end{adjustbox}
\caption{\textup{(a)} Along each null lift of a maximizing timelike segment in $M\times\R_z$, a nearby cone vertex at fixed affine step $\delta$ controls the Hessian from one side, while the midpoint vertex at affine distance $D=c\ell/2\to\infty$ bounds the null expansion without requiring null geodesic completeness. \textup{(b)} Once $f=g$ on a transverse section, the past generator segment lies in $\overline{F_0}\times\R$ and the future segment in $\overline{P_0}\times\R$. A corner at $o$ would yield $p\ll q$, contradicting $F_0\cap P_0=\varnothing$.}
\label{fig:contact}
\end{figure}
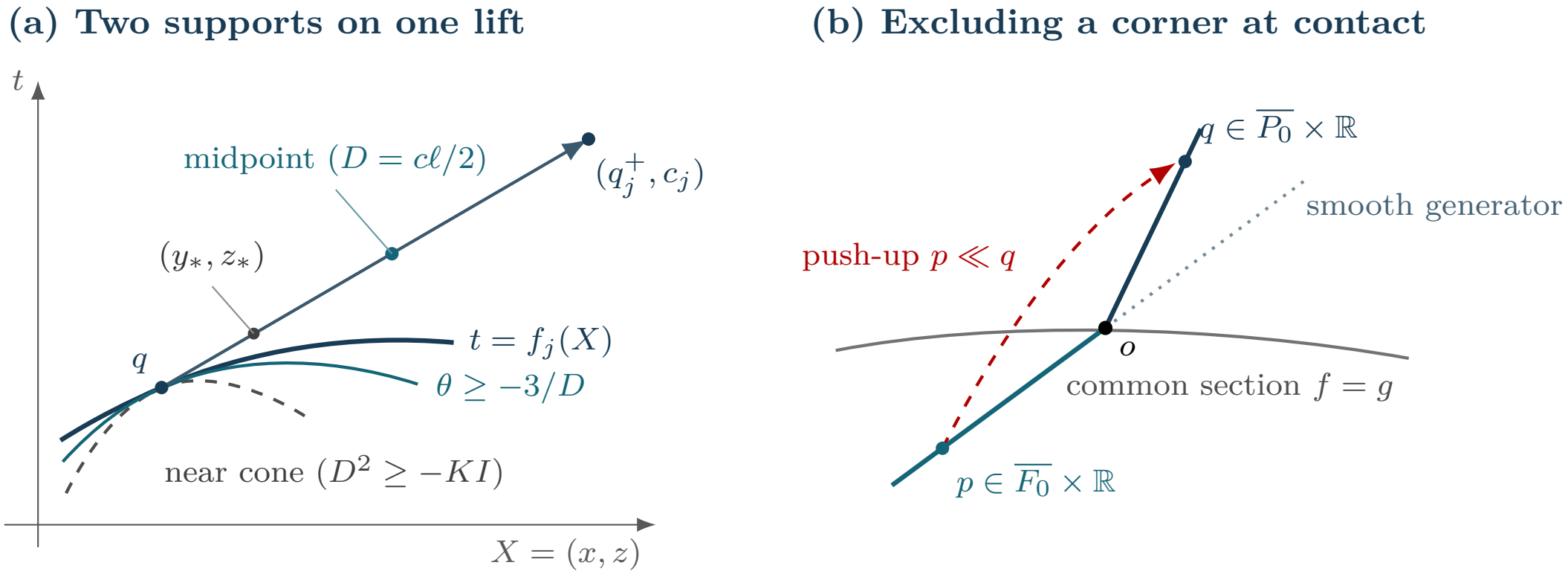

\begin{proof}
\emph{Two limiting sets in the product spacetime.}
Let $q_j^+$ recede to the future along $\beta_0$ and $q_j^-$ to the past along $\alpha_0$. For each $y\in P_0$ we can insert two points between $y$ and a point of $\beta_0$ so that $y\ll y'\ll y''\ll\beta_0(s)$. All points in a neighborhood of $y$ chronologically precede $y'$. Their time separations from $q_j^+$ are therefore bounded below, for large $j$, by $d(y',q_j^+)$. By Lemma~\ref{lem:diverge} applied to $y'\ll y''$, this bound tends to infinity. Taking a finite covering and repeating the argument with time reversed, we see that $d(\,\cdot\,,q_j^+)$ on $P_0$ and $d(q_j^-,\,\cdot\,)$ on $F_0$ both tend locally uniformly to infinity.

By exhausting $P_0$ and $F_0$ by compact sets, we can choose a single sequence $c_j\to\infty$ increasing so slowly that both conclusions still hold after subtracting $c_j$ from the distances. In the product spacetime the two closed sets
\[
 \{d(y,q_j^+)\ge c_j-z\},\qquad \{d(q_j^-,y)\ge c_j+z\}
\]
then converge locally as closed sets to $\overline P_0\times\R$ and $\overline F_0\times\R$, respectively. Indeed, in any bounded height interval, compact subsets of the respective interiors are eventually included, and boundary points can be approximated by interior points. Conversely, the right-hand sides of both inequalities are eventually positive, so points satisfying them project into $P_0$ and $F_0$, respectively. This accounts for all possible limit points.

A timelike relation in one direction between the limiting sets is impossible. If $\widehat p\in\overline F_0\times\R$ and $\widehat q\in\overline P_0\times\R$, then $\widehat p\not\ll\widehat q$. Indeed, a future-directed timelike curve from $\widehat p$ to $\widehat q$ would project to a timelike curve whose interior points belong to
\[
 I^+(\overline F_0)\cap I^-(\overline P_0)=F_0\cap P_0=\varnothing .
\]

\emph{Representing the boundaries as time graphs.}
Take Gaussian time $t$ near the projection of a point of contact and denote the four spatial coordinates, including $z$, by $X$. A short step to the past along the time axis through the contact point takes its projection into $P_0$, and a short step to the future takes it into $F_0$. At the lower end of the axis the first inequality is strict for large $j$ by divergence of the distance. The second cannot hold there, since the projection would then belong to $F_0$ as well. At the upper end the roles are reversed. After shrinking the spatial disk, these statements hold simultaneously at the two ends of all the time axes for sufficiently large $j$.

As we move to the future along a time axis, the first distance decreases strictly wherever it is positive, and the second increases strictly wherever it is positive. The two equalities thus determine unique graphs $t=f_j(X)$ and $t=g_j(X)$. Both are locally achronal. Indeed, the projection of a timelike curve in the product has proper time strictly greater than the absolute change in height. If such a curve joined two points of the same graph, concatenating its projection with a maximizing segment would contradict the defining equality at one endpoint. In a smaller coordinate box, a fixed coordinate cone lying inside all the light cones gives a common Lipschitz bound for the two graphs.

On each time axis the first closed set consists of the points at or below $f_j$. Compact sets strictly below the limiting boundary are eventually included, and compact sets strictly above it are eventually disjoint from the first set. This determines every subsequential limit of $f_j$. Reversing the time direction gives the same conclusion for $g_j$. Thus the two sequences converge locally uniformly to the respective boundary graphs $f,g$. Since the open sets are disjoint, $f\le g$, with equality at the contact point.

\emph{Two cone vertices on the same null geodesic.}
To apply a maximum principle to the limiting graphs, we need two kinds of information about second derivatives. We need a one-sided bound in every direction, and we need a bound on the expansion in which the error tends to zero. Figure~\ref{fig:contact}(a) shows how to obtain both estimates along a single geodesic.

Take a maximizing timelike segment from the projection of a point of the first graph to $q_j^+$, or from $q_j^-$ to the projection of a point of the second graph. Lift it by increasing $z$ at unit rate with respect to future proper time. The defining equalities for the graphs ensure that the lifted null segment ends at $(q_j^+,c_j)$ or starts at $(q_j^-,-c_j)$, respectively. Normalize its future tangent $k$ by $dt(k)=1$ at the graph point. Starting there, move a short affine distance $\delta$ along the lift towards the distant endpoint and take the point $(y_*,z_*)$ thus reached as a cone vertex.

We first determine on which side of each graph the cone lies. For a point $(y,z)$ of the local null cone, the generator segment joining it to the vertex projects to a segment of length $|z-z_*|$, since the vertical velocity is constant. For a future vertex, adjoining this projection to the remaining segment gives
\[
 d(y,q_j^+)\ge |z-z_*|+c_j-z_*\ge c_j-z.
\]
For a past vertex we obtain
\[
 d(q_j^-,y)\ge c_j+z_*+|z-z_*|\ge c_j+z .
\]
We retain the absolute value since $z-z_*$ may change sign in the coordinate box. At the original graph point both steps in each estimate are equalities. The cones therefore support $f_j$ from below and $g_j$ from above.

Compactness of the normalized directions allows us to choose $\delta>0$ uniformly small enough that the short segments lie in convex normal neighborhoods. With one argument fixed at the vertex, the world function (one half the signed squared geodesic interval) has time derivative of magnitude $\delta$ at the graph point. Applying the implicit function theorem to this compact family of initial data gives a uniform bound on the second derivatives of the nearby cones as time graphs. Taylor's formula now gives lower supporting paraboloids for $f_j$ and upper supporting paraboloids for $g_j$ of fixed opening. Thus the $f_j$ are locally uniformly semiconvex and the $g_j$ locally uniformly semiconcave. These bounds pass to $f,g$~\cite{CS}.

Move the vertex to the midpoint of the same segment. The new cone has the same tangent plane at the graph point and supports the graph from the same side. Let $\ell$ be the length of the projected segment, with future proper time $\sigma$ as parameter. The lift $(\gamma(\sigma),z_0+\sigma)$ has parallel tangent $(U,\partial_z)$, where $U=\dot\gamma$. At the graph point $q$ set $c=dt_q(U_q)\ge1$ and put
\[
 k=c^{-1}(U,\partial_z),\qquad
 \lambda_{\rm aff}=c(\sigma-\sigma_q).
\]
Then $dt_q(k_q)=1$. Since $c$ is constant, $\lambda_{\rm aff}$ is an affine parameter on the entire segment. Gaussian time $t$ need only be defined near $q$. Whether the vertex is to the past or to the future, the affine distance from the graph point to the midpoint is $D=c\ell/2$. On a fixed graph box $\ell=c_j\mp z$ tends uniformly to infinity, and hence so does $D$.

Before integrating along this half of the segment, we must check that the cone from the midpoint is regular along the chosen generator all the way to the graph point. Suppose that the midpoint were conjugate to some point of this half-segment, possibly the graph point itself. The component in the flat factor of a Jacobi field vanishing at both points is affine and hence identically zero. Thus the projected points would also be conjugate. By symmetry of conjugacy, starting at the latter point and continuing through the midpoint to the distant endpoint would give an interior conjugate point on a maximizing timelike segment, a contradiction~\cite{ONeill,Wald}. The same argument works in the other time direction. Only the smooth branch along the chosen generator is needed here.

Null vectors in the product project to causal vectors, and the timelike Ricci inequality extends by continuity to null vectors. Thus the product satisfies the null convergence condition.\footnote{When the component in the added direction is nonzero, null convergence in the product involves a timelike direction in the original spacetime. For the splitting problem under null convergence alone in the original spacetime, see M\"uller~\cite{Mueller26}.} The screen space has dimension three, so the null Raychaudhuri inequality in affine parametrization is~\cite{HE,Wald}
\[
                \theta'\le-\theta^2/3 .
\]
For a future vertex, if $\theta<-3/D$ at the graph point, integration of $(1/\theta)'\ge1/3$ to the future would force the expansion to diverge before the vertex was reached. For the past vertex we reverse the affine direction. Expressed with both normals future pointing, the estimates are
\[
 \theta_{f_j,\mathrm{supp}}\ge-3/D,\qquad
 \theta_{g_j,\mathrm{supp}}\le 3/D .
\]

\emph{A common transverse section.}
The induced metric on a null hypersurface is degenerate in the direction of its generators. To make the comparison of expansions elliptic, we cut both families of generators transversely by the same timelike hypersurface.

At the point of contact a lower supporting paraboloid for $f$ lies below an upper supporting paraboloid for $g$, and the two agree at the point. They therefore have the same tangent plane. The functions $f,g$ lying between them are differentiable there with the same differential. The slopes of the short supports to the approximating graphs also converge to this differential as the points of support approach the contact point and $j\to\infty$, since any limiting slope gives a supporting paraboloid for the limiting graph. The normalized null normals have the form $\partial_t+\operatorname{grad} f_{\rm supp}$, with the gradient taken in the spatial metric. Rotate the spatial coordinates so that the common null direction at the point is $\partial_t+\partial_y$. Take the timelike hypersurface $y=0$ with induced metric $-dt^2+h_t$ and write $\mathbf y$ for the three remaining spatial coordinates. In a smaller box all the supports we need have uniformly spacelike sections, and their normals lie on the same branch with positive $y$ component.

For a section $t=w(\mathbf y)$, let $\eta$ be its future unit normal within the timelike hypersurface, $n$ the positive unit normal of that hypersurface, and put $k=(\eta+n)/dt(\eta)$. Set $E_a=\partial_a+w_a\partial_t$ and $\gamma=h_w-dw\otimes dw$. The section represents the screen space and $\widehat g(k,\partial_t)=-1$, so its expansion is
\begin{equation}\label{eq:theta}
 \Theta(w)=-\gamma^{ab}\widehat g(k,\widehat\nabla_{E_a}E_b)
           =\gamma^{ab}w_{ab}+B(\mathbf{y},w,Dw).
\end{equation}
The second-order term comes from the summand $w_{ab}\partial_t$ in $\widehat\nabla_{E_a}E_b$. On the chosen range the principal matrix $A=\gamma^{-1}$ is uniformly positive definite and the coefficients are smooth.

We continue to write $f_j,g_j$ and $f,g$ for the restrictions to $y=0$. At a point of contact an upper test function for $f_j$ has the same differential as the lower support from the midpoint cone and a Hessian at least as large. Its expansion is therefore at least $-3/D$. Likewise the expansion of a lower test function for $g_j$ is at most $3/D$. Given a test function for a limiting graph, make the contact strict by a quartic perturbation of the appropriate sign. Taking the corresponding extrema for the approximating graphs on a small closed ball gives points converging to the original point of contact. The constants by which the test function must be shifted to touch at these points tend to zero~\cite{CIL}. Let $j\to\infty$. At points of second differentiability we can then test with Taylor polynomials perturbed by arbitrarily small positive or negative quadratic terms. We obtain almost everywhere
\[
 A_f:D^2f+B_f\ge0,\qquad A_g:D^2g+B_g\le0 .
\]

\emph{A maximum principle for the difference of the graphs.}
Away from the point of contact the principal matrices of the two graphs may differ. Direct subtraction would produce a term $(A_f-A_g):D^2g$, whereas we have only an upper bound on $D^2g$. We can use this upper bound if we first replace both principal matrices by a common larger matrix.

Put $w=f-g\le0$ and $d_0=|w|+|Dw|$. The function $w$ is semiconvex. At points where both graphs are twice differentiable, $D^2f\ge-KI$ and $D^2g\le KI$. Since $|A_f-A_g|+|B_f-B_g|\le C d_0$, the matrix $A_*=A_f+C d_0 I$ dominates both $A_f$ and $A_g$. We thus have a lower bound on $(A_*-A_f):D^2f$ and an upper bound on $(A_*-A_g):D^2g$, giving
\[
 A_*:D^2w\ge A_f:D^2f-A_g:D^2g-C' d_0\ge-C''d_0 .
\]
Choose fixed $0<\lambda_0\le\Lambda$ so that $\lambda_0 I\le A_*\le\Lambda I$, and introduce the Pucci extremal operator~\cite{CC}
\[
 \mathcal P^+(H)=\max_{\lambda_0 I\le A\le\Lambda I}A:H .
\]
We now have $\mathcal P^+(D^2w)+C''(|w|+|Dw|)\ge0$ almost everywhere. We need this inequality for every upper test function, since the point of contact we shall construct need not be a point of second differentiability.

First let $\varphi$ be a strict upper test. Following Jensen's argument~\cite{CC}, add linear functions of sufficiently small slope to $w-\varphi$ on a small closed ball. The maxima still occur in the interior. Thus $w-\varphi$ has upper supporting planes at the resulting contact points, with slopes filling a small ball. Semiconvexity gives differentiability at these points. Let $a_1,a_2$ be two nearby contact points and $p_1,p_2$ the corresponding gradients. At $a_1+\zeta$ compare the lower supporting paraboloid based at $a_1$ with the upper supporting plane based at $a_2$. Bounding the function value at $a_2$ by the upper supporting plane at $a_1$, we obtain
\[
 (p_1-p_2)\cdot \zeta\le(p_1-p_2)\cdot(a_2-a_1)+K'|\zeta|^2/2 .
\]
Taking $\zeta$ in the direction of $p_1-p_2$ with length $2|a_2-a_1|$ gives $|p_1-p_2|\le2K'|a_2-a_1|$.

The gradient map is therefore locally Lipschitz on the contact set. By allowing all slopes in a sufficiently small closed ball we obtain a compact contact set a positive distance from the outer sphere. Its image under the gradient map has positive measure, so the contact set itself has positive measure. By Alexandrov's theorem~\cite{EGbook}, we can choose a contact where both $f$ and $g$ admit second-order Taylor expansions and the inequality above holds. There $D^2w\le D^2\varphi$. As the radius of the slope ball tends to zero, strictness forces all the chosen contacts to approach the original point and $Dw-D\varphi$ tends to zero. Monotonicity of $\mathcal P^+$ in the Hessian gives the desired inequality for $\varphi$.

If the upper contact at $\widehat{\mathbf y}$ is not strict, take $\varphi_\delta(\mathbf{y})=\varphi(\mathbf{y})+\delta|\mathbf{y}-\widehat{\mathbf{y}}|^4$ with $\delta>0$. The contact is now strict, and the value, gradient and Hessian at the point are unchanged.

Suppose that $w$ takes both negative and zero values in the coordinate disk. Choose a point $\mathbf y_0$ of the negative set near its relative boundary, and let $s_*$ be its distance to the zero set. The open ball of radius $s_*$ about $\mathbf y_0$ lies in the negative set and its boundary touches the zero set. We can make the choice so that the concentric closed ball of radius $3s_*/2$ still lies in the coordinate disk. On the annulus $s_*/2\le s=|\mathbf y-\mathbf y_0|\le3s_*/2$ put $\phi=e^{-\alpha s^2}-e^{-\alpha s_*^2}$. Since $-D^2\phi=(2\alpha I-4\alpha^2(\mathbf y-\mathbf y_0)\otimes(\mathbf y-\mathbf y_0))e^{-\alpha s^2}$, on the part where $s\le s_*$ we have
\[
 \mathcal P^+(-D^2\phi)\le (6\Lambda\alpha-4\lambda_0\alpha^2s^2)e^{-\alpha s^2}.
\]
As $s\ge s_*/2$, we can first choose $\alpha$ so large that the right-hand side remains negative after addition of $C''(|D\phi|+\phi)$. Next choose $\eps>0$ so small that $w+\eps\phi$ is strictly negative on both boundary spheres. It vanishes at the point of tangency, so its nonnegative maximum $m$ occurs in the interior of the annulus at $s\le s_*$. There $-\eps\phi\le w\le0$. The upper test $m-\eps\phi$ therefore gives
\[
 0\le \eps\big(\mathcal P^+(-D^2\phi)+C''(|D\phi|+\phi)\big)<0.
\]
Thus $f=g$ on the transverse section.

\emph{From the common section to the null hypersurface.}
The common graph is both semiconvex and semiconcave and hence $C^{1,1}$. The two inequalities give $\Theta(f)=0$ almost everywhere. Fixing $f,Df$ in the coefficients of \eqref{eq:theta}, we obtain a uniformly elliptic linear equation with Lipschitz leading coefficients and Lipschitz right-hand side. On the boundary of a smaller ball approximate the given boundary values uniformly by smooth functions and solve the Dirichlet problems with the coefficients and right-hand side fixed~\cite{GT}. The difference between each solution and the original strong solution belongs locally to $W^{2,3}$ and is continuous up to the sphere. The maximum estimate~\cite{GT} applied to both signs of this difference bounds its absolute value by the boundary error. Interior Schauder estimates give $C^{2,\alpha}$ regularity of the uniform limit in the interior for $0<\alpha<1$. Differentiating the original equation and iterating interior estimates gives smoothness.

Let $o$ be any point of the common section. From points of the first approximating graph tending to $o$, follow the lifted maximizing segments a short distance to the future. From points of the second graph do the same to the past. By additivity of length the respective defining equalities persist along these segments. In the limit we obtain a future null segment from $o$ in $\overline P_0\times\R$ and a past null segment from $o$ in $\overline F_0\times\R$. The former also belongs to the closed future set and the latter to the closed past set. Indeed, if $o\le q$, take $q_k\gg q$ tending to $q$. Their projections belong to $I^+(\overline F_0)=F_0$. For the past segment take $p_k\ll p\le o$ and use $I^-(\overline P_0)=P_0$.

The directions of the segments must agree at $o$. Otherwise, choosing $p$ on the past segment and $q$ on the future segment, both distinct from $o$, and rounding the corner would give
\[
  p\in\overline F_0\times\R,\qquad
  q\in\overline P_0\times\R,\qquad p\ll q .
\]
The timelike curve would run from the closed future set to the closed past set, precisely the direction excluded at the outset (Figure~\ref{fig:contact}(b)).

The two segments thus form a single null geodesic lying on both boundaries. It must be orthogonal to the common section at $o$. Otherwise fix a nearby point on the generator in a convex normal neighborhood. Moving $o$ in a suitable tangent direction along the section would give a nonzero first variation of the world function with the other point fixed. Choosing the sign that makes the world function negative would give two timelike related points on the same achronal boundary. Hence the normalized tangent is the null normal determined by the smooth section and our choice of branch. The lengths of the short segments can be chosen locally uniformly. The exponential map along this transverse field now sweeps out a smooth null patch. Its projection onto the spatial coordinates is locally invertible, so the two time graphs coincide on an open neighborhood.

Repeating the transverse section argument at every point of this neighborhood shows that the expansion vanishes everywhere there. In the affinely parametrized Raychaudhuri equation the squared norm of the shear and the null Ricci term are nonnegative and enter with the same sign. Both vanish, and hence the entire null second fundamental form vanishes. Finally, the boundaries are products in the $z$ direction, with the spacelike vector $\partial_z$ tangent to them. On a constant-height slice the product connection restricts to the connection of $M$. Intersecting with this slice proves the assertion in $M$.
\end{proof}

\subsection{Smoothness of the early horizon}

To apply the contact principle to $\partial P$, we still have to find a future set disjoint from $P$ whose boundary meets $\partial P$. On any component extending arbitrarily far into the past, the boundary itself supplies the null geodesic needed to construct such a set.

\begin{prop}\label{prop:early}
There is a finite family of connected components of $\partial P$ whose union contains every point of $\partial P$ on all sufficiently early Cauchy slices. Each component in this family is a closed smooth totally geodesic null hypersurface with compact connected cuts.
\end{prop}
\begin{proof}
If $\partial P$ is empty, take the empty family. Otherwise we first show that every boundary point is the initial point of a future null ray in the boundary. Choose $x_i\in P$ approaching the point and, for each $i$, a $j_i\ge i$ with $x_i\ll\beta(j_i)$. Parametrize the corresponding maximizing segments by $\tau$. A limiting ray lies in $\overline P$. It cannot enter $P$, since then its initial point would also belong to $P$. By achronality of the boundary it is null.

Suppose that $\tau$ is unbounded below on a connected component. Take points on this component receding to the past and draw from each the future ray just constructed. All these rays stay in the component. Passing to a limit of their data on a fixed slice gives a null geodesic $\gamma$ inextendible in both directions. Since the component is closed, $\gamma$ remains in it and is therefore achronal.

The open future set $I^+(\gamma)$ is disjoint from $P$, for otherwise a point of $\gamma$ would belong to $P$. By achronality, $\gamma\subset\partial P\cap\partial I^+(\gamma)$. Within the component under consideration the set of points of contact with $\partial I^+(\gamma)$ is nonempty and relatively closed. By Lemma~\ref{lem:contact} it is also relatively open. Connectedness therefore extends local coincidence to the entire component. Each point of the component now has a smooth totally geodesic neighborhood.

It remains to see why only finitely many such components need be considered. An achronal boundary is locally a Lipschitz time graph~\cite{HE,ONeill}, so its connected components are relatively open in the boundary. The intersection of the boundary with a fixed compact slice is compact and therefore meets only finitely many components. By the existence of the future rays, every component reaching an earlier time must meet this slice. Moving the slice to a time earlier than all the finite lower bounds of $\tau$ on these finitely many components leaves only those on which $\tau$ is unbounded below.

On each remaining component $H$ the null generator field normalized by $\tau$ is smooth. Since $H$ is closed, the generators extend in both directions across every finite slab. Projection along them onto any slice gives a continuous surjection from $H$ onto the cut, which is therefore connected. The slice is transverse to $H$ and the intersection is compact.
\end{proof}

\section{Center Manifold Reduction on Cylinders}\label{sec:center}
\subsection{The reversible equation}

Having obtained a smooth cut of the horizon, we must now choose a family of surfaces approaching the cut. In Section~\ref{sec:scale} we shall use the freedom in this choice to make the divergent terms in our two distance estimates agree in the critical case. In Section~\ref{sec:track} we start instead with a given solution of the expansion equation on a timelike tube. We need to determine its behavior far out on the tube. The two equations, $\Qsp=0$ and $\Qtm=0$, have a common feature when linearized in the critical case.

Indeed, suppose that the principal eigenvalue of the stability operator $L$ is zero and let $e>0$ be the corresponding principal eigenfunction. Then $e$ and $ze$ both solve the linear equation $\cD u=0$, where $\cD=-\partial_z^2+L$. Any linear combination of these solutions has the form $e(x)(a+pz)$. Thus a solution in this family is determined by the coefficient of $e$ and its first derivative at $z=0$. We shall show that the nonlinear equation also admits such a family of solutions. A second-order ordinary differential equation determines how these two quantities vary with $z$. The invariance of the original equation under the reflection $z\mapsto-z$ will allow us to reduce the order of this equation once more.

For the use of a spatial coordinate as an evolution parameter, see Kirchg\"assner~\cite{Kirchgaessner} and Mielke~\cite{Mielke}. We adapt the argument of Chen, Walsh and Wheeler~\cite{CWW}, based on a contraction in weighted spaces, to the case of a closed cross section.

Let $\Gamma$ be a closed Riemannian surface. We write $D_\Gamma$ for the gradient and take $\Delta_\Gamma=\Div_\Gamma D_\Gamma$. On $\Gamma\times\R$ consider the functions $u\in H^k_{\rm loc}$ for which the sum
\[
 \sum_{n\in\mathbb Z} e^{-2\eta|n|}
       \norm{u}_{H^k(\Gamma\times(n,n+1))}^2
\]
is finite. We take this sum as the square of the norm $\|u\|_{k,\eta}$ and denote the resulting space by $X_\eta^k$. Local membership in $H^k$ on the whole cylinder requires the traces from adjacent strips to agree at integer heights. An equivalent norm is the $H^k$ norm of $e^{-\eta\sqrt{1+z^2}}u$ on the whole cylinder.

\begin{prop}\label{prop:center}
Let $(\Gamma,q)$ be a smooth, connected, closed Riemannian surface. Let $Q$ be a smooth second-order quasilinear scalar operator defined near the zero graph on $\Gamma\times\R_z$ and commuting with translations and reflection in $z$. Suppose that
\[
 Q(0)=0,\quad DQ(0)=\cD=-\partial_z^2+L,\quad
 L=-\Delta_q+B\cdot D_\Gamma+c,
\]
where the coefficients are smooth and $L,L^*$ have positive principal eigenfunctions $e,e^*$, respectively, with eigenvalue zero. Normalize them by $\max e=1$ and $\int_\Gamma e^*e=1$, and set $\Pi f=\int_\Gamma e^*f\dd\mu_q$. Integrals over $\Gamma$ with no measure indicated are taken with respect to the area measure of $q$. Then in a neighborhood of $(0,0)$ there are two $C^6$ maps $\Um(a,p)\in C^4(\Gamma)$ and $\Fm(a,p)\in\R$, both even in $p$, such that
\[
 \Pi \Um=a,\quad \Um(0,0)=0,\quad \Um_a(0,0)=e,\quad
 \Fm(0,0)=0,\quad D\Fm(0,0)=0 .
\]
For every local trajectory of
\begin{equation}\label{eq:flow}
                         a'=p,\qquad p'=\Fm(a,p)
\end{equation}
that stays in this neighborhood, $\Um(a(z),p(z))$ is an exact solution of $Q=0$.

More precisely, choose $\eta>0$ sufficiently small and then a sufficiently small cutoff radius $R_c$. Replace $\cN=\cD-Q$ by the operator $\cN_{R_c}$ of \eqref{eq:cutoff}, which still commutes with translations and reflection. For every $d=(a,p)\in\R^2$ there is exactly one $u_d\in X_\eta^8$ satisfying
\[
 \cD u_d=\cN_{R_c}(u_d),\qquad
 (\Pi u_d)(0)=a,\qquad (\Pi u_d)'(0)=p.
\]
For every finite $s$, put $d_s=((\Pi u_d)(s),(\Pi u_d)'(s))$. Then
\begin{equation}\label{eq:translate}
 u_d(x,s+z)=u_{d_s}(x,z).
\end{equation}
The two local maps are the restrictions of $d\mapsto u_d(\cdot,0)$ and $d\mapsto(\Pi u_d)''(0)$ to a neighborhood of the origin.
\end{prop}

\begin{proof}
\emph{The linear equation.}
For a given right-hand side the two initial values determine the component of the solution along the principal eigenfunction. On a complementary subspace we shall see that a bound on the rate of growth at both ends of the cylinder suffices for uniqueness. More precisely, for $\eta>0$ sufficiently small, prescribing zero for the two initial values gives a bounded solution operator $\mathscr{T}:X_\eta^6\to X_\eta^8$ with
\[
        \cD \mathscr{T}f=f,\qquad (\Pi \mathscr{T}f)(0)=(\Pi \mathscr{T}f)'(0)=0 .
\]
The principal component is $e\,j_0$, where $j_0(z)=-\int_0^z(z-s)\Pi f(s)\dd s$. On each half-line, after introducing the weight, the kernels for $j_0$ and $j_0'$ are bounded in absolute value by constant multiples of $t e^{-\eta t}$ and $e^{-\eta t}$, respectively, for $t\ge0$. Both are integrable, so convolution estimates control these two terms. The equation then gives the estimates for higher derivatives.

Write $u=e\Pi u+u^\perp$. Since $L^*e^*=0$ and $Le=0$, the projection $u\mapsto u^\perp$ commutes with $\cD$. Multiplication by a scalar weight depending only on $z$ also commutes with both projections wherever the expressions are defined. We use the adjoint eigenfunction to define the projection because the orthogonal complement of $e$ with respect to the original area measure need not be invariant under $L$.

On the subspace $\Pi u=0$, consider first the equation without the axial weight. Set $u=e v$, $dm=e^*e\dd\mu_q$ and $\mathscr{P}v=e^{-1}L(ev)$. The equation $Le=0$ implies that $\mathscr P$ has no zeroth order term, and $L^*e^*=0$ gives $\int_\Gamma \mathscr{P}v\dd m=0$. Applying the latter identity to $v^2$ yields
\begin{equation}\label{eq:inv}
                   \int_\Gamma v\mathscr{P}v\dd m=\int_\Gamma |D_\Gamma v|^2\dd m.
\end{equation}
Indeed, the product rule gives $\mathscr{P}(v^2)=2v\mathscr{P}v-2|D_\Gamma v|^2$. In the weighted integral the contribution of the drift thus cancels the terms arising from differentiation of the density. On the cylinder we seek a weak solution satisfying $\int_\Gamma v\,dm=0$ on almost every cross section. Integrating by parts in the axial variable gives
\[
 \int_{\R}\!\int_\Gamma v(-v_{zz}+\mathscr{P}v)\,dm\dd z
 =\int_{\R}\!\int_\Gamma (|v_z|^2+|D_\Gamma v|^2)\,dm\dd z.
\]
The bilinear form obtained by integration by parts with respect to $dm\,\dd z$ is bounded on $H^1\times H^1$. The density $e^*e$ is smooth and positive on the compact cross section, and differentiating it only introduces bounded drift coefficients. The form need not be symmetric. Subtracting the mean on each cross section in a smooth approximation, we see by density that the identity above holds on the diagonal of the form.

By the Poincar\'e inequality on $\Gamma$, the form is coercive on the closed subspace of $H^1$ with zero mean on almost every cross section. The Lax--Milgram theorem therefore gives an inverse on this subspace. To see that the solution satisfies the full weak equation it remains to test against functions of $z$ alone. For such tests the axial term vanishes since $\int_\Gamma v\dd m=0$, the transverse term vanishes since $\int_\Gamma\mathscr P v\dd m=0$, and the right-hand side vanishes since $(f-e\Pi f)/e$ has zero mean with respect to $\dd m$.

Apply interior elliptic estimates on each unit strip using a slightly larger strip, square the estimates and sum. This gives boundedness from $H^6$ to $H^8$. Now put $\omega(z)=\eta\sqrt{1+z^2}$. Conjugating by $e^{-\omega}$ preserves the complementary subspace and adds
$-2\omega'\partial_z-\omega''-(\omega')^2$
to $-\partial_z^2$. The coefficients and all their derivatives needed for the $H^6$ estimate are $O(\eta)$. Thus the perturbation has operator norm $O(\eta)$ from $H^8$ to $H^6$. Composing with the unweighted inverse and summing the Neumann series for small $\eta$ gives the inverse on the weighted complementary subspace. Together with the two zero initial values on the principal component, this proves uniqueness for the full equation. Since the weighted spaces are nested, uniqueness also shows that the inverses for different weights agree on their common domain.

\emph{A cutoff that commutes with translations.}
If we are to recover a solution from its two data on any cross section, a translate of the solution must satisfy the same equation. A cutoff applied directly to the weighted norm would single out the section $z=0$. We therefore apply a cutoff separately on intervals of fixed length and average over their centers.

Let $\cN(u)=\cD u-Q(u)$. On a bounded cylinder of fixed length the multiplication and composition theorems for Sobolev spaces in dimension three give a smooth map $\cN:H^8\to H^6$ near zero, with vanishing constant and linear terms. Choose a smooth cutoff $\chi$ equal to one on $[0,1]$ and zero on $[4,\infty)$. Let $\zeta$ be a smooth nonnegative even function of integral one supported in $(-1,1)$. Set $I_t=(t-2,t+2)$ and define
\begin{equation}\label{eq:cutoff}
 \cN_{R_c}(u)(x,z)=\int_\R \zeta(z-t)
 \chi\left(\frac{\norm{u}_{H^8(\Gamma\times I_t)}^2}{R_c^2}\right)
       \cN(u|_{I_t})(x,z)\dd t .
\end{equation}
The norms here are taken in the product metric. Choose $R_c$ so that the local map is defined on the ball of radius $3R_c$, and set the integrand equal to zero whenever the norm reaches or exceeds $2R_c$. For fixed $t$ the factor $\zeta(z-t)$ makes the integrand vanish near both ends of $I_t$. We can therefore extend it by zero outside $\Gamma\times I_t$ before differentiating in $(x,z)$. The evenness of the kernel and the invariance of the product norms imply that the resulting operator commutes with translations and reflection.

Where the derivative of $\chi$ can be nonzero the local graph $v$ satisfies $\|v\|_{H^8}\le2R_c$, and
\[
 \left|D\left(\frac{\|v\|_{H^8}^2}{R_c^2}\right)[h]\right|
 \le 4R_c^{-1}\|h\|_{H^8},\qquad
 \|\cN(v)\|_{H^6}\le C R_c^2.
\]
Since $\cN$ vanishes to at least second order at zero, even the term in which the derivative falls on the cutoff is $O(R_c)$. Thus the entire first derivative of the local map is $O(R_c)$. Each higher derivative of fixed order is also bounded, with a bound that may depend on $R_c$. On $(n,n+1)$ the value of $\cN_{R_c}(u)$ depends only on $u$ over $(n-3,n+4)$. The ratios of the weights on this larger interval are uniformly bounded. It follows that
\[
 \norm{\cN_{R_c}(u)-\cN_{R_c}(v)}_{6,\eta}\le C_\eta R_c\norm{u-v}_{8,\eta}.
\]
Denote by $N_j$ the operator obtained by taking the $j$th derivative of each local map under the integral. For $j\ge1$ we have
\[
 \norm{N_j(u)[h_1,\dots,h_j]}_{6,\sum\eta_i}
 \le C_{j,R_c}\prod_i\norm{h_i}_{8,\eta_i}.
\]
To verify this estimate, let $I_n^*=(n-3,n+4)$ and denote the $H^8$ norm of $h_i$ on the enlarged strip $\Gamma\times I_n^*$ by $H_{i,n}$. On the unit strip the resulting term has $H^6$ norm at most $C_{j,R_c}\prod_i H_{i,n}$. Indeed, the range of integration in $t$ has bounded length, multiplication by the translated smooth kernel is uniformly bounded on $H^6$, and the integrand vanishes near the moving boundary before extension by zero. Multiplication by $e^{-(\sum\eta_i)|n|}$ distributes the weight among the factors. The enlarged strips have bounded overlap, so each weighted sequence has bounded $\ell^2$ norm and hence bounded $\ell^\infty$ norm. Taking the $\ell^2$ norm of one factor and the $\ell^\infty$ norms of the others gives the estimate.

Taylor's formula with integral remainder on each enlarged strip gives the same estimate for $N_j(u+v)-N_j(u)$ with one additional factor $v$ and its weight. If we also subtract the linear term, the estimate for the remainder requires two such factors. Thus we must adjust the weight as we differentiate.

Choose $\eta$ so that the linear estimates hold for $\eta,\ldots,9\eta$, and then choose $R_c$ so that $\mathscr{T}\cN_{R_c}$ has Lipschitz constant less than $1/2$ for each of these weights. For $d=(a,p)$ we solve
\begin{equation}\label{eq:fixed}
                   u_d=e(a+p z)+\mathscr{T}\cN_{R_c}(u_d).
\end{equation}
The contraction mapping theorem gives a unique solution of the cutoff equation in $X_\eta^8$ with the two prescribed projected initial values. The solution is Lipschitz in $d$ and agrees with the solutions obtained in each of the larger spaces above.

\emph{Dependence on the initial values.}
Two variations growing like $e^{\eta|z|}$ may have a product growing like $e^{2\eta|z|}$. To account for this in differentiating the solution, write $X_j=X_{j\eta}^8$ and $A_d=I-\mathscr{T}N_1(u_d)$. On each $X_j$ in use the inverse of $A_d$ has norm at most two. Formal differentiation of \eqref{eq:fixed} gives the following multilinear maps. Set $\mathscr{V}_1=A_d^{-1}[e(\delta a+\delta p\, z)]$ and, for $2\le j\le6$, set
\[
 \mathscr{V}_j=A_d^{-1}\mathscr{T}
      \sum_{\pi:\,|\pi|\ge2} N_{|\pi|}(u_d)
       [\mathscr{V}_{|B|}:B\in\pi] .
\]
Here $\pi$ ranges over the partitions of the $j$ directions of variation into at least two blocks, with the arguments in each block taken in their original order. For a multilinear map we take the supremum of $\|\,\cdot\,\|_{X_j}$ over unit directions. Following Vanderbauwhede and Iooss~\cite{VI}, we prove by induction on this family of weighted spaces that these maps give the indicated derivatives.

First, on compact sets of parameters $\mathscr{V}_j$ is bounded in $X_j$, since each block of $\pi$ carries its size times $\eta$ as weight and the weights sum to $j\eta$. Subtract the equations at $d+\Delta d$ and $d$. Set aside the term in which $\mathscr{T}N_1(u_d)$ acts on the unknown increment. Each remaining term involves either an increment of a coefficient acting on the bounded map $\mathscr{V}_j$ or the increment of a smaller block. By the contraction estimate the increment of $u_d$ is $O(|\Delta d|)$ in $X_1$. Suppose inductively that the increment of a block of size $i<j$ is $O(|\Delta d|)$ in $X_{i+1}$. Then all the remaining terms are $O(|\Delta d|)$ in $X_{j+1}$. Applying $A_d^{-1}$ gives the same bound for the increment of $\mathscr{V}_j$ in $X_{j+1}$.

Now let $\Delta u=u_{d+\Delta d}-u_d$. By \eqref{eq:fixed},
\[
 A_d\big(\Delta u-\mathscr{V}_1[\Delta d]\big)
 =\mathscr{T}\big(\cN_{R_c}(u_d+\Delta u)-\cN_{R_c}(u_d)-N_1(u_d)[\Delta u]\big).
\]
The right-hand side is $O(|\Delta d|^2)$ in $X_2$. Suppose we have obtained the corresponding remainder estimates for blocks of size less than $j$. To identify the terms linear in $\Delta d$ in the increment of $\mathscr{V}_j$, consider the block containing the new argument $\Delta d$. If it shares a block with an old argument, the term comes from differentiating the corresponding lower order factor. If it forms a singleton, the term comes from differentiating a coefficient. In particular, when all $j$ old arguments form a single block, the singleton comes from differentiating $N_1(u_d)$ in $A_d$ on the left. Thus every partition in the definition of $\mathscr{V}_{j+1}$ occurs exactly once.

To estimate the remaining terms, expand each difference of products one factor at a time. Two first differences require an additional weight of $2\eta$. The strip estimates give the same additional weight for the Taylor remainder of a coefficient, as does the induction hypothesis for the remainder of a smaller block. If more factors vary, retain just two differences and estimate the other factors at one or the other parameter value with their original weights. Moving the unknown term involving $\mathscr{T}N_1(u_d)$ to the left gives
\[
 \|\Delta \mathscr{V}_j-\mathscr{V}_{j+1}[\cdot,\Delta d]\|_{X_{j+2}}
 \le C|\Delta d|^2,\qquad 1\le j\le5.
\]
Continuity of $\mathscr{V}_6$ follows from its Lipschitz estimate. Since $X_j\subset X_{j+1}$, this proves that $d\mapsto u_d$ is $C^6$ with values in $X_8$.

\emph{Recovery of the original equation.}
Put $\Um(d)=u_d(\cdot,0)$ and $\Fm(d)=(\Pi u_d)''(0)$. By local Sobolev embedding, restriction to the cross section and evaluation of the second derivative of the projection are bounded operations on the spaces above. The maps therefore have the required regularity. At $d=0$ the first variation is $e(\delta a+\delta p\, z)$, giving the initial values in the proposition. Reflection takes $(a,p)$ to $(a,-p)$ and leaves both the trace and the second derivative at zero unchanged. By uniqueness both maps are even in $p$.

Comparing overlapping strips before and after translation shows that translation by $s$ has norm at most $C_\eta e^{\eta|s|}$ on the space with weight $\eta$. Every finite translate therefore still belongs to $X_\eta^8$. Since the cutoff equation is translation invariant, the translated initial values determine this solution uniquely. This proves \eqref{eq:translate}. Consequently $a(z)=\Pi u_d(z)$ and $p(z)=a'(z)$ satisfy \eqref{eq:flow}, and $u_d(\cdot,z)=\Um(a(z),p(z))$.

Finally, if the initial values are sufficiently small, the $H^8$ norm of the solution on $|z|<4$ is small enough that the cutoff in \eqref{eq:cutoff} is inactive for $|z|<1$. Given a local trajectory of \eqref{eq:flow} in the stated neighborhood, take its data at any point as initial values and solve \eqref{eq:fixed} again, with that point as the new origin. By uniqueness for the ordinary differential equation the projection and its derivative agree locally with the given trajectory. Thus the graph recovered along the trajectory satisfies $Q=0$ throughout the interval.
\end{proof}

\subsection{The equation for the squared velocity and its continuation through zero}

On a monotone arc of a trajectory we can use the position $a$ as independent variable. Writing an equation for the velocity $p$ in this way would require division by $p$. Yet we need to know precisely where $p$ vanishes. If we use $G=p^2$ instead, the factor $p$ introduced by differentiation cancels the denominator. Moreover, by reflection symmetry, $a$ and $G$ determine the acceleration. For $G\ge0$ put $\Uh(a,G)=\Um(a,\sqrt G)$ and $\Fh(a,G)=\Fm(a,\sqrt G)$. Both maps admit $C^3$ extensions across $G=0$. Indeed, for an even function $f$ we have
\[
 \partial_G f(\sqrt G)=\tfrac12\int_0^1 f''(t\sqrt G)\dd t .
\]
Iterating this formula, we see that $i$ derivatives in $a$ and $j$ in $G$, with $i+j\le3$, require at most $i+2j\le6$ derivatives of the original map. For $G<0$ take a linear combination of the four values at $-jG$, $1\le j\le4$, with coefficients chosen so that $\sum c_j(-j)^l=1$ for $0\le l\le3$. The derivatives through order three then agree at zero. We shall use this extension both to construct the spatial foliation and to study the trajectories that turn back.

In particular, on an interval where $p\ne0$, the identity $dG/da=2p\,p'/a'$ gives
\begin{equation}\label{eq:squared}
  \frac{dG}{da}=2\Fh(a,G),\qquad G=p^2.
\end{equation}
Conversely, if $G>0$ solves this equation, either choice $a'=\sqrt{G(a)}$ or $a'=-\sqrt{G(a)}$ gives $a''=\Fh(a,G(a))$. At a turning point the original two-dimensional system determines how the trajectory continues. A solution of the scalar equation may take negative values, a fact we shall use in the comparison. Only on intervals where $G\ge0$ do we interpret it as the square of an actual velocity.

\section{The Busemann Function and the Comparison of Distances}\label{sec:scale}

We return to the past set $P$ of Lemma~\ref{lem:ray}. Our aim is to bound $A-b$ from above on $P$. We first consider the problem on a single Cauchy hypersurface, where we can compare the two distances on successive members of the same family of surfaces approaching the horizon. We shall then show that the same bound holds throughout $P$.

Choose a Cauchy slice $S$ meeting $P$, early enough that Proposition~\ref{prop:early} applies also to a slightly later slice. Let $N$ be the future unit normal to $S$, put $K(X,Y)=g(\nabla_XN,Y)$, and denote the covariant derivative on $S$ by $D$. Let $H$ be a connected component of $\partial P$ meeting $S$. On the cut $\Gamma=H\cap S$ choose the unit normal $\nu$ in $S$ so that $N+\nu$ is tangent to the generators of $H$. A sufficiently small positive normal displacement along $\nu$ takes the cut into $P$. Indeed, this side of the cut lies below the time graph that locally represents the null hypersurface $H$.

\subsection{The stability operator and the distance inequalities}\label{sec:stability}

On a smooth two-dimensional surface in $S$, choose a unit normal $\tilde\nu$ to be the outward normal. The expansion $\theta_+$ along the future outward null normal $N+\tilde\nu$ is the sum of the Riemannian mean curvature in $S$ and the trace of $K$ on the tangent space of the surface, $\tr_S K-K(\tilde\nu,\tilde\nu)$. Since $H$ is totally geodesic, $\theta_+=0$ on $\Gamma=H\cap S$. Thus $\Gamma$ is a \emph{marginally outer trapped surface} (MOTS) in $S$~\cite{AMS05,AMS,AMetzger,Eichmair}. Let $s$ denote signed normal distance from $\Gamma$ in $S$, positive along $\nu$, towards $S\cap P$. Linearizing $\theta_+$ for normal graphs $s=f(x)$ at the zero graph gives the \emph{MOTS stability operator}~\cite{AMS,GSchoen}
\[
       L=-\Delta_\Gamma+2K(\nu,D_\Gamma\,\cdot\,)+c(x).
\]
To fix the sign of the first-order term, let $\mathrm{II}$ be the second fundamental form of $\Gamma$ in $S$ with respect to $\nu$. Under a variation with velocity $f\nu$, the first variation of the Riemannian mean curvature is
\[
 -\Delta_\Gamma f-(|\mathrm{II}|^2+\Ric_S(\nu,\nu))f .
\]
Extend $\nu$ by parallel transport along the normal geodesics in $S$. The first variation of the unit normal to the deformed surface is $-D_\Gamma f$. In differentiating $\tr_S K-K(\tilde\nu,\tilde\nu)$, the displacement of the base point along $f\nu$ contributes $f\,\tr_\Gamma(\nabla^S_\nu K)$, and the variation of the two normal arguments contributes $2K(\nu,D_\Gamma f)$. Thus $c=\tr_\Gamma(\nabla^S_\nu K)-|\mathrm{II}|^2-\Ric_S(\nu,\nu)$. In the presence of the drift term $L$ need not be self-adjoint. Nevertheless, the Krein--Rutman argument of Andersson, Mars and Simon~\cite{AMS} gives a real simple principal eigenvalue $\lambda$ and smooth positive principal eigenfunctions $e,e^*$ of $L,L^*$, respectively. We normalize them as in Proposition~\ref{prop:center}.

How does the expansion of a surface enter the distance estimates? For now, take any foliation $\Gamma_r=\{\sigma=r\}$ of a thin tubular neighborhood of $\Gamma$ for which $r$ increases along $\nu$, so that $\partial_s\sigma>0$. If $f'(r)<0$, the vector $-D(f\circ\sigma)/\sqrt{1+|D(f\circ\sigma)|^2}$ approaches the unit normal to the leaf as $-f'$ tends to infinity. Dividing numerator and denominator by $-f'$ shows that the slope enters this expression only through $Z=(-f')^{-2}$. Accordingly, for a general scalar function $Z$ of $r$, set
\begin{align}
 \mathcal{V}&=\frac{D\sigma}{\sqrt{|D\sigma|^2+Z(\sigma)}},&
 \cJ(\mathcal{V})&=\Div \mathcal{V}+\tr K-K(\mathcal{V},\mathcal{V}),\nonumber\\
 \cJ(\mathcal{V})&=E_0(y,Z)-C(y,Z)Z',&
 C(y,Z)&=\frac{|D\sigma|^2}{2(|D\sigma|^2+Z)^{3/2}},\qquad
 \mathcal R=E_0/C .\label{eq:leaf}
\end{align}
Here $E_0$ is the value of $\cJ$ at $y\in\Gamma_r$ computed with $Z$ held constant. Indeed, the only term containing $Z'$ in the divergence comes from differentiating $(|D\sigma|^2+Z)^{-1/2}$, and its coefficient is precisely $-C$. In a sufficiently thin neighborhood, for $\delta$ small and $|Z|\le2\delta$, we have $C\ge c_0>0$ and $\mathcal R$ is uniformly Lipschitz in $Z$. At $Z=0$ the vector $\mathcal V$ is the unit normal to the leaf and $E_0$ is its outward expansion. When we vary the foliation we shall indicate the dependence of these quantities on it by a subscript $\sigma$.

Now put $m_j(r)=\min_{\Gamma_r}b_j$ and, for a point $p_i$ in the past, put $M_i(r)=\max_{\Gamma_r}d(p_i,\cdot)$. We consider these functions on intervals where $j-m_j$ and $M_i$, respectively, are positive. For fixed indices, $m_j$ is locally semiconcave and $M_i$ locally semiconvex~\cite{AGH,CS,GHorta}. Indeed, near the compact set of extremizers on a compact subinterval the relevant segments have lengths bounded away from zero, so short segments give supports as in Lemma~\ref{lem:diverge}. Write the leaves as $y=\Psi(r,x)$ with $x\in\Gamma$ and $\Psi$ of class $C^2$. At an extremizer, keep the corresponding $x$ fixed and restrict the support to the curve $r\mapsto\Psi(r,x)$. This gives the required one-sided bounds on second derivatives in $r$.

To make use of the curvature condition we now take longer segments in the construction of the supports. Consider first a point where $b_j$ attains its minimum on a leaf. The distance from a nearby point to the midpoint of the maximizing segment, plus the remaining length, supports the distance to $\beta(j)$ from below. Subtracting this function from $j$ gives an upper support for $b_j$. Since $b_j$ is at least its minimum on each nearby leaf, this is also an upper support for $m_j\circ\sigma$. Similarly, at a maximum of the distance from $p_i$, a lower support for the distance is bounded above on each nearby leaf by the corresponding maximum. The two Hessian comparisons therefore go in opposite directions.

Let $f$ be $m_j$ or $M_i$, and suppose $f$ is twice differentiable in the sense of Alexandrov at $r$ with $p_0=-f'>0$. Put $Z=p_0^{-2}$. Choose an extremizer $y_0\in\Gamma_r$ and denote the midpoint of the corresponding maximizing segment by $q$. The two supports~\cite{GHorta} are $\tilde d(y)=j-d(y,q)-d(q,\beta(j))$ and $\tilde d(y)=d(p_i,q)+d(q,y)$. The first touches $f\circ\sigma$ from above and the second from below. The segment from $y_0$ to $q$ continues beyond $q$ as a maximizing segment, so $q$ is not a cut point of $y_0$. The maximizer between the two points is unique and the points are nonconjugate. Both properties persist under reversal of the segment, so the supports are smooth near $y_0$~\cite{BEE}. They increase at unit rate towards the future along their respective segments. Thus in either case $\nabla\tilde d$ is a past unit timelike vector. Put $\alpha=N\tilde d=\sqrt{1+|D\tilde d|^2}$. At the point of contact $-D\tilde d/\alpha=\mathcal V$, and the eikonal equation and the formula for the Hessian on the slice give
\[
 \Box \tilde d=(g_S^{ab}-\mathcal{V}^a\mathcal{V}^b)(D^2_{ab}\tilde d-\alpha K_{ab}),
 \qquad \cJ(-D\tilde d/\alpha)=-\Box \tilde d/\alpha .
\]
To verify the first identity, temporarily denote the spacetime Hessian of $\tilde d$ by $H$. Differentiating $g(\nabla\tilde d,\nabla\tilde d)=-1$ gives $H(\nabla\tilde d,\cdot)=0$. Since $\nabla\tilde d=-\alpha N+D\tilde d$, we have $H(N,N)=H(D\tilde d,D\tilde d)/\alpha^2$. The tangential part of $H$ on $S$ is $D^2\tilde d-\alpha K$, so taking the spacetime trace gives the first identity. For the second, the divergence of $-D\tilde d/\alpha$ at contact is $-(g_S^{ab}-\mathcal{V}^a\mathcal{V}^b)D^2_{ab}\tilde d/\alpha$. Adding the two terms involving $K$ gives the result. Here we have taken the divergence of the vector field formed from $\tilde d$ itself. This field agrees at contact with the field formed from $f\circ\sigma$, but their derivatives need not agree.

Under the timelike convergence condition, integration of the timelike Raychaudhuri inequality~\cite{Wald} from a vertex bounds the expansion of the timelike geodesics issuing from it by $3/s$ before the cut point, where $s$ is proper time from the vertex. Our vertex is the midpoint, so $s$ is half the total length. Taking account of the two time orientations gives $\Box\tilde d\le6/(j-m_j)$ for the first support and $\Box\tilde d\ge-6/M_i$ for the second.

Now use the second-order Taylor polynomial of $f$ to compute the first derivative at contact of the field formed from $f\circ\sigma$. Its value under $\cJ$ is $E_0-CZ'$. The coefficient of the Hessian in $\cJ(-D\tilde d/\alpha)$ is negative definite. Hence the upper support gives $E_0-CZ_m'\ge-6/(j-m_j)$, and the lower support gives $E_0-CZ_M'\le6/M_i$. Here $Z_m$ and $Z_M$ correspond to $m_j$ and $M_i$, respectively, and primes denote differentiation with respect to the original radius $r$. Combining these estimates with \eqref{eq:leaf} yields
\begin{equation}\label{eq:twoBV}
 Z_m'\le\mathcal R(y,Z_m)+\frac{6}{c_0(j-m_j)},\qquad
 Z_M'\ge\mathcal R(y,Z_M)-\frac{6}{c_0 M_i}.
\end{equation}
Thus \eqref{eq:twoBV} holds at almost every radius where $p_0=-f'>0$ and $0<Z\le\delta$. We can choose the extremizers independently at different radii. Here we have applied timelike convergence directly to timelike geodesics in $M$. In Section~\ref{sec:boundary} the same hypothesis gave null convergence in the product, since a null vector with nonzero vertical component projects to a timelike vector in $M$.

\subsection{Comparison for functions of bounded variation in one dimension}

We cannot yet integrate \eqref{eq:twoBV}. A change in the point at which an extremum is attained can cause the slope to jump, and an almost everywhere inequality gives no bound on the size of a jump. By following the two functions in opposite directions we can arrange for the singular part of the derivative of $Z$ to have the desired sign in both comparisons. Whichever direction we follow, the slope itself is always computed with respect to the original radius $r$.

\begin{lemma}[Direction of comparison for BV functions]\label{lem:bv}
Take $r=r_0+s$ if $f$ is locally semiconcave and $r=r_0-s$ if $f$ is locally semiconvex. Define $p_0(s)=-f'(r(s))$ almost everywhere. Then $p_0$ is locally of bounded variation and the singular part of its derivative is nonnegative. On any interval where both traces of $p_0$ exceed $\delta^{-1/2}$, the singular part of the derivative of $Z=p_0^{-2}$ is nonpositive.

Let $v$ be locally of bounded variation. Suppose the singular part of its derivative is nonpositive and the density of the absolutely continuous part satisfies
\[
 v'_a\le L_0|v|+\epsilon_0\quad\text{a.e.},\qquad L_0,\epsilon_0\ge0.
\]
If $y'=L_0|y|+\epsilon_0$ and $v(0+)\le y(0)$, then $v(s\pm)\le y(s)$ at every interior point $s>0$. At a finite right endpoint the same assertion holds for the left trace whenever it exists.
\end{lemma}
\begin{proof}
Subtracting a suitable quadratic function from a locally semiconcave function gives, locally, a concave function, whose derivative is nonincreasing. Adding a suitable quadratic function to a locally semiconvex function gives a convex function. In this case we follow the radius in the reverse direction, so the derivative with respect to $r$ is again nonincreasing as a function of $s$. Multiplying by $-1$ and restoring the affine terms, we obtain in both cases
\[
 Dp_0=(p_0)'_a\,ds+D^cp_0+
 \sum_{s\in J_{p_0}}(p_0(s+)-p_0(s-))\,\delta_s ,
 \qquad D^cp_0\ge0,\quad p_0(s+)\ge p_0(s-).
\]
Here $D^c$ denotes the nonatomic singular part, or Cantor part, and $J_{p_0}$ is the jump set~\cite{AFP}. Extend $t^{-2}$ smoothly from $t\ge\delta^{-1/2}$ and apply the one-dimensional chain rule of Vol'pert~\cite{Volpert} (see also~\cite{AFP}). We obtain
\[
 \begin{split}
 Z'_a&=-2p_0^{-3}(p_0)'_a,\qquad
 D^cZ=-2\widetilde p_0^{-3}D^cp_0\le0,\\
 Z(s+)-Z(s-)&=p_0(s+)^{-2}-p_0(s-)^{-2}\le0.
 \end{split}
\]
The tilde denotes the precise representative off the jump set.

Let $q=v-y$. The singular part of its derivative is nonpositive. To treat the positive part of $q$, choose smooth nondecreasing functions $\zeta_\epsilon$ vanishing on $(-\infty,0]$, with $0\le\zeta_\epsilon'\le1$ and $\zeta_\epsilon(t)\to t_+$. Then the Cantor part of $D\zeta_\epsilon(q)$ is $\zeta_\epsilon'(\widetilde q)D^cq\le0$ and each jump is nonpositive. On $\{q>0\}$ we have $q'_a\le L_0(|v|-|y|)\le L_0q$, so as measures
\[
 D\zeta_\epsilon(q)\le L_0q_+\,ds .
\]
Pairing $\zeta_\epsilon(q)$ with the derivative of a test function and using dominated convergence on compact sets gives $Dq_+\le L_0 q_+\,ds$. Thus $e^{-L_0s}q_+$ has a nonincreasing representative. Its initial right trace is zero, so both traces vanish throughout, as required.
\end{proof}

\paragraph{Continuation of the comparison.}
The distance in the first application is $j-m_j$ and in the second it is $M_i$. With the directions prescribed in the lemma, both distances have derivative $p_0$ with respect to $s$. Start at a point of differentiability where the distance is positive and $p_0>\delta^{-1/2}$. For a semiconvex or semiconcave function the two traces of the derivative agree at such a point. On the maximal interval where both traces remain above the threshold, the distance is absolutely continuous on every compact subinterval and therefore increases in the chosen direction. Thus the errors inversely proportional to the distances in \eqref{eq:twoBV} never exceed their initial values.

Suppose the comparison gives $Z\le\delta'<\delta$ all the way up to an interior endpoint. Since the distance is still positive there, local semiconvexity or semiconcavity for the fixed index ensures that both traces of the derivative are finite. The left trace of $p_0$ at the endpoint is at least $(\delta')^{-1/2}$ and the right trace is at least as large. The existence of the one-sided limits then allows us to continue the comparison across the endpoint. In the direction of decreasing radius we need only continue as far as any prescribed positive radius.

\begin{lemma}\label{lem:sign}
For each cut considered above, $\lambda\ge0$.
\end{lemma}
\begin{proof}
Take the leaves $s=r e(x)$. Since $|D\sigma|=1/e$ at $r=0$, we have, by $Le=\lambda e$ and \eqref{eq:leaf},
\[
 E_0(y,0)=\lambda re+O(r^2),\qquad
 C(y,0)=e/2+O(r),\qquad
 \mathcal R(y,Z)=2\lambda r+O(r^2+|Z|).
\]
We first show how to make the initial value of $Z_m$ arbitrarily small. For any increasing family of surfaces as above with initial leaf $\Gamma$, there are points of differentiability $r_i\to0+$ and indices $j_i\to\infty$ such that both $-m_{j_i}'(r_i)\to\infty$ and $j_i-m_{j_i}(r_i)\to\infty$. Indeed, by Lemma~\ref{lem:ray} and compactness, $m(r)=\min_{\Gamma_r}b$ tends to infinity as $r\downarrow0$. Choose a sequence of right endpoints tending to zero. For each of them choose a smaller positive left endpoint at which $m$ exceeds its value at the right endpoint by at least $2i$. Once the interval is fixed, we can take $j_i$ so large that $m_{j_i}$ approximates $m$ uniformly to within $1/2$ and all the corresponding distances exceed $i$. The intervals can be taken arbitrarily close to $\Gamma$, with length less than one, and the indices can be taken increasing. Since $m_{j_i}$ decreases by at least $2i-1$ between the two endpoints, absolute continuity gives a point of differentiability where $-m_{j_i}'\ge i$ for all sufficiently large $i$.

Suppose $\lambda<0$. In a sufficiently thin neighborhood, for $0\le Z\le\delta$ we have $\mathcal R\le\lambda r+L_0 Z$. By the first inequality of \eqref{eq:twoBV} and the sign of the singular part, $Z=Z_m$ satisfies, in the direction of increasing radius,
\[
                  dZ\le(\lambda r+L_0Z+\eps_i)\dd r,\qquad \eps_i\to0.
\]
Dropping the negative term for the moment and applying Lemma~\ref{lem:bv}, we obtain $Z(r)\le e^{L_0(r-r_i)}(Z(r_i)+\eps_i(r-r_i))$. Hence $Z=o(1)$ uniformly up to a fixed small radius. Indeed, for large $i$ the bound is less than $\delta/2$, and $p_0$ cannot jump downwards. For a fixed index the one-sided slopes are finite by local semiconcavity wherever the distance is positive, so the preceding continuation argument applies up to the fixed radius. Now retain the negative term in the original inequality. Since $Z$ tends to zero uniformly, the integral of the term involving $Z$ is $o(1)$. At fixed $r>0$ we obtain $0\le Z(r)\le\lambda r^2/2+o(1)$, a contradiction.
\end{proof}

\subsection{A common foliation for the two distances}

We must now decide which family of surfaces to use. In Section~\ref{sec:bounds} we shall subtract the inverse square roots of the two comparison functions $g_+$ and $g_-$ for the slopes and integrate the difference down to radius zero. The accuracy we need thus depends on how rapidly these functions approach zero. When $\lambda>0$, an error of $O(r^3)$ in approximating $g_\pm$ by $\lambda r^2$ leaves $g_-^{-1/2}-g_+^{-1/2}$ bounded. When $\lambda=0$, however, the linear term in the expansion of $\mathcal R$ for $s=re$ vanishes. The $O(r^2)$ remainder alone gives too little information for this comparison. We shall use the equation $\Qsp=0$ on the spatial product cylinder to choose a foliation for which we can use the very same comparison function in both inequalities.

\begin{lemma}\label{lem:scale}
In a tubular neighborhood $0\le r\le l$ one can choose an increasing $C^2$ family of surfaces and two $C^1$ functions $g_\pm$ vanishing at zero, with $|g_\pm|<\delta/4$, such that for $0\le Z\le\delta$ and $y\in\Gamma_r$,
\begin{align}
 \mathcal R(y,Z)&\le g_+'(r)+L_0|Z-g_+(r)|,\nonumber\\
 \mathcal R(y,Z)&\ge g_-'(r)-L_0|Z-g_-(r)|.\label{eq:guards}
\end{align}
If $\lambda>0$ we may take $g_\pm=\lambda r^2\pm A_0r^3$. If $\lambda=0$ we may take $g_+=g_-=g$.
\end{lemma}
\begin{proof}
Suppose first that $\lambda>0$ and again take $s=re$. As long as $A_0l<\lambda/2$ we have $|g_\pm|\le 3\lambda r^2/2$. The preceding expansion then gives $|\mathcal R(y,g_\pm)-2\lambda r|\le C_*r^2$ with $C_*$ independent of $A_0$. First choose $3A_0>C_*$ and then decrease $l$ so that all the smallness conditions hold. Since $g_\pm'=2\lambda r\pm3A_0r^2$, the two inequalities hold at $Z=g_+$ and $Z=g_-$, respectively. Lipschitz continuity gives \eqref{eq:guards} for general $Z$.

Now suppose $\lambda=0$. To make the two comparison functions agree, we ask that the leaves, moving at a suitable rate as $z$ increases, sweep out a graph of zero expansion. For a graph $s=f(x,z)$ in the Riemannian product $S\times\R_z$, take its mean curvature with respect to the unit normal pointing towards increasing $s$ and add the tangential trace of $K$, extended by zero in the $z$ direction. Denote this operator by $\Qsp$. The product connection gives the linearization $-\partial_z^2+L$ at the zero graph. Both the metric and the extended $K$ are invariant under translation and reflection in $z$, so Proposition~\ref{prop:center} applies. Using the leaf parameter $r$ for the position on the reduced trajectory, solve the scalar initial value problem and define the leaves by
\[
 g'=2\Fh(r,g),\quad g(0)=0,\qquad
 s=w_{\rm sp}(x,r)=\Uh(r,g(r))(x).
\]
Since $\Fh(0,0)=0$, we have $\partial_r w_{\rm sp}(\cdot,0)=e$. This derivative remains uniformly bounded away from zero near the origin, so $\sigma(x,w_{\rm sp}(x,r))=r$ defines the inverse function $\sigma$. Wherever $g(r)>0$, we can indeed move through the leaves at the rate $\sqrt{g(r)}$. However, we shall only know that $g$ is positive once we have estimated the distances. We therefore prove in the next lemma that for either sign of $g$,
\[
 \big|\mathcal R_\sigma(y,g(r))-g'(r)\big|\le C\max\{-g(r),0\}.
\]
For $Z\ge0$ we have $\max\{-g(r),0\}\le |Z-g(r)|$. Combining the last estimate with the Lipschitz bound in the last argument of $\mathcal R_\sigma$ for this fixed foliation gives \eqref{eq:guards} with $g_+=g_-=g$.
\end{proof}

\begin{lemma}[The residual after a change of initial data]\label{lem:restart}
Let $g,w_{\rm sp}$ and $\sigma$ be as above for $\Qsp$. Then uniformly on the leaves near $\Gamma$,
\[
 \mathcal R_\sigma(y,g(r))=g'(r)\quad(g(r)\ge0),\qquad
 |\mathcal R_\sigma(y,g(r))-g'(r)|\le C|g(r)|\quad(g(r)<0).
\]
\end{lemma}
\begin{proof}
The expression $\mathcal R_\sigma$ involves second derivatives of $\sigma$. If we kept the leaves fixed and varied only the last argument of $\mathcal R_\sigma$, we could no longer appeal to the equation for the graph swept out by the leaves. We therefore construct the corresponding family of surfaces anew for each choice of initial value.

Fix $r$ and let $G$ be sufficiently small in absolute value, of either sign. Solve the local initial value problem
\[
 g_{r,G}'(t)=2\Fh(t,g_{r,G}(t)),\qquad g_{r,G}(r)=G .
\]
Set
\[
 \begin{split}
 w_{r,G}(x,t)&=\Uh(t,g_{r,G}(t))(x),\\
 \sigma_{r,G}(x,w_{r,G}(x,t))&=t,\qquad
 y_{r,G}(x)=(x,w_{r,G}(x,r)).
 \end{split}
\]
By positivity of $e$ and compactness of the cut, the transverse derivative $\partial_t w_{r,G}$ has a uniform positive lower bound for small $r,G$. Write the residual as
\begin{equation}\label{eq:Phi}
 \Phi(r,x,G)=
 \mathcal R_{\sigma_{r,G}}\big(y_{r,G}(x),G\big)-2\Fh(r,G).
\end{equation}

If $G>0$, then $g_{r,G}$ is positive near $r$. Taking $dt/dz=\sqrt{g_{r,G}(t)}$ gives $d^2t/dz^2=\Fh(t,g_{r,G}(t))$ by \eqref{eq:squared}. Thus $s=w_{r,G}(x,t(z))$ solves $\Qsp=0$. Now write the same graph in the inverse form $z=\zeta(\sigma_{r,G})$, where $\zeta'=g_{r,G}^{-1/2}$. Its unit normal pointing towards increasing $s$ is
\[
 \frac{(D\sigma_{r,G},-\sqrt{g_{r,G}})}
 {\sqrt{|D\sigma_{r,G}|^2+g_{r,G}}}.
\]
Here $g_{r,G}$ is evaluated at $\sigma_{r,G}$. Extend this normal field constantly in $z$, so that the vertical derivative in the divergence vanishes. Its horizontal projection is precisely $\mathcal V$ in \eqref{eq:leaf}, and the tangential trace of the extended tensor is $\tr K-K(\mathcal{V},\mathcal{V})$. Thus $\Qsp=0$ gives $E_0-Cg_{r,G}'=0$. Dividing by $C$ and evaluating at $t=r$ yields $\Phi(r,x,G)=0$.

To apply this identity to the original foliation we must see how the second derivatives of the inverse function vary with the initial value $G$. Put $\mathscr D=\partial_r+2\Fh\partial_G$. At $t=r$, the first derivative of $w_{r,G}$ with respect to $t$ is $\mathscr D\Uh$ and the second is
\[
 \mathscr D^2\Uh=
 \Uh_{rr}+4\Fh\Uh_{rG}+4\Fh^2\Uh_{GG}
 +(2\Fh_r+4\Fh\Fh_G)\Uh_G .
\]
Write $W_*(x,t)=w_{r,G}(x,t)$ and regard it as independent of $s$, so that $\partial_s W_*=0$. Differentiate $W_*(x,\sigma_{r,G}(x,s))=s$, letting $i,j$ range over the coordinates $(x,s)$. Temporarily writing $\sigma=\sigma_{r,G}$, we find
\[
 \sigma_i=\frac{\delta_{is}-(W_*)_i}{(W_*)_t},\qquad
 \sigma_{ij}=-\frac{(W_*)_{ij}+(W_*)_{it}\sigma_j+
 (W_*)_{jt}\sigma_i+(W_*)_{tt}\sigma_i\sigma_j}{(W_*)_t}.
\]
Adding the smooth connection terms gives the covariant derivatives. The last two formulas show that one further differentiation of these second derivatives with respect to $G$ requires at most three parameter derivatives of $\Uh$ and two of $\Fh$. All the spatial derivatives involved are bounded. This is why we required $C^6$ dependence on the velocity in Section~\ref{sec:center}. Upon passing to the squared velocity we still have the $C^3$ regularity needed here. Since $(W_*)_t$ has a uniform positive lower bound and the expressions in \eqref{eq:leaf} are smooth for small arguments of either sign, $\Phi$ is uniformly Lipschitz in $G$.

We have proved that $\Phi(r,x,G)=0$ for $G>0$. By continuity, $\Phi(r,x,0)=0$. Now set $G=g(r)$. By uniqueness for the scalar initial value problem, $g_{r,g(r)}$ agrees with $g$ near $r$. Thus $w_{r,g(r)}$ and $\sigma_{r,g(r)}$ agree in the corresponding neighborhoods with $w_{\rm sp}$ and $\sigma$, respectively, including all their derivatives through order two. Substitution in \eqref{eq:Phi} gives the asserted equality when $g(r)\ge0$. When $g(r)<0$, compare $\Phi(r,x,g(r))$ with $\Phi(r,x,0)$ and use the Lipschitz estimate just obtained.
\end{proof}

\subsection{Estimates for the normalized distances}\label{sec:bounds}

We can now integrate the two inequalities. We estimate the distance to the future endpoint first. This will give both a lower bound for $b$ and the positivity of $g_-$ needed to estimate the distance from the past endpoint. In both estimates we first fix a positive radius. Only after subtracting the estimates do we let this radius tend to zero.

\paragraph{The minimum of $b_j$ on each leaf.}
For the family in Lemma~\ref{lem:scale}, choose starting points $r_i$ with large negative slopes as in the proof of Lemma~\ref{lem:sign}. Comparing from $r_i$ in the direction of increasing radius, we obtain from \eqref{eq:guards} the measure inequality and initial estimate
\[
       d(Z_m-g_+)\le (L_0|Z_m-g_+|+\eps_i)\dd r,\qquad
       Z_m(r_i)-g_+(r_i)\to0 .
\]
Indeed, Lemma~\ref{lem:bv} gives the sign of the singular part. Since $j_i-m_{j_i}$ increases in the chosen direction, \eqref{eq:twoBV} allows us to take $\eps_i=6/(c_0(j_i-m_{j_i}(r_i)))\to0$. On an interval of length at most $l$, the solution of the scalar comparison equation is bounded in absolute value by
\[
 e^{L_0 l}\big(|Z_m(r_i)-g_+(r_i)|+l\eps_i\big)=o(1).
\]
It follows that $Z_m\le g_++o(1)$ uniformly up to $l$. To see that the comparison extends all the way to $l$, recall that $|g_+|<\delta/4$. For sufficiently large $i$ the upper bound is strictly less than $\delta/2$, so the continuation argument applies.

On each fixed compact subinterval of $(0,l]$, compactness of the initial velocities in Lemma~\ref{lem:ray} gives a uniform bound on the slopes and hence a uniform positive lower bound on $Z_m$. Thus $g_+>0$. The equality $g_-=g_+$ in the critical case and the explicit cubic polynomials in the other case now give $g_->0$ as well. Integrating $-m_j'=Z_m^{-1/2}$ along the chosen subsequence and using $Z_m\le g_++o(1)$ to pass to the limit on a fixed interval of positive radii, we obtain
\begin{equation}\label{eq:future}
      m(r)=\min_{\Gamma_r}b\ \ge\ m(l)+\int_r^l g_+(t)^{-1/2}\dd t.
\end{equation}

\paragraph{The maximum distance from the past endpoint to each leaf.}
Choose pairwise disjoint tubular neighborhoods of the finitely many boundary cuts on $S$. Remove the open collars $0<r<l$ from $S\cap P$, retaining all the inner ends $\Gamma_l$. The remaining set $K_0$ is compact. By fixing an interior point in advance and making the collars sufficiently narrow, we can ensure that this point lies in $K_0$. Starting there, follow a unit timelike geodesic to the past for proper time $i$ and denote the resulting point by $p_i$. Timelike geodesic completeness allows us to do this for every $i$. Then $\tau(p_i)\to-\infty$, and
\[
 c_i=\max_{K_0} d(p_i,\cdot)\ge i,\qquad D_i^-=d(p_i,\cdot),\qquad A_i=D_i^- -c_i .
\]
Let $M_i(t)=\max_{\Gamma_t}D_i^-$. Fix $0<r<l$ and $0<\eta<\min_{[r,l]}g_-$. We claim that for all sufficiently large $i$,
\begin{equation}\label{eq:past}
 M_i(t)-c_i\le\int_t^l(g_-(s)-\eta)^{-1/2}\dd s
                       \qquad(r\le t\le l).
\end{equation}

Suppose at some point of differentiability $t\in[r,l]$ with $M_i(t)>c_i$ we had $-M_i'>(g_--\eta)^{-1/2}$. Then $Z_M-g_-<-\eta$. This time we proceed from $t$ towards smaller radii, writing the radius as $t-s$ with $s$ increasing from zero. By \eqref{eq:twoBV} and \eqref{eq:guards},
\[
       d_s(Z_M-g_-)\le (L_0|Z_M-g_-|+C_0/c_i)\dd s .
\]
Here $C_0=6/c_0$. Indeed, the change of variable to $t-s$ reverses the second inequality in \eqref{eq:twoBV}, and the distance $M_i(t-s)$ in \eqref{eq:twoBV} increases with $s$, remaining greater than $c_i$. Apply Lemma~\ref{lem:bv} in this direction. Take $y_{\rm cmp}(0)=Z_M(t)-g_-(t)$. As long as the solution of the comparison equation stays negative, it is given by
$y_{\rm cmp}(s)=e^{-L_0s}y_{\rm cmp}(0)+(C_0/c_i)\int_0^s e^{-L_0 \tau}\dd\tau$.
For sufficiently large $i$ the second term is at most $C_0l/c_i<\eta e^{-L_0l}/2$. Thus $Z_M-g_-\le y_{\rm cmp}(s)<-\eta e^{-L_0 l}/2$ throughout the comparison interval. Since $g_-<\delta/4$, the bound on $Z_M$ stays strictly below $\delta$. Using both traces as before, we can therefore continue down to any smaller positive radius.

But $g_-$ vanishes at zero, so there is a positive radius where $g_-<\eta e^{-L_0 l}/2$. The comparison would give $Z_M<0$ there, a contradiction. Thus for all sufficiently large $i$ we have $-M_i'\le(g_--\eta)^{-1/2}$ almost everywhere on $\{M_i>c_i\}\cap[r,l]$.

If $M_i(t)>c_i$, then since $M_i(l)\le c_i$ there is a first point to the right of $t$ where $M_i=c_i$. Integrating from $t$ to that point, taking the limit at the endpoint from inside the open interval, gives \eqref{eq:past}. If $M_i(t)\le c_i$, the estimate is immediate.

We can now subtract the two estimates. For any sequence $x_i$ in $S$ tending to $x\in S\cap P$, we have
\begin{equation}\label{eq:slicebound}
                 \limsup_i(A_i(x_i)-b(x_i))\le C_S<\infty
\end{equation}
with $C_S$ independent of $x$. Indeed, if $x_i\in\Gamma_{t_i}$ with $t_i\to t>0$, first fix a lower radius $r$ with $0<r<t$. Take the upper limit in $i$ in \eqref{eq:past} and then let $\eta\downarrow0$. On this fixed interval the integrands converge uniformly. Subtracting \eqref{eq:future} gives
\[
 \limsup_i(A_i(x_i)-b(x_i))\le
 -m(l)+\int_t^l\big(g_-^{-1/2}-g_+^{-1/2}\big)\dd r .
\]
In the critical case the two integrands agree identically. If the principal eigenvalue is positive, then
\[
 \frac1{\sqrt{g_-}}-\frac1{\sqrt{g_+}}
 =\frac{2A_0r^3}{\sqrt{g_-g_+}(\sqrt{g_-}+\sqrt{g_+})}=O(1).
\]
Thus the difference is integrable near zero and the bound is independent of the lower limit. On $K_0$ the desired bound follows from $A_i\le0$ and compactness. Since there are only finitely many collars, taking the largest of these bounds proves \eqref{eq:slicebound}. In particular, the $A_i$ are uniformly bounded above on each compact subset of $S\cap P$.

\subsection{Attainment of the supremum and timelike lines}\label{sec:norm}

On $P$ set
\[
 A(y)=\limsup_{\substack{i\to\infty\\y'\to y}} A_i(y'),\qquad
 E=\sup_{y\in P}\big(A(y)-b(y)\big).
\]
Taking the joint upper limit allows the endpoint to vary with the maximizing segment under consideration. Equivalently, choose an auxiliary metric and take the supremum of $A_i(y')$ over all $i\ge k$ and all $y'$ in the ball of radius $1/k$ about $y$. These suprema decrease to $A(y)$ as $k$ increases. For any sequence of base points converging to $y$, a diagonal choice in the corresponding neighborhoods gives upper semicontinuity. We allow $A$ to take the value $-\infty$. We shall see that a bound on the slice controls the upper limit throughout $P$.

Along which curve can we move a point to $S$ without decreasing $A_i-b$? The answer depends on which side of $S$ the point lies. To move to the past we follow a segment realizing the distance from $p_i$. To move to the future we follow a ray calibrated by $b$.

More precisely, given $y_i\to y\in P$, take any subsequence along which $A_i(y_i)$ is bounded below. Then $D_i^-(y_i)\to\infty$. For all sufficiently large $i$ we can find $x_i$ in a fixed compact subset of $S\cap P$ such that
\begin{equation}\label{eq:transfer}
             A_i(y_i)-b(y_i)\le A_i(x_i)-b(x_i).
\end{equation}
If $y_i$ is to the future of $S$, take $x_i$ to be the intersection with $S$ of a maximizing segment from $p_i$ to $y_i$. Then $A_i(y_i)-A_i(x_i)=d(x_i,y_i)$, and \eqref{eq:steep} gives the desired inequality. Fix $y^+\in P$ with $y\ll y^+$. For large $i$ the intersections all lie in the compact set $S\cap J^-(y^+)\subset P$.

If $y_i$ is to the past of $S$, follow $\delta_{y_i}$ to its intersection $x_i$ with $S$. Now $b(x_i)-b(y_i)=d(y_i,x_i)$, and concatenation gives $A_i(x_i)-A_i(y_i)\ge d(y_i,x_i)$, so \eqref{eq:transfer} again holds. Moreover, since $b(x_i)=b(y_i)+d(y_i,x_i)$, continuity of $b$ and $d$ on the respective compact sets bounds $b(x_i)$ from above. By Lemma~\ref{lem:ray} the intersections cannot accumulate on $\partial P$. If $y_i$ already lies on $S$, simply take $x_i=y_i$.

It follows that the $A_i$ are uniformly bounded above on every compact subset of $P$. Otherwise we could choose a convergent sequence of points at which the corresponding $A_i$ tend to infinity. Moving these points into a compact subset of $S\cap P$ by \eqref{eq:transfer} and passing to a convergent subsequence would contradict \eqref{eq:slicebound}. For any sequence realizing a finite value $A(y)$, we can first use \eqref{eq:transfer} to move it to $S$, then take a convergent subsequence and apply \eqref{eq:slicebound}. We obtain $A(y)-b(y)\le C_S$ even when the original sequence is off the slice.

In fact, if the subsequence on $S$ satisfies $x_i\to x\in S\cap P$, the definition of the joint upper limit gives $A(y)-b(y)\le A(x)-b(x)$. On the other hand, a sequence of points realizing $c_i$ in $K_0$ has an accumulation point, at which $A\ge0$. Hence
\begin{equation}\label{eq:E}
                -\infty<E=\sup_{S\cap P}(A-b)<\infty .
\end{equation}

\begin{prop}\label{prop:hit}
If $A(y)=E+b(y)$ at some $y\in P$, then there exists a complete timelike line.
\end{prop}
\begin{proof}
Choose a subsequence and points $y_i\to y$ with $A_i(y_i)\to A(y)$. Parametrize the maximizing segments from $p_i$ to $y_i$ by the temporal function. On a further subsequence they converge to a past-inextendible causal geodesic ending at $y$. Fix this geodesic and the subsequence. For any point $x$ on the geodesic preceding $y$, take $x_i$ on the approximating segments at the same time level as $x$. Then $x_i\to x$, and $x\in P$ since $x\le y$. By additivity of length along the segments,
\[
   E+b(x)\ge A(x)\ge A(y)-d(x,y)=E+b(y)-d(x,y).
\]
By \eqref{eq:steep} all the inequalities must be equalities. Now take a calibrated ray $\delta_y$ from $y$. For every such $x$ and every $t>0$ we have
\[
 d(x,y)+t\le d(x,\delta_y(t))
       \le b(\delta_y(t))-b(x)=d(x,y)+t.
\]
Joining the past geodesic to the future calibrated ray gives a curve realizing this distance and containing a timelike segment of positive length. It is therefore a smooth timelike geodesic, since a curve realizing a positive distance can neither have a corner nor contain a null segment. It is inextendible in both directions and hence is a timelike line. By hypothesis it is complete.
\end{proof}

It remains to prove that the supremum in \eqref{eq:E} is attained. If $\partial P$ is empty, this already follows from compactness and upper semicontinuity, and Proposition~\ref{prop:hit} applies. Suppose henceforth that $A<b+E$ throughout $P$. Choose a maximizing sequence in $S\cap P$ and denote by $y_n$ a subsequence converging in $S$. By upper semicontinuity its limit cannot lie in $P$. Thus $y_n\to p_\partial\in H\cap S$ for some connected component $H$ of $\partial P$.

\section{Elliptic Comparison on a Timelike Tube}\label{sec:graphs}
\subsection{A maximizing sequence approaching the horizon and the two depth graphs}

If the supremum is not attained, the points $y_n$ chosen at the end of the preceding section approach the horizon, while $E+b(y_n)-A(y_n)$ tends to zero. In approaching the horizon within $S$ we found that the divergent terms in the two distance estimates could cancel exactly. We now approach the horizon in a different direction and compare $A-E$ with $b$ along timelike curves transverse to $H$. To apply this comparison to the original sequence, we must first move the points $y_n$ onto these curves without increasing $E+b-A$.

To see how to do this, let $x,y\in P$ with $x\ll y$. If $A(x)$ is finite, choose a subsequence and points $x_i\to x$ realizing the joint upper limit at $x$. Then $D_i^-(x_i)=c_i+A_i(x_i)\to\infty$ and $x_i\ll y$ for large $i$. Joining a maximizing segment from $p_i$ to $x_i$ to one from $x_i$ to $y$ gives $A_i(y)\ge A_i(x_i)+d(x_i,y)$. Passing to the limit along the subsequence, we obtain
\begin{equation}\label{eq:Asteep}
                   A(y)\ge A(x)+d(x,y).
\end{equation}
This inequality holds trivially if $A(x)=-\infty$. Along a future ray calibrated by $b$, the increase in $b$ is precisely the time separation on the right of \eqref{eq:Asteep}. Thus $A-b$ is nondecreasing along the ray. This suggests constructing the timelike tube over a cut of the horizon on a slightly later Cauchy surface.

Consider first the calibrated rays issuing from $y_n$. Parametrized by Cauchy time, they converge to the generator of $H$ through $p_\partial$ on every fixed finite time slab to the future of $S$. Indeed, choose a local defining function for $H$ near $p_\partial$ that increases towards the exterior of $P$. At $p_\partial$ its differential is positive on every nonzero future causal vector except those tangent to the generator. If some subsequence had a limiting initial direction other than the generator direction, the limiting ray would leave $\overline P$ immediately to the future of $p_\partial$. This is impossible since all the approximating rays lie in $P$. Thus every convergent subsequence of the normalized initial directions has the same limit, and the assertion follows by uniqueness of the geodesic with these initial data.

Take a slice $S'$ slightly to the future of $S$. We now write $\Gamma$ for the new cut $H\cap S'$, which we called $\Gamma'$ in the introduction. Introduce Gaussian time $t$ based on $S'$ and write $Y(t,x)$ for the time axis through $x\in\Gamma$. For $d_0>0$ sufficiently small, these axes form a timelike tube for $|t|\le d_0$. The part with $t<0$ lies in $P$, and the part with $t>0$ lies outside $\overline P$. All the quantities $N,\nu,L,\lambda,e,e^*$ in the graph equations below refer to $S'$ and the new cut. Whatever the value of $\lambda$ on the original slice, Lemma~\ref{lem:sign} applies afresh on $S'$.

At $\Gamma$ the tangent $N+\nu$ to the limiting generator has a nonzero component normal to the tangent space $\R N+T\Gamma$ of the tube. A local defining function for the tube therefore has opposite signs at the ends of a short arc of the generator about the cut. By convergence of the normalized geodesics, for all sufficiently large $n$ the calibrated rays also meet the tube, at points tending to the intersection of the generator with $\Gamma$. Since the rays lie in $P$, we may write these points as $q_n=Y(-\rho_n,x_n)$ with $\rho_n\to0+$. Thus
\begin{equation}\label{eq:near}
 z_n=b(q_n)\to\infty,\qquad 0<\eps_n=E+b(q_n)-A(q_n)\longrightarrow0.
\end{equation}
The first limit follows from the divergence of $b$ at $\partial P$. For the second, $\eps_n$ is positive since the supremum is not attained, and \eqref{eq:Asteep} and calibration give $\eps_n\le E+b(y_n)-A(y_n)$.

As we move to the future along each time axis, $b$ increases continuously and strictly to infinity. We can therefore specify a point on the axis by prescribing the value $z$ of $b$, and ask at what depth $A-E$ reaches this same height $z$. Since $A$ is only upper semicontinuous and may take the value $-\infty$, we use a superlevel set to define the latter depth. Choose $z_0>\max_{x\in\Gamma} b(Y(-d_0,x))$. For $z\ge z_0$, put
\begin{align}
 b(Y(-v(x,z),x))&=z,\nonumber\\
 u(x,z)&=\sup\big(\{\rho\in(0,d_0]: A(Y(-\rho,x))\ge z+E\}\cup\{0\}\big).
 \label{eq:graphs}
\end{align}
If the superlevel set is empty, $u=0$. If $u>0$, any sequence of depths approaching the supremum eventually stays bounded away from zero. Upper semicontinuity of $A$ then gives attainment at depth $u$. There $b>A-E\ge z$, so this point is strictly to the future of the point where $b=z$. In other words, $u<v$. The same conclusion holds when $u=0$ since $v>0$.

Along each axis the increase in $b$ is at least the elapsed proper time. By compactness of $\Gamma$, $b$ tends uniformly to infinity as the depth tends to zero and is uniformly bounded in $x$ at any fixed positive depth. It follows that $v$ is continuous, decreases strictly with $z$ and tends uniformly to zero. Since the superlevel sets defining $u$ shrink as $z$ increases, we have
\begin{equation}\label{eq:order}
 0\le u<v,\qquad u(x,\cdot)\ \text{nonincreasing},\qquad
 \sup_x v(x,z)\to0,\qquad u(x_n,z_n-\eps_n)\ge v(x_n,z_n).
\end{equation}
The last inequality follows directly from \eqref{eq:near}. Indeed, $\rho_n=v(x_n,z_n)$ and $A(Y(-\rho_n,x_n))=E+z_n-\eps_n$, so that $\rho_n$ belongs to the set defining $u(x_n,z_n-\eps_n)$.

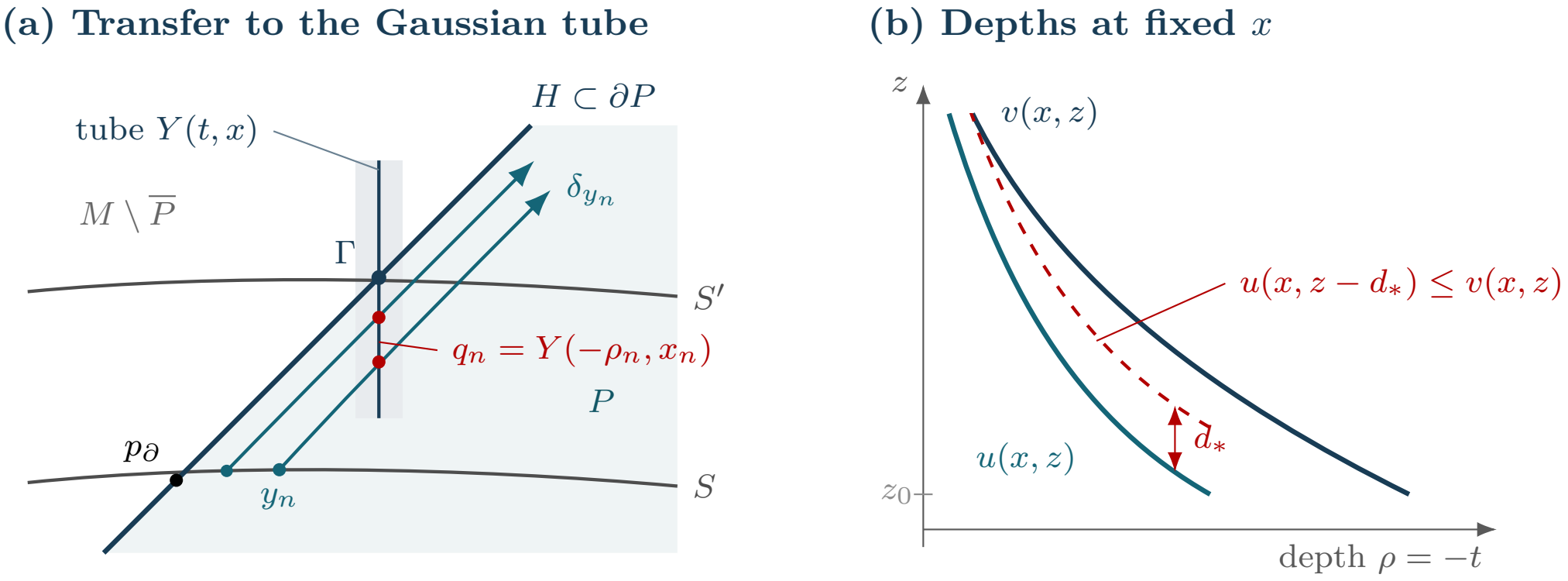
\begin{figure}[htbp]
\centering
\begin{adjustbox}{max width=\linewidth}
\begin{tikzpicture}[>=Latex, font=\small]
  % Left panel: Spacetime transfer to Gaussian timelike tube
  \begin{scope}[xshift=0cm]
    \node[anchor=west, font=\small\bfseries, color=ink] at (0.1,4.85) {(a) Transfer to the Gaussian tube};
    % Shaded region P (below/right of H)
    \fill[link!7] (1.1,0.35) -- (4.75,4.00) -- (6.0,4.00) -- (6.0,0.35) -- cycle;
    % Gaussian timelike tube vertical band around x=3.45
    \fill[ink!10] (3.25,1.50) rectangle (3.65,3.70);
    \draw[thick, color=ink] (3.45,1.50) -- (3.45,3.70);
    \draw[thin, color=ink!65] (3.45,3.62) -- (2.55,3.95) node[left, font=\footnotesize, color=ink] {tube $Y(t,x)$};
    % Early slice S and slightly later slice S'
    \draw[thick, black!70] (0.45,0.95) .. controls (2.1,1.12) and (4.2,1.08) .. (6.0,0.92)
      node[right, font=\footnotesize] {$S$};
    \draw[thick, black!70] (0.45,2.58) .. controls (2.1,2.74) and (4.2,2.70) .. (6.0,2.54)
      node[right, font=\footnotesize] {$S'$};
    % Null horizon H
    \draw[very thick, color=ink] (1.1,0.35) -- (4.75,4.00)
      node[above right, font=\footnotesize, color=ink, xshift=-4pt] {$H\subset\partial P$};
    \node[font=\footnotesize, black!60] at (1.30,3.25) {$M\setminus\overline P$};
    \node[font=\footnotesize, color=link!85!black] at (5.35,1.65) {$P$};
    % Calibrated rays \delta_{y_n} piercing the tube at q_n = Y(-\rho_n, x_n)
    \draw[thick, ->, color=link] (2.60,1.06) .. controls (3.08,1.58) and (3.55,2.08) .. (4.92,3.45)
      node[right, font=\footnotesize, color=link] {$\delta_{y_n}$};
    \draw[thick, ->, color=link] (2.15,1.05) .. controls (2.78,1.70) and (3.42,2.34) .. (4.78,3.70);
    % Key intersection points
    \fill[black] (1.72,0.97) circle (1.6pt) node[above left, font=\footnotesize, yshift=1pt] {$p_\partial$};
    \fill[color=link] (2.60,1.06) circle (1.6pt) node[below, font=\footnotesize, yshift=-1pt] {$y_n$};
    \fill[color=link] (2.15,1.05) circle (1.5pt);
    \fill[color=ink] (3.45,2.70) circle (1.8pt) node[above left, font=\footnotesize, xshift=-2pt] {$\Gamma$};
    \fill[red!70!black] (3.45,1.98) circle (1.6pt);
    \fill[red!70!black] (3.45,2.36) circle (1.6pt);
    \draw[thin, red!70!black] (3.45,2.15) -- (3.95,2.08)
      node[right, font=\footnotesize, red!70!black] {$q_n=Y(-\rho_n,x_n)$};
  \end{scope}

  % Right panel: Ordered depth graphs on the half-cylinder
  \begin{scope}[xshift=7.4cm]
    \node[anchor=west, font=\small\bfseries, color=ink] at (0.1,4.85) {(b) Depths at fixed $x$};
    % Axes: vertical z, horizontal depth \rho = -t
    \draw[->, thin, black!65] (0.7,0.55) -- (5.6,0.55) node[below left, font=\footnotesize] {depth $\rho=-t$};
    \draw[->, thin, black!65] (0.7,0.4) -- (0.7,4.35) node[left, font=\footnotesize] {$z$};
    \draw[thin, black!45] (0.62,0.85) -- (0.78,0.85) node[left, font=\footnotesize, xshift=-1pt] {$z_0$};
    % Upper profile v(x,z) > 0 strictly decreasing to 0
    \draw[very thick, color=ink] (4.85,0.85) .. controls (3.30,1.62) and (1.85,2.62) .. (1.12,4.10)
      node[right, font=\footnotesize, color=ink, xshift=3pt] {$v(x,z)$};
    % Lower profile u(x,z) < v(x,z)
    \draw[very thick, color=link] (3.15,0.85) .. controls (2.10,1.45) and (1.42,2.45) .. (0.92,4.10);
    \node[font=\footnotesize, color=link] at (1.58,1.15) {$u(x,z)$};
    % Shifted profile u(x,z-d_*) <= v(x,z) clearly between u and v
    \begin{scope}
    \clip (0.7,0.55) rectangle (5.6,4.10);
    \draw[thick, dashed, red!70!black, yshift=0.57cm] (3.15,0.85) .. controls (2.10,1.45) and (1.42,2.45) .. (0.92,4.10);
    \end{scope}
    \draw[thin, red!70!black] (2.18,2.16) -- (3.28,2.65)
      node[right, font=\footnotesize, red!70!black] {$u(x,z-d_*)\le v(x,z)$};
    % Vertical double arrow strictly between u and shifted u at x=2.85
    \draw[<->, thin, red!70!black] (2.85,1.04) -- (2.85,1.61)
      node[midway, right, font=\footnotesize, xshift=1pt] {$d_*$};
  \end{scope}
\end{tikzpicture}
\end{adjustbox}
\caption{\textup{(a)} Following the calibrated rays $\delta_{y_n}$ from $y_n\in S\cap P$ to the tube over $\Gamma=H\cap S'$ gives $q_n=Y(-\rho_n,x_n)$ with $\rho_n\to0+$ and $z_n=b(q_n)\to\infty$. \textup{(b)} For fixed $x$ and $z\ge z_0$, the two depths satisfy $0\le u(x,z)<v(x,z)$ and tend to zero. If the order persists after shifting the graph of $u$ upwards by a fixed $d_*>0$, then $u(x,z-d_*)\le v(x,z)$ for all large $z$. This rules out $u(x_n,z_n-\eps_n)\ge v(x_n,z_n)$ with $\eps_n\downarrow0$.}
\label{fig:tube}
\end{figure}

It now suffices to find a single $d_*>0$, independent of the height, such that $u(x,z-d_*)\le v(x,z)$ for all sufficiently large $z$. For then we could take $z=z_n+d_*-\eps_n>z_n$ for large $n$ and use the strict decrease of $v$ to obtain $u(x_n,z_n-\eps_n)\le v(x_n,z)<v(x_n,z_n)$, contrary to \eqref{eq:order} (see Figure~\ref{fig:tube}).

\subsection{Weak elliptic inequalities}
\paragraph{The graphs of the distance functions and their normals.}
To compare the two graphs after translation, we need differential inequalities for each of them. Although the definitions of $u$ and $v$ look quite different, we can use the light cones of Lemma~\ref{lem:contact} for both graphs by first returning to distances from finite endpoints.

Define $u_i$ by replacing $A$ by $A_i$ in \eqref{eq:graphs}. In the preceding section we bounded the $A_i$ uniformly from above on compact subsets of $P$. Thus, by increasing $z_0$, we can arrange that $E+z$ exceeds all the values of $A_i$ at the bottom $t=-d_0$ of the tube and that $c_i+E+z>0$. Wherever $u_i>0$, the distance from the past endpoint is then exactly $c_i+E+z$. Since this distance is continuous and, once positive, increases strictly to the future along the time axis, the root depends continuously on $(x,z)$. Setting $u_i=0$ where the root disappears preserves continuity. Otherwise a sequence of roots would have a positive limit, which would still be a positive root at the limiting point.

On the region where $u_i>0$, lift the past endpoint to height $-c_i-E$. As in Lemma~\ref{lem:contact}, the lifted graph is achronal, giving a uniform local Lipschitz bound. On a coordinate line segment, consider the intervals where $u_i>0$. Since $u_i$ vanishes on their complement, the bound extends to the entire coordinate box. In the $z$ direction we can take the Lipschitz constant to be one, since the distance increases at a rate of at least one along each time axis.

In defining $A$ we allowed the spacetime point to vary with $i$. Nevertheless, for each fixed $(x,z)$ we have $u(x,z)=\limsup_i u_i(x,z)$. Indeed, if a subsequence of $u_i(x,z)$ has a positive limit, that limit belongs to the superlevel set in \eqref{eq:graphs} by the definition of $A$. Conversely, suppose $\rho=u(x,z)>0$. Along a subsequence choose spacetime points tending to $Y(-\rho,x)$ at which the values of $A_i$ tend to $A(Y(-\rho,x))$. For any $0<\rho'<\rho$, the point $Y(-\rho',x)$ lies strictly to the future of $Y(-\rho,x)$. Thus, for all sufficiently large indices of the subsequence, extending the maximizing segments to $Y(-\rho',x)$ increases their lengths by an amount bounded away from zero. It follows that $u_i(x,z)\ge\rho'$. Letting $\rho'\uparrow\rho$ proves the assertion. When $u=0$, the first part of the argument suffices.

It follows that $u$ has the same Lipschitz bounds. In particular, at any point of $\{u>0\}$ we may choose a subsequence realizing the upper limit there and then, by equicontinuity, a further subsequence converging locally uniformly to a positive function $\tilde u$ in a neighborhood of the point. This limit need not agree with $u$ throughout the neighborhood. What matters for the passage to the limit in upper tests of $u$ is that $\tilde u\le u$ with equality at the chosen point.

Next replace $b$ by $b_j$ in the equation defining $v$ and denote the corresponding root by $v_j$. On any fixed compact interval of heights, strict monotonicity and compactness allow us to place the graph of $v$ strictly between two positive depths. On this compact layer $b_j\to b$ uniformly by Lemma~\ref{lem:ray}. Thus for large $j$ the root $v_j$ exists and $j-b_j>0$ throughout the layer. The reverse triangle inequality then gives an increase in $b_j$ of at least the elapsed proper time along each axis. Hence $|v_j-v|\le\sup|b_j-b|$ on the prescribed height interval, with the supremum taken over the layer. As for $u_i$, local achronality gives a common local Lipschitz bound. We let $j\to\infty$ on each fixed interval, so that the segment lengths $j-z$ tend uniformly to infinity, before moving to greater heights.

Why do the normals for the two families approach the same direction at large heights? Consider first the maximizing segments to the future endpoints. Along any sequence with $z\to\infty$ and $j-z\to\infty$, the graph points approach the boundary, since $b_j$ is uniformly bounded on each compact layer of positive depth. The segments remain in $P$ and continue for a fixed short time in the coordinate box. As for $y_n$, every limiting direction must therefore be that of the future generator at $\Gamma$.

For the segments from the past endpoints, take any sequence of positive roots with $i,z\to\infty$. Their depths tend to zero by the uniform upper bounds for $A_i$ on compact subsets of $P$. If a limiting direction of the normalized future terminal tangents were distinct from the generator direction, going back a fixed short time along the segments from their terminal points would bring us into a compact subset of $P$. At the resulting points we would have $A_i=z+E-O(1)$, by additivity of length and the uniform bound on the lengths of short segments in a compact time slab. This contradicts the uniform upper bound on compact sets obtained after \eqref{eq:transfer}.

More explicitly, let $U$ be the future unit tangent to the original segment and $k$ the tangent to its lift, normalized by $dt(k)=1$ at the graph. Its height component is $1/dt(U)$. Since the spacetime component tends to a null vector tangent to the generator, the null condition in the product metric forces the height component to tend to zero. Thus $k$ approaches the branch $N+\nu$. For a smooth supporting time graph on the tube, the differential of the graph function applied to a tangent vector $X$ of the base is $\widehat g(k,X)$, by orthogonality and $\widehat g(k,\partial_t)=-1$. This expression tends to zero in the two directions tangent to the cut and in the direction $\partial_z$.

Apply the nearby cone supports of Lemma~\ref{lem:contact} to the time graphs $-v_j,-u_i$. Since the limiting normal is transverse to the tube, the sections of the supports by the tube are uniformly spacelike in sufficiently small coordinate boxes and have uniformly bounded second derivatives. At each point of differentiability of a graph its first derivatives agree with those of its support. The future endpoint gives a lower support to the time graph and the past endpoint an upper support. Passing to depth reverses both inequalities. Hence the locally uniform limit $v$ is locally semiconcave, and $u$ is locally semiconvex on $\{u>0\}$. To see the latter assertion, suppose $u=u_0>0$ at the center of a ball. By the common Lipschitz bound, if the ball is sufficiently small, those $u_i$ whose central values are less than $u_0/2$ do not affect the upper limit on the ball, while the rest have a common positive lower bound. Add the same quadratic function to make each of the remaining functions convex and take the pointwise upper limit in the convexity inequality~\cite{CS}.

For $u_i$ the estimate on the first derivatives can be made uniform in height. Given $\eps>0$, there are $I,T$ such that for $i\ge I$ one has $|Du_i|\le\eps$ almost everywhere on $\{z>T,\,u_i>0\}$. Otherwise we could choose differentiability points with $i,z\to\infty$ and $|Du_i|>\eps$. Compactness of $\Gamma$ and of the normalized directions would then give a subsequence contradicting convergence of the support directions to $N+\nu$. On the zero set $Du_i=0$ almost everywhere. Thus on each geodesically convex ball in this half-cylinder the corresponding Lipschitz bound passes to $u=\limsup_i u_i$.

As for $v$, suppose $|Dv|>\eps$ at a sequence of differentiability points with heights $z_k\to\infty$. The Lipschitz constant of $v$ on each sufficiently small convex ball of radius less than one about such a point exceeds $\eps$. By local uniform convergence, for each ball we may choose $j_k-z_k>k$ so that the same holds for $v_{j_k}$. Each ball then contains a differentiability point of $v_{j_k}$ with $|Dv_{j_k}|>\eps$, again contradicting convergence of the support directions. Together with uniform decay of the two depths, this gives, as $T\to\infty$,
\begin{equation}\label{eq:tail-small}
 \sup_{z\ge T}(\|u(\cdot,z)\|_\infty+\|v(\cdot,z)\|_\infty)
 +\esssup_{\Gamma\times(T,\infty)} (|Du|+|Dv|)\longrightarrow0 .
\end{equation}

\paragraph{The expansion operator and its weak form.}
The metric on the product of the timelike tube with the height axis is $-dt^2+h_t$, where $h_t=q_t+dz^2$ and $q_t$ is the induced metric on $Y(t,\Gamma)$. On the time graph $t=-\rho$, choose the future null normal pointing to the $\nu$ side and normalized by $dt(k)=1$. Write $Q_{\rm geom}(\rho)$ for the expansion in \eqref{eq:theta}. Put $\xi=D\rho$ and $W^2=1-|\xi|_{h_{-\rho}}^2$. Using the connection of the fixed product metric $h_0$ and raising indices with $h_{-\rho}$, we have
\begin{align}
 Q_{\rm geom}(\rho)&=-\left(h_{-\rho}^{ij}+\frac{\xi^i\xi^j}{W^2}\right)D_iD_j\rho+B(x,\rho,\xi),\nonumber\\
 \Qtm(\rho)=Q_{\rm geom}(\rho)/W
    &=-\Div_0 \mathcal A(x,\rho,D\rho)+B_1(x,\rho,D\rho),\qquad
          \mathcal A^i=\xi^i/W .\label{eq:operator}
\end{align}
Indeed, the tangent vectors to the graph are $\partial_i-\rho_i\partial_t$, and the induced metric is $h_{-\rho}-d\rho\otimes d\rho$. Inverting this rank-one perturbation gives the matrix in the first line. Replacing the coordinate second derivatives by the Hessian of the product metric changes only a smooth first-order term. The advantage of dividing by $W$ is that the resulting second-order terms come from the divergence of a flux. Differentiating at fixed $(x,\rho)$ gives $\partial_{\xi_j}\mathcal A^i=h_{-\rho}^{ij}/W+\xi^i\xi^j/W^3$. The remaining terms are smooth for small values of the function and its gradient. The operator commutes with translations and reflection in $z$.

By the estimate from the distant cone vertex in Lemma~\ref{lem:contact}, an upper test of $-v_j$ has expansion at least $-o(1)$, and a lower test of $-u_i$ has expansion at most $o(1)$. Fix a finite height interval. The negative of a lower test of $v$ is an upper test of the corresponding time graph. Make the contact strict by a quartic perturbation. Local uniform convergence then gives tests for the approximating graphs at nearby points by adding constants tending to zero. The expansion error vanishes as $j\to\infty$.

At a point where $u>0$, an upper test of $u$ is also an upper test of $\tilde u$, since $\tilde u\le u$ with equality at the chosen point. Shrink the box so that $\tilde u$ stays positive and pass to the limit along its defining subsequence. The segment lengths $c_i+E+z$ tend uniformly to infinity. Returning to depth graphs and dividing by $W>0$, we obtain by stability of viscosity inequalities~\cite{CIL}
\begin{equation}\label{eq:weak}
          \Qtm(v)\ge0,\qquad \Qtm(u)\le0\quad(u>0).
\end{equation}
The first inequality holds on the entire half-cylinder above a sufficiently large height. Only the second requires $u>0$. To subtract these inequalities and integrate, we shall also need their weak form.

\begin{lemma}[Weak inequalities]\label{lem:weak}
For every nonnegative smooth function $\varphi$ compactly supported in a sufficiently high open half-cylinder,
\begin{equation}\label{eq:weakform}
 \int\big(\mathcal A^i(x,v,Dv)\partial_i\varphi+
 B_1(x,v,Dv)\varphi\big)\dd\mu_{h_0}\ge0.
\end{equation}
If $\supp\varphi\subset\{u>0\}$, the reverse inequality holds with $u$ in place of $v$.
\end{lemma}
\begin{proof}
First suppose that the support of the test function lies in a coordinate box compactly contained in a slightly larger one. By \eqref{eq:tail-small} and uniform equivalence of the metrics in a finite atlas, we can arrange, by shrinking the boxes if necessary, that the gradients stay a positive distance from the boundary of the small-gradient region of ellipticity. Under Euclidean convolution in the larger box, the coordinate gradients are averaged. Thus for sufficiently small mollification radius $\epsilon$ a positive margin remains in the smaller box.

In these coordinates
\[
 D_iD_jv=\partial_{ij}v-\Gamma^k_{ij}(h_0)\partial_kv .
\]
The distributional coordinate Hessian of a semiconcave function is a matrix-valued measure bounded above by a constant multiple of the identity times Lebesgue measure~\cite{EGbook}. Indeed, after subtraction of a quadratic function, the resulting concave function has nonpositive distributional second derivative in every fixed direction. The density of the absolutely continuous part of this matrix-valued measure agrees almost everywhere with the Alexandrov Hessian~\cite{EGbook}. At such points, adding and subtracting arbitrarily small positive quadratic terms in the second-order Taylor polynomial gives upper and lower tests. Letting their coefficients tend to zero gives the viscosity inequality evaluated with this density as coordinate Hessian and with the connection term displayed above.

Denote the coordinate mollification by $v_\epsilon$. Coordinate second derivatives commute with convolution. By the Lebesgue differentiation theorem for Radon measures~\cite{EGbook}, the coordinate Hessians of $v_\epsilon$ converge almost everywhere to the above density. The first derivatives are uniformly bounded and converge almost everywhere, so the Christoffel terms converge separately. The uniform upper bound on the coordinate Hessians and the negative sign of the principal part give $\Qtm(v_\epsilon)\ge-C$ in the smaller box with $C$ independent of $\epsilon$. Fatou's lemma now gives
\[
 0\le\liminf_{\epsilon\downarrow0}
 \int \varphi\,\Qtm(v_\epsilon)\sqrt{\det h_0}\,dx\,dz.
\]
For each $\epsilon$, integrate by parts using
$\Div_0 X=(\det h_0)^{-1/2}\partial_i((\det h_0)^{1/2}X^i)$.
Bounded convergence for the flux and lower-order term then gives
\[
 \int\big(\mathcal A^i(x,v,Dv)\partial_i\varphi+
 B_1(x,v,Dv)\varphi\big)\sqrt{\det h_0}\,dx\,dz\ge0.
\]
For $u$ take both boxes inside its positive set. Semiconvexity now gives a lower bound on the coordinate Hessian, and we apply the same argument to $-\Qtm(u_\epsilon)$. Finally, decompose a general test function by a smooth nonnegative partition of unity. The terms in which the derivative falls on the partition sum to zero.
\end{proof}

\subsection{Linearization and stability}

The stability operator $L$ of Section~\ref{sec:stability} describes the change in expansion when we move the cut within a spacelike slice. Varying the depth moves the cut in a timelike direction. The difference of these two variation fields is tangent to the null generators of $H\times\R$. Since this null hypersurface is totally geodesic, moving the cut along its generators contributes nothing to the first variation of the expansion.

\begin{prop}\label{prop:linearization}
On the cut $\Gamma=H\cap S'$, choose the future null normal pointing to the $\nu$ side. Then $\Qtm(0)=0$ and
\begin{equation}\label{eq:lin}
                      D\Qtm(0)=-\partial_z^2+L .
\end{equation}
Here $L$ is the linearization of the expansion under spatial deformations of this cut. Its principal eigenvalue is nonnegative.
\end{prop}
\begin{proof}
The reference section $\Gamma\times\R$ lies in the totally geodesic null hypersurface $H\times\R$, whose generator at the section, normalized by Gaussian time, is $\ell_0=N+\nu$. Thus the expansion vanishes. For sufficiently small spacelike perturbations of the section, there is a unique future null normal close to $\ell_0$ with $dt(k)=1$. The other branch tends to $N-\nu$. For a graph in the tube we can use \eqref{eq:theta}, adding the chosen spacelike normal of the tube to the future unit normal of the graph within the tube and then normalizing. This normal depends smoothly on the graph. For variations leaving the tube we can solve the orthogonality, null and normalization equations simultaneously near the reference normal. Their linearization in the normal variable is invertible. Indeed, any solution of the homogeneous linearized equations belongs to the normal plane and is orthogonal to $\ell_0$, hence is a multiple of $\ell_0$. Since $dt(\ell_0)=1$, the linearized normalization forces this multiple to vanish.

Pull the expansion back to the fixed parameter domain and regard it as a function of the embedding. In local coordinates it depends smoothly on the second jet of the embedding. Its first variation is therefore linear in the variation field and its derivatives. For the depth variation $\rho=\epsilon f(x,z)$ the variation field splits as
\[
 -fN=f\nu-f\ell_0 .
\]
We can work locally, or take $f$ to have compact support. To realize the second field on the right, move each point of the reference section along its generator in $H\times\R$ by parameter $-\epsilon f(x,z)$. For small $\epsilon$ the new section remains spacelike and transverse to the generators. Differentiation of the displacement with respect to $x$ or $z$ adds only a multiple of the generator to a tangent vector, so the vector remains orthogonal to the generator. The null second fundamental form of the new section is the restriction of that of $H\times\R$ and hence vanishes identically. Thus this term contributes zero even when $f$ varies with $z$.

For the variation $f\nu$, take spatial normal graphs in $S'\times\R$. Adding the positive spatial unit normal of the graph to the future unit normal $N$ of the slice gives the same branch of the future null normal. Its expansion is the mean curvature of the graph plus the tangential trace of $K$, extended by zero in the axial direction. In the mean curvature variation formula of Section~\ref{sec:stability} the Laplacian is now $\Delta_\Gamma+\partial_z^2$, while the curvature potential is unchanged. Also $K(\nu,\partial_z)=0$, so the drift has no axial component. Consequently
\[
 \delta_{f\nu}\theta=-\partial_z^2f+Lf .
\]
Multiplying the null normal $k$ by a positive function $c$ multiplies the expansion by $c$, since each term involving a derivative of $c$ contains the inner product of $k$ with a tangent vector. At the reference section $\theta=0$, so a change of normalization with $c(0)=1$ leaves the first variation unchanged. Likewise $W(0)=1$, and the derivative of $1/W$ multiplies the vanishing expansion. This proves \eqref{eq:lin}. Applying Lemma~\ref{lem:sign} on $S'$ gives $\lambda\ge0$.
\end{proof}

\paragraph{The required translation estimate.}
Returning to the graphs in \eqref{eq:graphs}, we seek a $d_*\in(0,1)$ such that, uniformly in $x\in\Gamma$,
\begin{equation}\label{eq:shift}
                   u(x,z-d_*)\le v(x,z)\quad(z\gg1).
\end{equation}
At any fixed sufficiently large height a small translation is always possible by $u<v$, continuity of both graphs and compactness of $\Gamma$. The difficulty is that if the permissible translation tends to zero as $z_n\to\infty$, we cannot derive a contradiction from \eqref{eq:order}. By Proposition~\ref{prop:linearization}, the principal eigenvalue on the later cut is either positive or zero. We treat the positive case now and defer the case of a zero eigenvalue to Sections~\ref{sec:middle} and~\ref{sec:barriers}.

\subsection{The strictly stable case}\label{sec:positive}

\begin{lemma}[Translation in the strictly stable case]\label{lem:shift-positive}
Let $u,v$ be defined by \eqref{eq:graphs}. If $\lambda>0$ on $\Gamma=H\cap S'$, then \eqref{eq:shift} holds for some $d_*\in(0,1)$.
\end{lemma}
\begin{proof}
We shall show that if the graphs remain strictly ordered after translation at the bottom of a sufficiently high half-cylinder, their order persists throughout the half-cylinder. It suffices to estimate the positive part of the difference between the translate of $u$ and $v$. When $\lambda>0$, the energy of the linearized equation controls both this positive part and its derivatives, allowing us to absorb the error in linearization.

First take $T$ large enough that the error estimates below hold uniformly for all translations in $(0,1)$. With $T$ fixed, compactness and $u<v$ allow us to choose $d_*\in(0,1)$ so that $u_*(x,z)=u(x,z-d_*)$ satisfies $u_*(x,T)<v(x,T)$. Put $w_*=(u_*-v)_+$ and use the principal eigenfunctions on this cut to define $\rho_0=e^*/e$ and $\mu_0=e^*e$.

On $\{z>T,u_*>0\}$ integrate the first derivatives of the flux and of $B_1$ along the segment joining $(v,Dv)$ to $(u_*,Du_*)$. This expresses the difference of the two weak forms as a bilinear form $\cE(f,\zeta)$ evaluated at $f=u_*-v$. For example, the coefficient pairing $Df$ with $D\zeta$ is
\[
 \int_0^1\mathcal A_\xi\big(x,v+t(u_*-v),Dv+t(Du_*-Dv)\big)\dd t .
\]
The coefficients of the remaining terms $fD\zeta$, $\zeta Df$ and $f\zeta$ are the respective averages of $\mathcal A_\rho$, $(B_1)_\xi$ and $(B_1)_\rho$ along the same segment. Outside this region take the coefficients at the zero graph. If $B_0$ denotes the weak form of \eqref{eq:lin}, then whenever $\zeta$ has compact support, we have
\begin{equation}\label{eq:smallform}
 |(\cE-B_0)(f,\zeta)|\le\eta(T)\int(|Df|+|f|)(|D\zeta|+|\zeta|),\qquad\eta(T)\to0.
\end{equation}
By \eqref{eq:tail-small}, the values and gradients of both graphs are uniformly small above $T-1$, so the estimate is uniform in $0<d_*<1$.

Take a nonnegative Lipschitz cutoff $\chi(z)$ vanishing for large $z$. The support of $\chi^2 w_*$ stays away from the bottom by strict separation there. It also avoids $\{u_*=0\}$ since $u_*\ge v>0$ on the closure of $\{u_*>v\}$. We may therefore use $\rho_0\chi^2 w_*$ as a weak test function by approximation. The equation is translation invariant, and $Dw_*=\mathbf1_{\{u_*>v\}}D(u_*-v)$ almost everywhere. Both the test function and its derivatives vanish almost everywhere off $\{u_*>v\}$. Subtracting the inequalities thus gives $\cE(w_*,\rho_0\chi^2w_*)\le0$.

Put $s=w_*/e$. As in \eqref{eq:inv}, the conjugated operator $e^{-1}(L-\lambda)e$ has invariant density $\mu_0$. On each section apply this operator to $s^2$ and integrate against the invariant density. In the axial direction expand $s_z(\chi^2s)_z$. We obtain
\[
 \int_\Gamma e^*\,s(L-\lambda)(e s)\dd\mu_q
 =\int_\Gamma e^*e |D_\Gamma s|^2\dd\mu_q,
 \qquad
 s_z(\chi^2s)_z=|(\chi s)_z|^2-|\chi'|^2s^2 .
\]
Restoring the potential term $\lambda$ gives
\[
 B_0(w_*,\rho_0\chi^2w_*)=
 \int\mu_0\big(|D(\chi s)|^2+\lambda(\chi s)^2-|\chi'|^2s^2\big).
\]
Approximation in $H^1$ on finite cylinders justifies this identity for the present $w_*$. Write $I=\|\chi w_*\|_{H^1}^2$ and $J=\int|\chi'|^2w_*^2$. Since $\lambda>0$ and $e,e^*$ are smooth and strictly positive on the compact cut, the right-hand side is bounded below by $aI-b_0J$ with $a>0$ independent of the length of the cylinder. On the other hand, by \eqref{eq:smallform} and $\chi|Dw_*|\le |D(\chi w_*)|+|\chi'||w_*|$,
\[
 \begin{aligned}
 &\big|(\cE-B_0)(w_*,\rho_0\chi^2w_*)\big|
 \\ &\quad\le C\eta(T)\int(\chi|Dw_*|+\chi |w_*|)
   (\chi|Dw_*|+\chi |w_*|+|\chi'||w_*|)
 \\ &\quad\le C_1\eta(T)(I+J).
 \end{aligned}
\]
The constants here include the bounds on the derivatives of $\rho_0$. Provided we chose $T$ initially so that $C_1\eta(T)\le a/2$, the inequality $\cE(w_*,\rho_0\chi^2w_*)\le0$ now gives $I\le(2b_0/a+1)J$. Let $\chi$ equal one on $[T,R]$, decrease linearly to zero on $[R,2R]$ and vanish thereafter. Then
\[
            J\le \operatorname{area}(\Gamma)\|w_*\|_\infty^2/R.
\]
Letting $R\to\infty$, we find that the $H^1$ norm of $w_*$ vanishes on every fixed finite strip. By continuity $w_*$ vanishes everywhere, proving \eqref{eq:shift}.
\end{proof}

To see why the estimate fails when $\lambda=0$, take $0\ne\psi\in C_c^\infty(0,1)$ and consider $e(x)\psi((z-z_0)/R)$. In the weighted quadratic form of the linearization at zero, the derivatives along the cut contribute nothing, while each axial derivative introduces a factor $R^{-1}$. Thus the Rayleigh quotient is of order $R^{-2}$. However large we take $T$, the preceding estimate cannot absorb a fixed positive multiple of the squared $L^2$ norm in the error on arbitrarily long cylinders.

\section{The Critical Case and Asymptotic Reduction}\label{sec:middle}

The last calculation locates the difficulty when $\lambda=0$ in the direction of the principal eigenfunction. The reduction in Section~\ref{sec:center} gives us an ordinary differential equation describing motion in precisely this direction. Our two graphs $u,v$, however, satisfy only differential inequalities. To use the reduction, we first seek an intermediate solution $w$ of $\Qtm(w)=0$ between them. We must also determine on which side of $w$ we have strict separation everywhere. This will tell us which graph to translate in the proof of \eqref{eq:shift} in Section~\ref{sec:barriers}.

We shall use the fact that $u>0$ at points of arbitrarily large height, by \eqref{eq:order}. Also, by \eqref{eq:operator} and the vanishing of the expansion of the zero graph, $\mathcal A(x,\rho,0)=0$, $\mathcal A_\xi(x,0,0)=I$ with respect to the product metric $h_0$, and $B_1(x,0,0)=0$.

\subsection{A uniformly elliptic extension of the operator}

The inequalities $u\le w\le v$ control the size of $w$ but give no bound on $Dw$. Thus before solving the equation we cannot even infer from this ordering that the graph of $w$ is spacelike. We shall modify the operator for large values of the function or its gradient in such a way that a bound on the solution controls its interior gradient. Once we have found the solution, we can then show that the modification is inactive in the region of interest.

\begin{lemma}[Growth estimates after truncation]\label{lem:truncate}
For every sufficiently small $\delta>0$ there is an operator
\[
 \widetilde Q(H)=-\Div_0\widetilde{\mathcal A}(x,H,DH)
                 +\widetilde B(x,H,DH)
\]
which agrees with $\Qtm$ for $|(\rho,\xi)|\le\delta$ and whose flux vanishes at $\xi=0$. In the product metric we have the following bounds, with constants independent of $\delta$,
\begin{align}
 |\widetilde{\mathcal A}_\xi-I|&\le C\delta,\quad
 |\widetilde{\mathcal A}_\rho|+|\widetilde B_\rho|+
 |\widetilde B_\xi|\le C,\label{eq:cutbound}\\
 |\nabla_x\widetilde{\mathcal A}|+|\nabla_x\widetilde B|+|\widetilde B|
 &\le C(|\rho|+|\xi|).\nonumber
\end{align}
In differentiating with respect to the base point we extend covectors by parallel transport. If $H$ is a local $H^2$ solution of $\widetilde Q(H)=0$, then on a fixed small coordinate ball
\begin{equation}\label{eq:linear-growth}
 a^{ij}\partial_{ij}H=f_0,\qquad |f_0|\le C(|H|+|DH|)\quad\text{a.e.},
\end{equation}
where $a$ is the symmetric part of $\widetilde{\mathcal A}_\xi$ evaluated at the solution.
\end{lemma}
\begin{proof}
Let $\xi^\sharp$ be the vector dual to $\xi$ with respect to $h_0$. In an orthonormal frame the derivative of $\xi\mapsto\xi^\sharp$ is $I$. Put $P_1=\mathcal A-\xi^\sharp$ and choose a smooth radial cutoff $\chi_\delta$ in $(\rho,\xi)$ equal to one on the ball of radius $\delta$ and zero at radii $2\delta$ and above. Put
\[
 \widetilde{\mathcal A}=\xi^\sharp+\chi_\delta P_1,\qquad
 \widetilde B=\chi_\delta B_1 .
\]
By \eqref{eq:operator}, on the support of the cutoff,
\[
 |P_1|\le C(|\rho|+|\xi|)|\xi|,\quad
 |(P_1)_\rho|\le C|\xi|,\quad
 |(P_1)_\xi|\le C(|\rho|+|\xi|).
\]
Thus a derivative falling on $\chi_\delta$ in the flux is $O(\delta^{-1})$, but it multiplies a factor $P_1$ of order $\delta^2$. In particular, throughout the domain,
\[
 |\partial_\rho\widetilde{\mathcal A}|
 \le |\chi_\delta(P_1)_\rho|+|(\partial_\rho\chi_\delta)P_1|
 \le C\delta.
\]
For $\widetilde B$, the same calculation using $B_1(x,0,0)=0$ gives a uniform constant bound on the derivatives.

The norm defining the cutoff is invariant under parallel transport on the base. Since $\mathcal A(x,\rho,0)=0$, smoothness gives a bound $C|\xi|$ on the base derivative of the flux at fixed $(\rho,\xi)$. Likewise $\nabla_x B_1(x,0,0)=0$ gives the corresponding bound for $\nabla_x\widetilde B$. Holding the coordinate components of the covector fixed instead introduces only products of bounded connection coefficients, components of $\xi$ and bounded first derivatives. This proves \eqref{eq:cutbound}. In particular, for small $\delta$ the principal quadratic form is bounded below by $\tfrac12 I$.

Applying the Sobolev chain rule to $\widetilde{\mathcal A}(x,H,DH)$ in a local orthonormal frame, or expanding the coordinate divergence with its volume density, gives the covariant equation
\[
 a^{ij}D_iD_jH=
 \widetilde B-(\Div_x\widetilde{\mathcal A})_{\rm fixed}
 -(\partial_\rho\widetilde{\mathcal A}^{\,i})D_i H .
\]
Since $\partial_\rho\widetilde{\mathcal A}$ is bounded for all values of the function and its gradient, the last term is bounded by $C|DH|$ even where the gradient is large. Passing from the covariant Hessian to coordinate second derivatives adds only terms with bounded coefficients multiplying $DH$, proving \eqref{eq:linear-growth}.
\end{proof}

\subsection{An intermediate solution}

\begin{prop}\label{prop:middle}
For some $Z$ there is a smooth positive solution $w$ on the open half-cylinder $\Gamma\times(Z,\infty)$ satisfying
\[
 u\le w\le v,\qquad \Qtm(w)=0,\qquad
 \lim_{t\to\infty}\|w\|_{H^8(\Gamma\times(t,t+1))}=0 .
\]
Each of the two inequalities is either an equality everywhere or strict everywhere, and at least one is strict everywhere.
\end{prop}
\begin{proof}
To use $u$ as a subsolution on an entire half-cylinder at large heights, first extend its weak inequality across its zero set. Let $\varphi$ be smooth, nonnegative and compactly supported in this half-cylinder. In $\{u>0\}$ use the test function $\varphi\min(1,(u-\eps)_+/\eps)$. Its support is compactly contained in the positive set, so it can be approximated there in $H^1$ by nonnegative smooth test functions. On $\{\eps<u<2\eps\}$ the term arising from differentiation of the cutoff is $\varphi\,Du\cdot\mathcal A(x,u,Du)/\eps$, which is nonnegative since $\xi\cdot\mathcal A(x,\rho,\xi)\ge0$. Discard this term and let $\eps\downarrow0$. On $\{u=0\}$ we have $Du=0$ almost everywhere, so both the flux and the lower-order term vanish there. We conclude that $\Qtm(u)\le0$ weakly on the whole half-cylinder.

\emph{Choice of the cutoff radius and the local inverses.}
We shall need to solve a linear equation on the same ball for $p=2$ and $p=4$. Let $C_2,C_4$ be the constants in the corresponding estimates for the inverse of the Dirichlet Laplacian with zero boundary values on a Euclidean ball, using scale-normalized $W^{2,p}$ norms that include the second derivative estimates. By Lemma~\ref{lem:truncate} and the expansion of the metric in normal coordinates, on a normal coordinate ball of radius $\varrho$ the principal matrix differs from the Euclidean identity by at most $C(\delta+\varrho^2)$ for all values of the function and its gradient. Choose $\delta,\varrho$ so that
\[
 \max(C_2,C_4)\,C(\delta+\varrho^2)<\tfrac12 .
\]
Keep these two numbers fixed throughout the exhaustion below. By \eqref{eq:tail-small} we can take $Z_0$ so large that for $z\ge Z_0$ the first jets of $u,v$ lie almost everywhere in the region where the operator is unchanged. Thus the same weak inequalities hold for $\widetilde Q$.

\emph{Solutions between the graphs on finite cylinders.}
Prescribe the trace of $(u+v)/2$ at both ends of $\Gamma\times[Z_0,R]$. For a sufficiently large positive constant $m_0$, put $\mathcal T H_R=\widetilde Q(H_R)+m_0 H_R$. Whenever $d=(H_R-K_R)_+$ has zero trace, ellipticity and Young's inequality give
\begin{equation}\label{eq:mon}
 \langle\mathcal T H_R-\mathcal T K_R,d\rangle
 \ge \tfrac14\|Dd\|_2^2+(m_0-C)\|d\|_2^2 .
\end{equation}
Indeed, on $\{d>0\}$ integrate the first derivatives of the coefficients along the segment between the two first jets. By \eqref{eq:cutbound} the principal term is at least $\tfrac12|Dd|^2$, and the sum of the absolute values of the other terms from $\widetilde Q$ is at most $C(|d|\,|Dd|+|d|^2)$. Elsewhere $d$ and $Dd$ vanish almost everywhere. If the two traces agree, the same estimate holds for the difference itself in place of its positive part.

This gives both solvability and comparison. Indeed, any two elements of the affine space of $H^1$ functions with the prescribed trace differ by an element of $H^1_0$. By the derivative bounds on the coefficients, the dual norm of the difference of their images under $\mathcal T$ is bounded by $C_0$ times their $H^1$ distance. For $m_0$ sufficiently large the preceding estimate bounds the pairing of this difference with the original difference below by $c$ times the squared distance, with $c>0$. Let $J_0:H^{-1}\to H^1_0$ be the inverse Riesz map. For $f\in H^{-1}$ the iteration map $H_R\mapsto H_R-\alpha J_0(\mathcal T H_R-f)$ preserves the prescribed trace. Expanding the squared distance between two images bounds it by $1-2\alpha c+\alpha^2 C_0^2$ times the original squared distance. This factor is less than one for small $\alpha>0$. Thus $\mathcal T$ has an inverse, continuous from $H^{-1}$ to the affine space by strong monotonicity. For functions with ordered boundary traces, \eqref{eq:mon} also gives comparison.

Starting with $w_0=u$, successively solve $\mathcal T w_{n+1}=m_0 w_n$ with the prescribed boundary values. Since $\mathcal T u\le m_0u$ and $\mathcal T v\ge m_0v$, we have
\[
                        u\le w_n\le w_{n+1}\le v .
\]
At the first step the prescribed trace lies between those of $u$ and $v$. Thus we may test $\mathcal T u-\mathcal T w_1\le0$ and $\mathcal T w_1-\mathcal T v\le0$ with the zero-trace functions $(u-w_1)_+$ and $(w_1-v)_+$, respectively. Subsequent iterates have the same trace, so comparison follows inductively from $m_0w_{n-1}\le m_0w_n\le m_0v$ and the supersolution inequality for $v$. On the fixed finite cylinder, dominated convergence gives convergence of $w_n$ in $L^2$. Applying the continuous inverse of $\mathcal T$ to the right-hand sides gives strong convergence in $H^1$. The limit $H_R$ is a weak solution of $\widetilde Q(H_R)=0$ and retains the order.

\emph{Interior estimates independent of the upper end.}
To pass to the limit as $R\to\infty$, take nested balls a fixed distance away from both ends. We seek estimates independent of $R$ and of the axial position of the center. First test with $\chi^2H_R$, where $\chi$ is a smooth cutoff in the ball. Since the flux vanishes at zero gradient, integration along the segment from zero to $DH_R$ gives $\widetilde{\mathcal A}(x,H_R,DH_R)\cdot DH_R\ge |DH_R|^2/2$. The terms involving derivatives of the cutoff, together with the lower-order term, are bounded in absolute value by $\tfrac14\int\chi^2|DH_R|^2+C\int(\chi^2+|D\chi|^2)H_R^2$. Thus the $H^1$ norm on the inner ball is bounded by a constant times the $L^2$ norm on the larger ball.

Let $\Delta_s$ denote the difference quotient in a coordinate direction with step $s$ and signed denominator $s$. Absorb the volume density into the coefficients and test with $-\Delta_{-s}(\chi^2\Delta_s H_R)$. After summation by parts the leading term in the difference quotient of the flux is a uniformly positive definite matrix applied to $D\Delta_s H_R$. The remaining terms are bounded by
\[
 C\big(|\Delta_s H_R|+|H_R|+|DH_R|+|H_R(\cdot+s)|+|DH_R(\cdot+s)|\big).
\]
To see this, first vary the gradient at fixed base point and function value, then vary the function value and finally the base point. The first step gives the positive definite matrix by averaging along the gradient segment. The last two are controlled by \eqref{eq:cutbound}, with the change in volume density contributing at most a constant times the magnitude of the flux. The difference quotient of the lower-order term may contain an additional term bounded by $C|D\Delta_s H_R|$. Pair this with $\chi^2\Delta_s H_R$ and include the terms in which the derivative falls on $\chi$. Young's inequality and the bound on the $L^2$ norm of the difference quotient by the first derivatives on the outer ball give $\|\chi D\Delta_s H_R\|_2\le C\|H_R\|_{H^1(\mathrm{outer})}$. Letting $s\to0$ yields the interior $H^2$ estimate.

Neither of these interior estimates depends on the particular dimension of the cylinder. Now fix the measurable coefficient matrix $a$ in \eqref{eq:linear-growth} at the solution and take a cutoff $\chi$ supported in a slightly smaller normal coordinate ball. In coordinates we have
\[
 \begin{split}
 a^{ij}\partial_{ij}(\chi H_R)&=f,\\
 f&=\chi f_0+2a^{ij}\partial_i\chi\,\partial_j H_R
                 +H_R\,a^{ij}\partial_{ij}\chi.
 \end{split}
\]
The cylinder has dimension three, so $H_R\in H^2$ gives $DH_R\in L^6$. The linear growth estimate \eqref{eq:linear-growth} gives
\[
 \|f\|_4\le C\|f\|_6\le C'\|H_R\|_{H^2(\mathrm{outer})}.
\]
Here we see the use of the global bound on $\partial_\rho\widetilde{\mathcal A}$ in Lemma~\ref{lem:truncate}. A term quadratic in the gradient on the right-hand side would at this stage belong only to $L^3$, which would not suffice for the required $L^4$ estimate.

Use the inverse Dirichlet Laplacian on the ball for $p=2,4$~\cite{GT}. In the scale-normalized norm on $W^{2,p}\cap W^{1,p}_0$, the map on the right-hand side of
\[
              y=\Delta_D^{-1}\big(f+(I-a):\partial^2y\big)
\]
has Lipschitz constant at most $C_p\|I-a\|_\infty$. By our initial choice of $\delta,\varrho$, this constant is less than $1/2$ for both exponents. Thus in the space for $p=4$ there is a unique fixed point of norm at most $2C_4\|f\|_4$. Since the ball is bounded, this fixed point also belongs to the space for $p=2$, with the same zero trace. Uniqueness in the latter space identifies it with $\chi H_R$. Morrey's embedding in three dimensions now bounds the interior $C^{1,1/4}$ norm by $C\|H_R\|_{L^2(\mathrm{outer})}$.

\emph{Return to the original equation.}
Since $0\le H_R\le v$ and $v$ decays uniformly, the interior estimate makes $H_R$ and $DH_R$ small enough for the original equation to hold on all sufficiently high strips a fixed distance from the upper end. The required height is independent of $R$. The leading coefficients are now uniformly H\"older continuous, and the lower-order term tends to zero in $C^{0,1/4}$ on interior balls. Indeed, this term vanishes at the zero graph at each base point. Integrating along the segment from zero to the first jet of the solution expresses it as a sum of products of $H_R$ and its first derivatives with averages of smooth functions. The additional terms from localization have the same form.

Localize once more on a ball whose closure lies in the region of the $C^{1,1/4}$ estimate. Moving the lower-order terms to the right leaves a linear equation with coefficients and right-hand side H\"older continuous up to the boundary. Its zero Dirichlet problem has a classical solution~\cite{GT}. By uniqueness for $p=2$, this solution is the localization of $H_R$. Interior Schauder estimates and successive differentiation of the equation on shrinking balls now give decay of derivatives of any fixed order. For each such order it suffices to leave a fixed margin around the balls.

Let $R\to\infty$ and take a diagonal subsequence on compact subsets of a sufficiently high open half-cylinder. The limit $w$ solves the original equation and satisfies $u\le w\le v$. A uniformly bounded number of balls covers each unit strip, giving the asserted $H^8$ decay.

\emph{Strict separation.}
It remains to decide whether $w$ can touch one of the graphs at one point and separate from it elsewhere. Consider the three nonnegative functions $w,w-u,v-w$. The corresponding operator differences satisfy $\Qtm(w)-\Qtm(0)=0$, $\Qtm(w)-\Qtm(u)\ge0$ and $\Qtm(v)-\Qtm(w)\ge0$. Integrate the derivatives of the coefficients along the segments joining the respective first jets and multiply by $-1$. For any one of the three functions $g_0$, we thus obtain, with the positive sign for the divergence,
\[
 \mathscr Lg_0=\Div(aDg_0+\beta_0 g_0)+c_1\cdot Dg_0+c_2g_0\le0.
\]
After incorporating the volume density, the coefficients are bounded and measurable. Since all the segments of integration lie in the same small neighborhood, the principal matrix is uniformly positive definite. These bounds allow us to take $q=4>3$ as the data exponent in the weak Harnack inequality~\cite{GT}. We apply it to this weak supersolution with zero source, keeping $\beta_0g_0$ inside the divergence. Taking exponent one in dimension three, we obtain, for all sufficiently small $r$ with $B_{4r}$ compactly contained in a coordinate patch of the open half-cylinder,
\[
             |B_{2r}|^{-1}\int_{B_{2r}}g_0\le C\inf_{B_r}g_0 .
\]
If $g_0$ vanishes at a point, the integral estimate and continuity imply that it vanishes throughout a neighborhood of that point. Its zero set is therefore both open and closed. The cut is connected, and $u>0$ at points of arbitrarily large height. Hence $w$ is everywhere positive. Since $u<v$, the two differences cannot both vanish identically. This proves the proposition. The closed half-cylinders used below will all have their bottom sections strictly inside this open half-cylinder.
\end{proof}

\subsection{Exponential approximation by a center trajectory}\label{sec:track}

Proposition~\ref{prop:middle} supplies a graph $w$ of zero expansion. There is still a difficulty in applying Proposition~\ref{prop:center} to it. The solution $w$ is defined only on a half-cylinder, and we do not know whether it extends to a solution on the whole cylinder. We shall show that if we allow an exponentially decaying correction to $w$ at large heights, the corrected function does extend to a solution of the truncated equation of Section~\ref{sec:center}. We shall then have to compare the size of this correction with that of the resulting solution and, in particular, with that of its axial derivative.

\begin{prop}\label{prop:match}
Let $w$ be the solution of Proposition~\ref{prop:middle}. For sufficiently small $\kappa>0$ there are projected initial data $d_{\rm tr}$ for which the corresponding global solution of the truncated equation in Proposition~\ref{prop:center} satisfies, on a sufficiently high half-cylinder,
\[
 w=u_{d_{\rm tr}}+\psi,\qquad
 \|\psi\|_{H^8(\Gamma\times(z,z+1))}\le C e^{-\kappa z}.
\]
For all large $s$, the projected initial data of the translated solution $u_{d_{\rm tr}}(x,z+s)$ at $z=0$ lie in the small neighborhood of the origin where the reduction applies, and the solution satisfies the untruncated equation near this section.
\end{prop}
\begin{proof}
We require decay of the correction only at the right end. We therefore keep the truncation of Section~\ref{sec:center} and change the weight. Take $0<\kappa<\eta$ sufficiently small. In the definition of $X_\eta^k$, replace the weight $e^{-\eta|n|}$ multiplying the norm of each strip before squaring by $e^{\kappa n}$. Denote the resulting space by $Y_\kappa^k$. Its elements decay at the right end and may grow at the left.

The operator $\cD:Y_\kappa^8\to Y_\kappa^6$ has a bounded inverse $J$. Indeed, on the kernel of the projection, conjugation by $e^{\kappa z}$ adds only $2\kappa\partial_z-\kappa^2$ to the unweighted operator, so we may perturb the unweighted inverse as in Section~\ref{sec:center}. For the scalar component take
\[
               \Pi Jf(z)=-\int_z^\infty(t-z)\Pi f(t)\dd t .
\]
The sign follows from $-(\Pi Jf)''=\Pi f$. With the weight included, the kernels for the function and its first derivative are bounded by $s e^{-\kappa s}$ and $e^{-\kappa s}$, respectively, both integrable on $s\ge0$. The equation controls the higher derivatives. Decay at the right end excludes every nonzero affine solution of the homogeneous equation, giving uniqueness.

The intervals entering the integral in \eqref{eq:cutoff} have uniformly bounded lengths and stay within a bounded distance of the point under consideration. Thus for every $H\in H^8_{\rm loc}$ and $\varpi\in Y_\kappa^8$ we have
\[
 \norm{\cN_{R_c}(H+\varpi)-\cN_{R_c}(H)}_{Y_\kappa^6}
             \le C_\kappa R_c\norm{\varpi}_{Y_\kappa^8}
\]
with a constant independent of $H$, since each truncated local map has a uniformly bounded derivative on its entire Sobolev space. Fix $\eta,\kappa$ first, then choose a single $R_c$ such that Proposition~\ref{prop:center} applies and $\theta_*=\|J\| C_\kappa R_c<1$.

Take $T_0$ large. Multiply $w$ by a smooth cutoff vanishing for $z\le T_0$ and equal to one for $z\ge T_0+1$, and extend by zero to the left. Denote the result by $H_0\in X_\eta^8$. Its residual
\[
 \mathfrak r=\cD H_0-\cN_{R_c}(H_0)
\]
belongs to $H^6$ and has compact support. Indeed, if all the intervals $I_t$ contributing to the integral at $z$ lie to the left of the transition region, $H_0$ vanishes on them. If they all lie to the right, then $H_0=w$ there, and for $T_0$ sufficiently large the local $H^8$ norms are so small that the truncation of the nonlinearity is inactive. The residual can therefore be nonzero only in a neighborhood of fixed width about the transition region.

Although the $Y_\kappa^6$ norm of $\mathfrak r$ is finite, it differs from the unweighted norm by a factor of order $e^{\kappa T_0}$. Thus moving the transition region to the right need not make the residual small in the weighted space. To see why its size will not matter, define, for every $\varpi\in Y_\kappa^8$,
\[
 \mathcal T_{\rm tr}(\varpi)
 =J\big(\cN_{R_c}(H_0+\varpi)-\cN_{R_c}(H_0)-\mathfrak r\big).
\]
This map is defined on the whole of $Y_\kappa^8$ and takes values in the same space. In estimating the difference of two images the residual $\mathfrak r$ cancels, giving
\[
 \begin{split}
 \|\mathcal T_{\rm tr}(\varpi_1)-\mathcal T_{\rm tr}(\varpi_2)\|_{Y_\kappa^8}
 &=\|J(\cN_{R_c}(H_0+\varpi_1)-\cN_{R_c}(H_0+\varpi_2))\|_{Y_\kappa^8}\\
 &\le\theta_* \|\varpi_1-\varpi_2\|_{Y_\kappa^8}.
 \end{split}
\]
There is therefore a unique fixed point $\varpi$, with
$\|\varpi\|_{Y_\kappa^8}\le\|J\|\|\mathfrak r\|_{Y_\kappa^6}/(1-\theta_*)$.

Since $\kappa<\eta$, the weights satisfy $e^{-\eta|j|}\le e^{\kappa j}$ on each integer strip. Hence $H_0+\varpi\in X_\eta^8$. The fixed point equation gives $\cD(H_0+\varpi)=\cN_{R_c}(H_0+\varpi)$. Denote the two projected initial data of this solution at $z=0$ by $d_{\rm tr}$. By global uniqueness in Proposition~\ref{prop:center}, $H_0+\varpi=u_{d_{\rm tr}}$. This identification is valid even if $d_{\rm tr}$ lies outside the parameter neighborhood of the local center manifold.

We now translate this global solution. At the right end the $H^8$ norm of $\varpi$ on unit strips decays like $e^{-\kappa z}$, and the corresponding norm of $H_0=w$ also tends to zero. Trace estimates on strips on either side of the section at height $z$ show that both projected initial data there tend to zero. By \eqref{eq:translate} the translated solution belongs to the local family, and the truncation is inactive near the new section at zero. Taking $\psi=-\varpi$ gives the stated bound, which also holds for every smaller positive decay rate with the same cutoff.
\end{proof}

\subsection{Decay of the reduced trajectory}

\begin{lemma}\label{lem:track}
For some $\kappa>0$ there is a trajectory of \eqref{eq:flow} tending to $(0,0)$ such that
\begin{equation}\label{eq:tracking}
 w(x,z)=\Um(a(z),p(z))(x)+\psi(x,z),\qquad
 \|\psi\|_{C^2(\Gamma\times[z,z+1])}=O(e^{-\kappa z}).
\end{equation}
For all sufficiently large $z$, we have $a>0$, $p=a'<0$ and $w_z<0$ everywhere on each section. Moreover,
\begin{equation}\label{eq:slow}
          e^{\eps z}\min\{a(z),-p(z)\}\longrightarrow\infty
                      \qquad\text{for every }\eps>0 .
\end{equation}
For all sufficiently small $a>0$,
\begin{equation}\label{eq:G}
 p^2=G(a)>0,\qquad G'=2\Fh(a,G),\qquad
 G(0)=G'(0)=G''(0)=0 .
\end{equation}
\end{lemma}
\begin{proof}
By Proposition~\ref{prop:match}, at sufficiently large heights the projected data of the translated solutions follow \eqref{eq:flow}. Sobolev embedding on unit strips gives \eqref{eq:tracking}. We must show that the exponentially small error is negligible even in comparison with the speed of the trajectory.

We do not yet know the sign of $a$, but $w$ is positive. We therefore begin with the positive function $m(z)=\Pi w(z)$. Fix the principal coefficients at $w$ and integrate the derivatives of the lower-order term along the segment from zero to the first jet of $w$. This gives a homogeneous linear equation for $w$ with uniformly H\"older continuous coefficients on sufficiently high strips. Since the $H^8$ norm of $w$ on unit strips tends to zero, the first derivatives of the principal coefficients are uniformly bounded. We can therefore also write the equation in divergence form. In local coordinates the resulting equation is uniformly elliptic, with bounds on all coefficients independent of the height of the strip.

Cover a strip of fixed width about $z$ by small balls, each with its fourfold enlargement in a coordinate patch of a wider strip. Since the cut is compact and connected, a Harnack chain~\cite{GT} of bounded length gives $\sup_{\rm strip}w\le C\inf_\Gamma w(\cdot,z)$. Moreover, $\inf_\Gamma w(\cdot,z)\le m(z)/\int_\Gamma e^*$. Applying interior Schauder estimates and projecting the equation onto the principal eigenfunction, we obtain
\[
         \sup_{x\in\Gamma}|J^2w(x,z)|\le C m(z),\qquad
         |m''(z)|=|\Pi\cN(w)(z)|\le C' m(z)^2 ,
\]
where $J^2$ includes axial derivatives. The second estimate uses $\Pi L=0$ and the fact that the nonlinear remainder vanishes to at least second order at the origin in the local jet variables.

For any $c>0$ we have $m''\le c^2m$ for all sufficiently large $z$. Hence $e^{-cz}(m'+cm)$ is then nonincreasing and tends to zero, so $m'+cm\ge0$. Thus $e^{cz}m$ is nondecreasing. Given $\eps>0$, choosing $c<\eps$ gives $e^{\eps z}m\to\infty$. In particular, taking $\eps=\kappa$ yields $e^{-\kappa z}=o(m)$. Since $a=m+O(e^{-\kappa z})$, eventually $a>0$ and $e^{\eps z}a\to\infty$ for every $\eps>0$.

A lower bound for $a$ does not directly give one for $|p|$. First we show that $p$ eventually has a fixed sign. Once the trajectory remains in a small neighborhood symmetric under $p\mapsto-p$, two distinct zeros of $p$ would allow the arc between them to be extended periodically by reflection, since the flow is reversible. Uniqueness would then make the original trajectory periodic from that point on. This is impossible for a nonconstant trajectory tending to the origin. Thus $p$ eventually has a fixed sign, which must be negative since $a$ approaches zero from above.

We can now use $a$ as parameter. By \eqref{eq:squared}, along this arc $G'=2\Fh(a,G)$ with $G=p^2$. As $a\downarrow0$, $G\to0$. Integrating the scalar equation up to the endpoint extends the solution by continuity to $G(0)=0$. The right-hand side is $C^3$, so $G'(0)=2\Fh(0,0)=0$ and, since $D\Fm(0,0)=0$,
\[
 G''(0)=2\Fh_a(0,0)+2\Fh_G(0,0)G'(0)=0.
\]

Since $G$ may vanish to infinite order at the origin, a Taylor expansion there need not give the lower bound we seek. Following the proof of Glaeser's square root inequality~\cite{Glaeser}, we estimate the logarithmic derivative of $|p|$ along the trajectory. The three vanishing initial values in \eqref{eq:G} allow us to extend $G$ by zero to the left as a $C^2$ function. Given $\ell>0$, shrink the interval so that $|G''|\le\ell$. Since $G'=o(a)$, the point $a-G'(a)/\ell$ is still in the interval for small positive $a$. Taylor's inequality gives
\[
 0\le G(a-G'(a)/\ell)\le G(a)-\frac{|G'(a)|^2}{2\ell}.
\]
Thus $|G'|/\sqrt G\le\sqrt{2\ell}$ for all sufficiently small positive $a$. As $\ell$ is arbitrary and $a'=p=-\sqrt G$, we obtain
\[
             |\partial_z\log(-p)|=\frac{|G'|}{2\sqrt G}\longrightarrow0 .
\]
Given $\eps>0$, the absolute value of this logarithmic derivative is at most $\eps/2$ for all sufficiently large heights. Integration gives $-p(z)\ge c_\eps e^{-\eps z/2}$, proving \eqref{eq:slow}.

Finally, evenness of $\Um$ in $p$ gives $\Um_p=O(|p|)$ uniformly, and $\Um_a\to e>0$. Hence
\[
 w_z=\Um_a p+\Um_p p'+\psi_z
     = (e+o(1))p+O(e^{-\kappa z}).
\]
Here we have used $p'\to0$. By \eqref{eq:slow} the last term is $o(|p|)$. Since $\min e>0$, it follows that $w_z<0$ everywhere at all sufficiently large heights.
\end{proof}

\section{Strict Barriers and the Proof of Splitting in Four Dimensions}\label{sec:barriers}

We saw in the preceding section that, at any sufficiently large height $T$, at least one of the inequalities $u\le w\le v$ is strict throughout the cut. By compactness of the cut, we can translate one of the two graphs in this strict inequality a short distance in the $z$ direction without disturbing their order at height $T$. The difficulty is that all three functions tend to zero as $z\to\infty$. If we slide one graph along the half-cylinder, the two graphs may cease to be ordered without ever having a first point of contact at finite height.

Write \eqref{eq:tracking} as $w=V+\psi$, where $V=\Um(a,p)$. A small change in the initial data of the orbit $(a,p)$ at $T$ produces a graph close to $V$ on any fixed finite interval. Far enough along the cylinder, however, the perturbed orbit may differ considerably from the original one. We shall use this fact to prescribe the order of the graphs at the upper end of a finite cylinder.

Specifically, we fix the initial position $a_*=a(T)$ and vary only the square $G(a_*)=p(T)^2$ of the initial velocity. A slightly faster orbit crosses $a=0$ and yields a lower barrier for comparison with $v$. With a suitable small decrease in speed, the orbit turns back before reaching zero and returns all the way to $a_*$. This gives an upper barrier for comparison with $u$. The lengths of both cylinders tend to infinity as the change in speed tends to zero.

\paragraph{Order of the choices.}\label{sec:choices}
For the comparisons on finite cylinders to imply \eqref{eq:shift}, the translation $d_*$ chosen at the lower end must be independent of the length of the cylinder. We therefore collect here the choices made in the preceding two sections and specify when the remaining parameters are fixed.
\begin{enumerate}[label=\textup{(\roman*)}]
\item The exponents $2,4$ and the corresponding bounds for the inverse of the Laplacian determine how small we take $\delta,\varrho$. We then fix $Z_0$ and $m_0$ and let $R\to\infty$ to obtain the intermediate solution $w$.
\item Having chosen the weights $\eta$ and $0<\kappa<\eta$, we take $R_c$ small enough that both maps used in the construction are contractions. Fixing $T_0$ then gives the decomposition $w=V+\psi$ and fixes the constants in the exponential decay estimate.
\item Choose $0<\mu<\kappa/4$ and put $\sigma_{\rm bar}=\kappa/2$. First fix the equivalent norm used below to estimate the orbits and the small neighborhoods on which we estimate the vector field and the linearized operator. Then take $T$ so large that $u,v,w$ are defined from $T-1$ onwards and, for all $z\ge T$, the original orbit stays in the interior of the chosen neighborhood, $w_z<0$, and the relative error bound \eqref{eq:relative} below holds. We shall see that both new orbits remain in this neighborhood for sufficiently small changes in the initial velocity. This fixes $a_*=a(T)>0$, so we can now determine the constants that are allowed to depend on $T$.
\end{enumerate}
According to which inequality is strict at height $T$, we choose $d_*$ as in Section~\ref{sec:slide}. We next fix the coefficient $B_T$ in \eqref{eq:strict} and, where needed, the length $L_1$ of the initial interval. Only then do we let the perturbation $\vartheta$ tend to zero, restricting it in the case of the returning orbit to the regular values specified below. Thus the order in the last stage is
\[
 (\kappa,\mu,\sigma_{\rm bar})\ \longrightarrow\ T\
 \longrightarrow\ (d_*,B_T,L_1)\ \longrightarrow\ \vartheta\downarrow0.
\]
In particular, the same $d_*>0$ serves for the entire sequence of finite cylinders.

\subsection{Perturbing the square of the initial velocity}

Since $a$ decreases strictly with $z$ along the original orbit, we can use position $\alpha$ as the independent variable. We can then compare the speeds of the different orbits as they pass through the same point. With $T$ and $a_*$ fixed as above, solve the two scalar initial value problems
\begin{equation}\label{eq:perturbed}
 G_\pm'=2\Fh(\alpha,G_\pm),\qquad
 G_\pm(a_*)=G(a_*)\pm\vartheta .
\end{equation}
Here $\vartheta>0$ is sufficiently small. We use the extension of $\Fh$ to negative values of its second argument constructed in Section~\ref{sec:center}. Thus we can follow the scalar solution throughout $[0,2a_*]$ even if the corresponding orbit turns back before reaching the origin. Indeed, the original scalar solution exists on this interval and, by continuous dependence, so do the perturbed solutions for all sufficiently close initial values.

\begin{figure}[tbp]
\centering
\begin{adjustbox}{max width=\linewidth}
\begin{tikzpicture}[>=Latex, font=\small]
  % Axes in (a,p) phase plane
  \draw[->, thin, black!70] (-2.9,0) -- (6.5,0) node[right, font=\footnotesize] {$a$};
  \draw[->, thin, black!70] (0,-2.90) -- (0,1.75) node[above, font=\footnotesize] {$p=a'$};
  % Vertical line a = a_*
  \draw[thin, dashed, black!45] (4.6,-2.39) -- (4.6,1.68);
  \node[above right, font=\footnotesize, black!75] at (4.65,0.06) {$a_*=a(T)$};

  % Reference trajectory: (4.6,-1.60) -> tangentially into (0,0) (G(0)=G'(0)=G''(0)=0)
  \draw[very thick, color=ink, postaction={decorate},
        decoration={markings, mark=at position 0.48 with {\arrow{Latex}}}]
    (4.6,-1.60) .. controls (3.05,-0.98) and (1.40,0) .. (0,0);

  % Faster arc: (4.6,-2.28) -> crosses a=0 at (0,-0.88) -> (-1.70,-0.94) at z=R_+
  \draw[very thick, color=link, postaction={decorate},
        decoration={markings, mark=at position 0.42 with {\arrow{Latex}},
                              mark=at position 0.86 with {\arrow{Latex}}}]
    (4.6,-2.28) .. controls (2.9,-1.65) and (1.15,-1.00) .. (0,-0.88)
    .. controls (-0.55,-0.86) and (-1.15,-0.89) .. (-1.70,-0.94);
  \fill[color=link] (0,-0.88) circle (1.6pt);
  \draw[thin, color=link!65] (0,-0.88) -- (-0.48,-0.46)
    node[left, font=\footnotesize, color=link] {$-\sqrt{G_+(0)}$};
  \fill[color=link] (-1.70,-0.94) circle (1.8pt)
    node[below, font=\footnotesize, color=link, align=center, yshift=-3pt] {$(a_+(R_+),p_+(R_+))$\\[-1pt]$a_+(R_+)\le -c\sqrt\vartheta$};

  % Slower arc: (4.6,-0.98) -> turns orthogonally at (1.65,0) -> symmetric return to (4.6,+0.98) at z=R_-
  \draw[very thick, red!70!black, postaction={decorate},
        decoration={markings, mark=at position 0.28 with {\arrow{Latex}},
                              mark=at position 0.76 with {\arrow{Latex}}}]
    (4.6,-0.98) .. controls (3.15,-0.65) and (1.65,-0.44) .. (1.65,0)
    .. controls (1.65,0.44) and (3.15,0.65) .. (4.6,0.98);
  \fill[red!70!black] (1.65,0) circle (1.8pt);
  \draw[thin, red!65!black] (1.65,0) -- (1.10,0.58)
    node[above, font=\footnotesize, red!70!black] {$a_\vartheta^{\rm turn}\gg\sqrt\vartheta$};

  % Start and return endpoints on a = a_*
  \fill[color=ink] (4.6,-1.60) circle (1.7pt) node[right=4pt, font=\footnotesize, color=ink] {reference};
  \fill[color=link] (4.6,-2.28) circle (1.7pt) node[right=4pt, font=\footnotesize, color=link] {faster arc};
  \fill[red!70!black] (4.6,-0.98) circle (1.7pt) node[right=4pt, font=\footnotesize, red!70!black] {slower arc};
  \node[right, font=\footnotesize, red!70!black] at (6.37,-0.98) {$p_-(T)=-\sqrt{G(a_*)-\vartheta}$};
  \node[right, font=\footnotesize, color=ink] at (6.55,-1.60) {$p(T)=-\sqrt{G(a_*)}$};
  \node[right, font=\footnotesize, color=link] at (6.37,-2.28) {$p_+(T)=-\sqrt{G(a_*)+\vartheta}$};
  \fill[red!70!black] (4.6,0.98) circle (1.8pt) node[right, font=\footnotesize, red!70!black] {$z=R_-$};
  \fill[black] (0,0) circle (1.6pt) node[above right, font=\footnotesize, xshift=1pt, yshift=1pt] {$(0,0)$};
\end{tikzpicture}
\end{adjustbox}
\caption{Phase portrait of the reversible reduced flow $a'=p$, $p'=\Fm(a,p)$ near $(0,0)$. At $z=T$ the three trajectories have the same position $a_*=a(T)$ and different negative velocities. The reference orbit $p=-\sqrt{G(a)}$ (dark blue) approaches $(0,0)$ tangentially as $z\to\infty$. Perturbing $G(a_*)$ by $+\vartheta$ yields the faster arc (teal), which crosses $a=0$ and reaches $a_+(R_+)\le -c\sqrt\vartheta<0$. Perturbing by $-\vartheta$ at a regular value yields the slower arc (crimson), which turns transversely at a simple root $a_\vartheta^{\rm turn}\gg\sqrt\vartheta$ and returns by $p\mapsto-p$ symmetry to $a_-(R_-)=a_*>0$. The two arcs give the terminal values used in constructing the strict barriers $\ell_\vartheta$ and $h_\vartheta$, respectively.}
\label{fig:phase}
\end{figure}
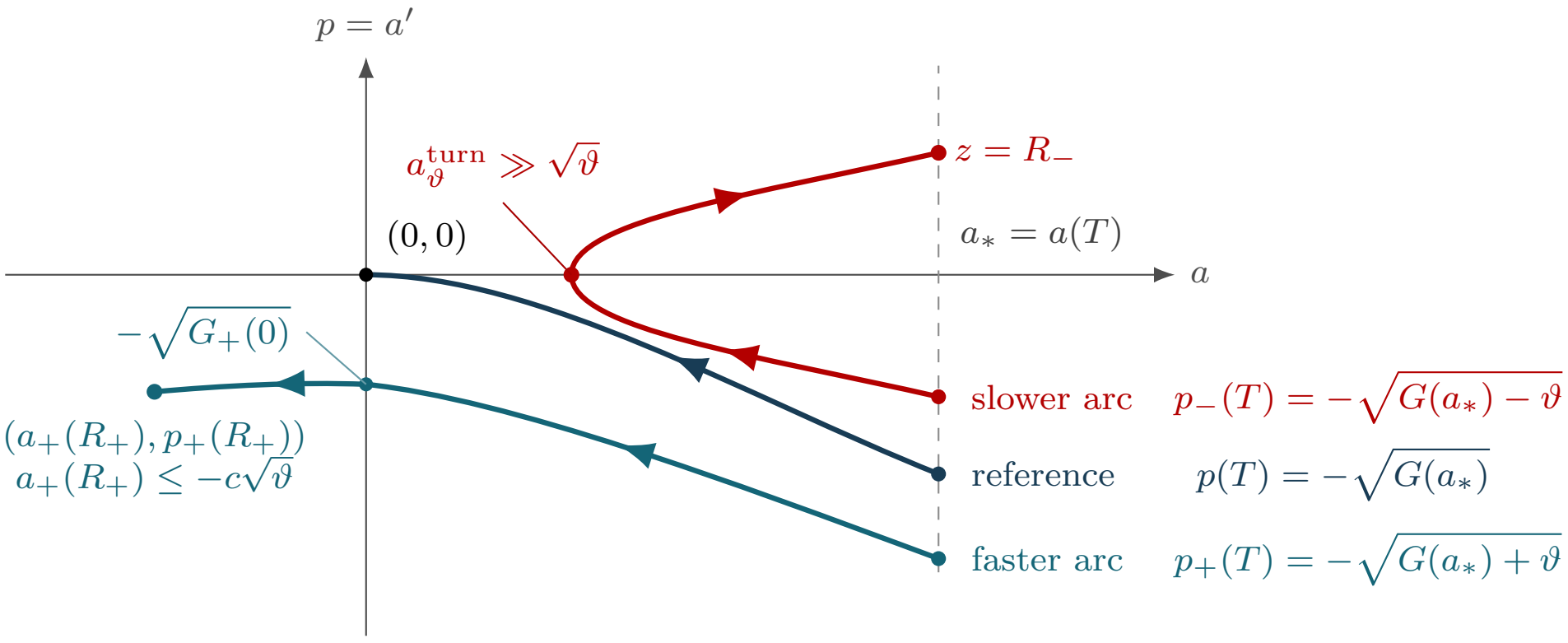

Let $\widetilde G_c$ denote the solution with value $c$ at $a_*$. Differentiating with respect to the initial value and solving the resulting linear equation gives
\[
 \partial_c \widetilde G_c(\alpha)=
 \exp\!\left(2\int_{a_*}^\alpha\partial_G\Fh(t,\widetilde G_c(t))\dd t\right).
\]
In the fixed small neighborhood this derivative is bounded above and bounded away from zero. Integrating with respect to the initial value, we obtain, with positive constants $c,C$,
\[
               c\vartheta\le\pm(G_\pm-G)\le C\vartheta .
\]
Take $\vartheta<G(a_*)$ and solve \eqref{eq:flow} with initial data $(a_*,-\sqrt{G_\pm(a_*)})$ at height $T$. On the interval where $a_\pm$ decreases, uniqueness for the scalar equation gives $p_\pm^2=G_\pm(a_\pm)$. Figure~\ref{fig:phase} shows the two orbits together with the original one.

\paragraph{The orbit that crosses zero.}
Since $G_+\ge c\vartheta$, the time to reach zero from $a_*$ is
$\int_0^{a_*}G_+^{-1/2}\dd \alpha\le a_*/\sqrt{c\vartheta}$. The velocity at the crossing is $-\sqrt{G_+(0)}$, whose magnitude lies between $\sqrt{c\vartheta}$ and $\sqrt{C\vartheta}$. Continue the solution of the two-dimensional system for one further unit of time and denote the resulting height by $R_+$. The origin is an equilibrium, so Gronwall's inequality bounds both coordinates by $O(\sqrt\vartheta)$ throughout this last unit interval. Since $\Fm$ and its first derivatives vanish at the origin, the acceleration is $O(\vartheta)$. Integrating twice and expanding $\Um$ at the origin gives
\[
 a_+(R_+)=-\sqrt{G_+(0)}+O(\vartheta),\qquad
 V_+(\cdot,R_+)\le-c_1\sqrt\vartheta,\qquad V_+=\Um(a_+,p_+).
\]
Here we used $\Um_a(0,0)=e>0$, $\Um_p(0,0)=0$, and the fact that $e$ has a positive minimum on the compact cut.

\paragraph{The orbit that turns back.}
For the slower orbit, $G_-(0)<0<G_-(a_*)$ guarantees a root of $G_-$ in $(0,a_*)$. If the first root encountered on the way down from $a_*$ is a multiple root, however, the orbit may take infinite time to reach it. Since we need only a sequence of perturbations tending to zero, we shall choose this sequence so that the first root is simple in each case.

For $0\le\alpha\le a_*$ let $\mathcal H_\alpha$ solve the scalar equation with $\mathcal H_\alpha(\alpha)=0$. On a fixed rectangle about the origin let $|2\Fh|\le M$. Since $a_*=a(T)\to0$, the bound $|\mathcal H_\alpha(s)|\le M(s-\alpha)$ prevents exit before $s=a_*$ for all sufficiently large $T$. By uniqueness, $G_-$ vanishes at $\alpha$ if and only if
\[
                     \vartheta=\Xi(\alpha)=G(a_*)-\mathcal H_\alpha(a_*).
\]
Write $G_-(\alpha;\vartheta)$ to show the dependence on the initial data. Differentiable dependence of the solution on the initial time implies that $\Xi$ is $C^1$. Since $G(0)=0$, we have $\Xi(0)=0$. For $0<\alpha\le a_*$, the strict inequality $\mathcal H_\alpha(\alpha)=0<G(\alpha)$ persists up to $a_*$ by uniqueness for the scalar equation, so $\Xi(\alpha)>0$. Moreover $\Xi(a_*)=G(a_*)$. By Sard's theorem in one dimension, we can choose a sequence of regular values in $(0,G(a_*))$ tending to zero.

Differentiating the identity $G_-(\alpha;\Xi(\alpha))=0$ gives, at each such root,
\[
 \partial_\alpha G_-(\alpha;\vartheta)=-\partial_\vartheta G_-(\alpha;\vartheta)\,\Xi'(\alpha).
\]
Here $\vartheta=\Xi(\alpha)$. The formula for the derivative with respect to the initial value gives $\partial_\vartheta G_-<0$, and regularity of the value gives $\Xi'(\alpha)\ne0$. Thus every root in $(0,a_*)$ for this choice of $\vartheta$ is simple. Let $a_{\vartheta}^{\rm turn}$ be the largest of these roots. Since $\Xi$ has a positive minimum on every compact subinterval of $(0,a_*]$, it follows that $a_{\vartheta}^{\rm turn}\to0$.

To the right of this largest root $G_->0$, so $G_-'(a_{\vartheta}^{\rm turn})>0$. Hence, in a right neighborhood of the root, $G_-(\alpha)$ is bounded below by a positive constant times $\alpha-a_{\vartheta}^{\rm turn}$. The constant may depend on the regular value, but this suffices for the integrability of $G_-^{-1/2}$ at the endpoint. When the orbit reaches the root, $p_-=0$ and $p_-'=G_-'(a_{\vartheta}^{\rm turn})/2>0$. By reversibility the orbit turns there and takes the same time to return to $a_*$. Write $R_-$ for the height at which it returns. Throughout the excursion we have
\begin{equation}\label{eq:turn}
 a_{\vartheta}^{\rm turn}\le a_-\le a_*,\qquad p_-^2\le G(a_-),\qquad
                   a_{\vartheta}^{\rm turn}/\sqrt\vartheta\longrightarrow\infty .
\end{equation}
The last limit follows from $G(a_{\vartheta}^{\rm turn})\ge c\vartheta$ and $G(\alpha)=o(\alpha^2)$. Put $V_-=\Um(a_-,p_-)$.

For each fixed $L>0$, both $a$ and $-p$ along the original orbit have positive lower bounds on $[T,T+L]$. By continuous dependence on the initial data, both $a_+$ and $a_-$ stay positive and strictly decreasing on this interval when $\vartheta$ is sufficiently small. Thus $R_\pm\to\infty$. While the position is nonnegative we have $0\le a_\pm\le a_*$ and $p_\pm^2\le\max_{[0,a_*]}G+C\vartheta$. We have already estimated the orbit for the unit interval after the crossing. Consequently, by taking $T$ sufficiently large and then $\vartheta$ sufficiently small, we keep both orbits in the prescribed neighborhood throughout their respective intervals. By \eqref{eq:flow} and the regularity of $\Um$, the graphs and their derivatives through order two are uniformly small as well.

\subsection{Construction of the strict barriers}

The graphs $V_\pm$ now have the required properties at the upper ends of the cylinders. Near the lower end, however, they converge to $V$ as $\vartheta\to0$, whereas the strict inequality we have there involves $w=V+\psi$. We therefore add the same function $\psi$ to both graphs. They will no longer solve the original equation. To see how much we must adjust them to obtain strict barriers, we first estimate the error introduced by adding $\psi$.

Although the lengths of the intervals tend to infinity as $\vartheta\downarrow0$, the function $\psi$ decays exponentially with height. We can therefore allow the perturbation to grow with height provided its growth rate is sufficiently small. Recall that $0<\mu<\kappa/4$ and $\sigma_{\rm bar}=\kappa/2$. At the origin the differential of the vector field in \eqref{eq:flow} is $(a,p)\mapsto(p,0)$. In the norm $|a|+C|p|$ the operator norm of this linear map is at most $1/C$, which we make less than $\mu/2$ by taking $C$ large. On a sufficiently small symmetric convex neighborhood of the origin the vector field then has Lipschitz constant at most $\mu$. Since $G(a_*)>0$ is fixed, changing the square of the initial velocity by $\vartheta$ changes the velocity itself by only $O_T(\vartheta)$. Applying Gronwall's inequality and using the differential equation and the $C^6$ regularity of $\Um$, we obtain
\begin{equation}\label{eq:jet}
 |J^2(V_\pm-V)|\le C_T\vartheta e^{\mu(z-T)},\qquad T\le z\le R_\pm .
\end{equation}
The second jets here include derivatives with respect to $z$. Indeed, applying the vector field once and twice to $\Um$ gives the first and second derivatives of the graph with respect to $z$. Both expressions, together with the requisite spatial derivatives, are locally Lipschitz functions of $(a,p)$.

We first use \eqref{eq:jet} to compare the sizes of $V_+$ and $\psi$ at the upper end. By \eqref{eq:slow} and \eqref{eq:G}, the original orbit satisfies $a>0$ and $p^2=G(a)=o(a^2)$. The expansion $\Um(a,p)=e a+O(a^2+p^2)$ shows that $V$ is still positive at $R_+$, whereas $V_+\le-c_1\sqrt\vartheta$ there. Applying \eqref{eq:jet} to their difference yields $\sqrt\vartheta\le C_T'\vartheta e^{\mu(R_+-T)}$, whence
\[
 e^{-\kappa R_+}
 \le e^{-\kappa T}(C'_T\sqrt\vartheta)^{\kappa/\mu}
 =o(\sqrt\vartheta).
\]
Thus adding $\psi$ leaves the sign of $V_+$ at the upper end unchanged.

Put $W_\pm=V_\pm+\psi$. On every fixed finite cylinder starting at $T$, the graphs $W_\pm$ converge to $w$. If we were to estimate $\Qtm(W_\pm)$ using only the exponential decay of $\psi$, the resulting bound at the lower end $T$ would be independent of $\vartheta$. To obtain a bound tending to zero with $\vartheta$ even there, we use all three equalities $\Qtm(V_\pm)=\Qtm(V)=\Qtm(V+\psi)=0$. They allow us to express $\Qtm(W_\pm)$ as a mixed second difference in the two perturbations, giving
\[
 |\Qtm(W_\pm)|\le C|J^2(V_\pm-V)|\,|J^2\psi|
                  \le C_T''\vartheta e^{-(\kappa-\mu)(z-T)} .
\]
Indeed, fix the base point in a coordinate chart and write $\Qtm$ as a smooth function $\mathcal B$ of the second jet. Set $J_0=J^2 V$, $X=J^2(V_\pm-V)$ and $Y=J^2\psi$. By the uniform smallness of the jets, the parallelogram $J_0+tX+sY$, $0\le t,s\le1$, lies in a fixed small neighborhood of the zero jet. Two applications of the fundamental theorem of calculus give
\[
 \mathcal B(J_0+X+Y)-\mathcal B(J_0+X)-\mathcal B(J_0+Y)+\mathcal B(J_0)
 =\int_0^1\!\!\int_0^1 D^2\mathcal B(J_0+tX+sY)[X,Y]\dd t\dd s.
\]
The last three terms on the left vanish, and the right-hand side is bounded in absolute value by $C|X|\,|Y|$. Substitution of \eqref{eq:jet} and \eqref{eq:tracking} proves the estimate. In particular, at the lower end, where $Y$ is independent of $\vartheta$, the factor $|X|$ still supplies the required factor of $\vartheta$.

To make the expansions strictly negative on one graph and strictly positive on the other, take $\phi(x,z)=e(x)e^{-\sigma_{\rm bar}(z-T)}$. Since $Le=0$, it follows from \eqref{eq:lin} that $D\Qtm(0)\phi=-\sigma_{\rm bar}^2\phi$. Also $|J^2\phi|\le C\phi$, so $D\Qtm(\rho)\phi\le-\sigma_{\rm bar}^2\phi/2$ for any graph $\rho$ whose second jet lies in a sufficiently small neighborhood of zero.

Having taken $T$ sufficiently large in the order specified at the beginning of this section, fix $B_T>0$ so that $B_T\sigma_{\rm bar}^2\min e/2>C_T''$. Take $\vartheta$ small enough for the derivative bound to hold along each entire segment from $W_\pm$ to the corresponding corrected graph below. Since $\kappa-\mu>\sigma_{\rm bar}$, the correction decays more slowly with height than our bound on the error. Integration along the two segments gives
\begin{align}
 \ell_\vartheta&=W_++B_T\vartheta\phi,&\Qtm(\ell_\vartheta)&<0,\nonumber\\
 h_\vartheta&=W_--B_T\vartheta\phi,&\Qtm(h_\vartheta)&>0 .\label{eq:strict}
\end{align}
Both strict barriers still converge uniformly to $w$ on each fixed finite interval. At height $R_+$, both $\psi$ and the new correction are $o(\sqrt\vartheta)$, so $\ell_\vartheta(\cdot,R_+)<0$.

For the upper barrier we must also show that $h_\vartheta$ remains positive throughout the cylinder. The slower orbit takes longer than the original one to reach any lower position from $a_*$, so $a_-(z)\ge a(z)$ on the descending arc. After the turn $a_-$ increases while $a$ continues to decrease, and the inequality persists. By \eqref{eq:turn} and $G(\alpha)=o(\alpha^2)$, the error in $V_-=e a_-+O(a_-^2+p_-^2)$, divided by $a_-$, tends uniformly to zero as $a_*\downarrow0$. Hence $V_-\ge c_0a_-$ with $c_0=\min e/2$ independent of $T$. In view of \eqref{eq:slow} we may require, when choosing $T$, that
\begin{equation}\label{eq:relative}
 |\psi(x,z)|\le c_0 a(z)/4\qquad(z\ge T).
\end{equation}
By \eqref{eq:turn}, $B_T\vartheta\max e=o(a_{\vartheta}^{\rm turn})$. Thus $h_\vartheta\ge c_0 a_-/2>0$ for sufficiently small $\vartheta$. In particular, since $a_-(R_-)=a_*$, the upper barrier at $R_-$ has the positive lower bound $c_0a_*/2$ independent of $\vartheta$.

\subsection{Sliding on finite cylinders}\label{sec:slide}

\begin{prop}[Translation in the critical case]\label{prop:shift-critical}
Let $u,v$ be the two depth graphs defined by \eqref{eq:graphs}. If the principal eigenvalue on $\Gamma=H\cap S'$ is $\lambda=0$, there exists $d_*\in(0,1)$ for which \eqref{eq:shift} holds.
\end{prop}
\begin{proof}
By Proposition~\ref{prop:middle}, at least one of $w<v$ and $u<w$ holds everywhere. We choose the translation $d_*$ at the lower end on the side where the inequality is strict and apply the sliding method~\cite{BN}. The terminal values of the barriers constructed in the preceding subsection rule out contact at the upper end. At a first interior contact we can compare \eqref{eq:strict} with the viscosity inequalities \eqref{eq:weak}~\cite{CIL}.

\paragraph{Case 1. $w<v$.}
By compactness and continuity, we can choose $0<d_*<1$ so that $w(x,T)<v(x,T+d_*)$ for every $x$. We first show that for all sufficiently small $\vartheta$,
\begin{equation}\label{eq:bottom}
            \ell_\vartheta(x,s)<v(x,T+d_*)\qquad(T\le s\le R_+).
\end{equation}
On any fixed interval $[T,T+L_1]$, the difference $w(x,s)-v(x,T+d_*)$ has a strictly negative upper bound, since $w$ decreases strictly with height. Uniform convergence gives \eqref{eq:bottom} on this interval. For the remainder of the cylinder, observe that before the crossing we have $a_+\le a$ by comparison of the times to reach the same position, and $p_+^2\le G(a_+)+C\vartheta$. During the unit interval after the crossing both coordinates are $O(\sqrt\vartheta)$. We first take $L_1$ large so that $a$, $\max_{[0,a]}G$ and the exponentially decaying function $\psi$ are sufficiently small on the remaining interval. Since $\Um$ is continuous and $\Um(0,0)=0$, we can then take $\vartheta$ small enough to keep $\ell_\vartheta$ below half of $\min_x v(x,T+d_*)$ throughout this interval.

Now compare $\ell_\vartheta(x,z+s)$ with $v(x,z+d_*)$ on $T\le z\le R_+-s$, decreasing $s$ from $R_+-T$ to zero. The first function is strictly smaller than the second at the lower end by \eqref{eq:bottom}, and at the upper end because $\ell_\vartheta(\cdot,R_+)<0$. The maximum of their difference depends continuously on $s$. Indeed, setting $z=T+t(R_+-s-T)$ puts the maximization problem on the fixed set $\Gamma\times[0,1]$. Initially the height interval reduces to a point and the maximum is strictly negative.

If the maximum first reaches zero, the contact must occur in the interior. There the translated lower barrier tests the translated $v$ from below. Since $\Qtm$ commutes with translations, the viscosity supersolution inequality requires the expansion of the test graph to be nonnegative, contrary to \eqref{eq:strict}. We can thus continue to $s=0$. Since $R_+\to\infty$, letting $\vartheta\to0$ at each fixed $z\ge T$ gives $u(x,z)\le w(x,z)\le v(x,z+d_*)$.

\paragraph{Case 2. $u<w$.}
Choose $0<d_*<1$ so that $u(x,T-d_*)<w(x,T)$ for every $x$. This time keep the upper barrier $h_\vartheta(x,z)$ fixed and compare it with $u(x,z-d_*+s)$ on $[T,R_-]$. Since $u$ is nonincreasing in height and $h_\vartheta(\cdot,T)$ converges uniformly to $w(\cdot,T)$, for all sufficiently small $\vartheta$ and all $s\ge0$ we have $u(x,T-d_*+s)<h_\vartheta(x,T)$ at the lower end. At the upper end, $u(x,R_--d_*+s)\le u(x,R_--d_*)$ tends uniformly to zero as $R_-\to\infty$, whereas $h_\vartheta(\cdot,R_-)$ has a fixed positive lower bound.

Fix such a $\vartheta$. The upper barrier $h_\vartheta$ has a positive minimum on the compact cylinder. Thus for sufficiently large $s$ the translated $u$ lies strictly below $h_\vartheta$ everywhere. As we decrease $s$, any first interior contact must occur where the translated $u$ equals $h_\vartheta$ and is therefore strictly positive. We may then use $h_\vartheta$ as an upper test, and the viscosity subsolution inequality gives $\Qtm(h_\vartheta)\le0$, again contradicting \eqref{eq:strict}. Hence at $s=0$ we have $u(x,z-d_*)\le h_\vartheta(x,z)$. As $\vartheta\downarrow0$ along the chosen sequence of regular values, each fixed $z\ge T$ eventually lies in the interval of comparison. It follows that $u(x,z-d_*)\le w(x,z)\le v(x,z)$.

Replacing $z$ by $z-d_*$ in the conclusion of the first case, we see that in either case \eqref{eq:shift} holds for all sufficiently large $z$ with $d_*>0$ fixed.
\end{proof}

\subsection{Proof of the main theorem}\label{sec:end}

\begin{proof}[Proof of Theorem~\ref{thm:main}]
We return to the supremum in \eqref{eq:E}. If it is attained at a point of $P$, Proposition~\ref{prop:hit} gives a timelike line. Otherwise a sequence in $S\cap P$ approaching the supremum gives the two depth graphs $u,v$ of Section~\ref{sec:graphs}. By Proposition~\ref{prop:linearization}, the principal eigenvalue on the later cut is nonnegative. If it is positive, Lemma~\ref{lem:shift-positive} gives \eqref{eq:shift}. If it vanishes, Proposition~\ref{prop:shift-critical} gives the same estimate.

Take the points and heights in \eqref{eq:near}--\eqref{eq:order}. Since $\eps_n\to0$ and $d_*>0$ is fixed, for all sufficiently large $n$ the height $z=z_n+d_*-\eps_n$ exceeds $z_n$ and lies in the range of \eqref{eq:shift}. The strict decrease of $v$ with height now gives
\[
 v(x_n,z_n)\le u(x_n,z_n-\eps_n)
            = u(x_n,z-d_*)\le v(x_n,z)<v(x_n,z_n).
\]
This contradiction proves that the supremum is attained in $P$.

At a point of attainment the past and future rays join to form a timelike line, complete in both directions by hypothesis. Since the spacetime is globally hyperbolic and timelike geodesically complete and satisfies the timelike convergence condition, the Lorentzian splitting theorem~\cite{GV} now gives a global isometry with $(\R\times\Sigma,-dt^2+h_\Sigma)$. Each timelike product line meets the original compact Cauchy hypersurface exactly once. Projection along these lines maps the hypersurface onto $\Sigma$, so $\Sigma$ is compact. The product structure shows that $\Sigma$ is a smooth connected three-manifold without boundary. Replacing $t$ by $-t$ if necessary makes the isometry time-orientation preserving.
\end{proof}

Once we have the splitting, the timelike convergence condition also implies that the spatial metric has nonnegative Ricci curvature. Indeed, for any $X\in T\Sigma$ and sufficiently small nonzero $\varepsilon$, the vector $\partial_t+\varepsilon X$ has negative squared norm $-1+\varepsilon^2 h_\Sigma(X,X)$. Since the time and mixed components of the Ricci tensor of the product vanish, we have
\[
 0\le\Ric_g(\partial_t+\varepsilon X,\partial_t+\varepsilon X)
     =\varepsilon^2\Ric_{h_\Sigma}(X,X).
\]
Thus $\Ric_{h_\Sigma}\ge0$.

\section{Extension to General Dimensions}\label{sec:dimensions}

Looking back at the construction of a timelike line, we see that we used no topological property peculiar to two-dimensional cuts. A change in the spacetime dimension affects the rate at which a bundle of light rays focuses and several constants in the maximum principle argument. More importantly, the regularity estimates on both cylinders depend on the dimension. For the center manifold reduction it suffices to raise the order of the Sobolev spaces. In the construction of the intermediate solution, however, we start with only an $L^2$ bound on the second weak derivatives. In higher dimensions we need several steps to pass from this bound to control of the first derivatives.

\begin{theorem}\label{thm:general}
Let $n\ge3$ and let $(M^n,g)$ be a smooth, connected, time-oriented Lorentzian manifold without boundary. Suppose that $M$ is globally hyperbolic with a compact Cauchy hypersurface, that every timelike geodesic is complete in both time directions, and that $\Ric_g(X,X)\ge0$ for every timelike vector $X$. Then there exist a smooth, compact, connected Riemannian manifold $(\Sigma^{n-1},h_\Sigma)$ without boundary and a time-orientation-preserving isometry from $(M,g)$ onto the product
\[
  (\R\times\Sigma^{n-1},-dt^2+h_\Sigma).
\]
\end{theorem}

\begin{proof}
Fix $m=n-1\ge2$. Constants in the estimates below may depend on $m$.

\subsection*{Contact of the boundaries and comparison of distances}

Over any compact time slab the future causal vectors normalized by Cauchy time still form a compact bundle of closed balls, with the null directions on the boundary sphere of each fiber. Thus neither the limit curve argument nor the use of minimality of the past set to exclude a null limit depends on the dimension. The existence theorem for minimal TIPs~\cite{GH} applies to any spacetime with a compact Cauchy hypersurface.

The product spacetime has dimension $n+1$, so a spacelike section transverse to the null generators has dimension $(n+1)-2=m$. This is both the dimension of the screen space of the null geodesic and the number of independent variables in the graph on the transversal in \eqref{eq:theta}. Thus the Raychaudhuri inequality and the bounds on the supporting cones with vertices to the future and to the past become
\[
 \theta'\le-\theta^2/m,\qquad
 \theta_{\rm future\ vertex}\ge-m/D,\qquad
 \theta_{\rm past\ vertex}\le m/D .
\]
When we replace the principal matrices of the two graphs by the common upper bound $A_*$, we use $0\le B\le C d_0 I$ to infer $\tr B\le m C d_0$. The error from the one-sided Hessian bounds is therefore still $O(d_0)$, with a constant that may grow with $m$.

Consider next the comparison on the annulus. Writing $X=\mathbf{y}-\mathbf{y}_0$, we have for the function $\phi$ of Section~\ref{sec:boundary}
\[
 -D^2\phi=e^{-\alpha|X|^2}(2\alpha I-4\alpha^2 X\otimes X).
\]
Estimating $\tr A$ and $A(X,X)$ separately for $\lambda_0 I\le A\le\Lambda I$ and taking the supremum gives
\[
 \mathcal P^+(-D^2\phi)\le(2m\Lambda\alpha-4\lambda_0\alpha^2|X|^2)e^{-\alpha|X|^2}.
\]
On the inner half of the annulus, $s_*/2\le|X|\le s_*$. We first take $\alpha$ large enough for the negative quadratic term to dominate the positive linear term and the lower order errors. We then take the amplitude of the comparison function sufficiently small. To pass from the almost everywhere inequality to the inequality for upper tests, semiconvexity again gives a local Lipschitz bound for the gradient map on the contact set. Both its domain and its range lie in Euclidean spaces of dimension $m$, so it maps sets of measure zero to sets of measure zero. The same choice of contact points is therefore possible.

The resulting common section is $C^{1,1}$. On an $m$-dimensional ball we can still solve the linear Dirichlet problems and apply interior Schauder estimates. The intervening maximum estimate requires the difference between the common graph and each comparison solution to lie locally in $W^{2,m}$. This holds since the former is $C^{1,1}$ and the latter is $C^2$ in the interior. As in Lemma~\ref{lem:contact}, the generators through the smooth section sweep out a common null patch. Repeating the transverse comparison through each point of this patch gives zero expansion there. The Raychaudhuri equation and the null convergence condition then force the squared norm of the shear on the entire screen space to vanish. The resulting totally geodesic null hypersurface is a product in the direction of the added line. Intersecting it with a level set of $z$ thus gives a smooth totally geodesic null hypersurface in $M$.

The cut $\Gamma=H\cap S$ on the early slice is now a compact connected manifold of dimension $m-1$. By Proposition~\ref{prop:early} it is the transverse intersection of two smooth hypersurfaces. In every dimension its smoothness follows directly from the contact argument above. Normalizing the future generator of the horizon to have the form $N+\nu$ gives the unit normal $\nu$ to $\Gamma$ in $S$. As in Section~\ref{sec:stability}, under a variation along $f\nu$ the first variation of this unit normal is $-D_\Gamma f$. Substitution in the two normal slots of $-K(\nu,\nu)$ again gives the drift term $2K(\nu,D_\Gamma f)$~\cite{GSchoen}. The principal eigenfunction result~\cite{AMS} applies on closed connected manifolds.

In $M$ the orthogonal complement of the tangent to a timelike geodesic also has dimension $m$. Thus at proper time $s$ from the vertex the expansion bound for the timelike distance spheres is $m/s$. Since we retain only half of the original segment, both numerators $6$ in \eqref{eq:twoBV} become $2m$. This changes only the constants in two error terms that vanish as the segment lengths tend to infinity.

\subsection*{Center manifold reduction on the cylinders}

Both cylinders $\Gamma\times\R_z$ have dimension $m$. Choose an integer $k>4+m/2$ and replace $H^8,H^6$ by $H^k,H^{k-2}$, respectively, in both center manifold reductions and in the asymptotic approximation of Section~\ref{sec:track}. On enlarged unit strips we have
\[
 H^k\hookrightarrow C^4,\qquad
 H^{k-2}\cdot H^{k-2}\subset H^{k-2}.
\]
The constants are independent of the axial position of the strip. In local coordinates the map taking a function to its second jet is bounded and linear from $H^k$ to a finite product of copies of $H^{k-2}$. Since $k-2>m/2$, composition with smooth functions and multiplication in this Sobolev algebra give the required smooth local map with values in $H^{k-2}$. By the first embedding, restriction of the graph to an interior section of the strip is continuous from $H^k$ to $C^4(\Gamma)$. Evaluation of the second $z$ derivative of the principal projection at the same section is also continuous.

On the principal component, inversion still requires only two integrations in one variable. On the complementary subspace, \eqref{eq:inv} and the Poincar\'e inequality give the same $H^1$ coercivity estimate. Applying interior elliptic estimates through order $k$ on successively smaller strips, squaring and summing gives the bound from $H^{k-2}$ to $H^k$, since the enlarged strips have bounded overlap. Conjugating the operator by the weight adds terms of order at most one, whose smooth coefficients, together with their derivatives through order $k-2$, are $O(\eta)$. We can therefore choose the required small weights once $k$ is fixed.

On the moving intervals of \eqref{eq:cutoff} use the square of the $H^k$ norm in the cutoff. Differentiation in the parameters again gives products of strip norms. The weight exponents add when we multiply the factors, and we estimate one factor in $\ell^2$ and the others in $\ell^\infty$. Thus we retain six derivatives in position and velocity. By reflection symmetry the resulting maps are even in the velocity, so as functions of the squared velocity they still admit $C^3$ extensions across zero. In particular, the residual estimate for the foliation obtained by restarting the scalar equation holds uniformly on the new compact cut.

The two extrema of the distance functions still depend only on the leaf parameter. Hence the one-dimensional comparison in Section~\ref{sec:scale} again gives a finite supremum. Transferring a maximizing sequence to the timelike tube, constructing the depth graphs and computing the linearization require only one transverse spatial direction and the additional flat $z$ direction. In the strictly stable case the cutoff error in Lemma~\ref{lem:shift-positive} is bounded by a constant times $\operatorname{vol}_{m-1}(\Gamma)/R$, which still tends to zero as $R\to\infty$.

\subsection*{Interior estimates in the critical case}

In four spacetime dimensions we passed in one step from $H^2$ to an interior $W^{2,4}$ estimate. In higher dimensions even an estimate at this exponent need not give continuity of the gradient. More importantly, at this stage we know only that the principal coefficients are bounded and measurable. To improve the integrability exponent by successive applications of the inverse Laplacian, we must first decide which exponents we shall use. Only then can we determine how close the principal matrix must be to the identity.

Set $p_0=2$. If $p_j<m$, take
\[
 \frac{1}{p_{j+1}}=\frac{1}{p_j}-\frac{1}{2m}.
\]
If $p_j=m$, take $p_{j+1}=2m$. Stop at the first $p_N>m$. This takes only finitely many steps, since the reciprocal of the exponent decreases by $1/(2m)$ at each step. For $p_j<m$ we have $p_{j+1}<mp_j/(m-p_j)$. For $p_j=m$ we use the embedding of $W^{1,m}$ into $L^q$ for each finite $q$. Applying the Sobolev embeddings to the function and its first derivatives on fixed nested balls gives
\[
 \|H\|_{W^{1,p_{j+1}}}\le C_j\|H\|_{W^{2,p_j}} .
\]

For each chosen $p$, let $C_p$ bound the norm of the Dirichlet inverse of the Laplacian on a Euclidean ball from $L^p$ to $W^{2,p}\cap W^{1,p}_0$. We use norms scaled to the radius of the ball, with $C_p$ also controlling the second derivatives of the solution. In normal coordinates for the product metric, on balls of radius $\varrho$ less than a uniform normal radius, the principal matrix of the modified equation satisfies
\[
 \|a-I\|_\infty\le C(\delta+\varrho^2),
\]
where the $O(\delta)$ term comes from the flux derivative estimate of Section~\ref{sec:middle} and the $O(\varrho^2)$ term from the normal coordinate expansion of the inverse metric. Now choose $\delta$ and $\varrho$ once and for all so that
\[
  \left(\max_{0\le j\le N} C_{p_j}\right) C(\delta+\varrho^2)<\tfrac12.
\]
By compactness of the cut and invariance under axial translations, we can make this choice before fixing the lower end of the cylinder, independently of the height $R$ of its upper end.

The comparison of boundary traces, monotone iteration and difference quotient argument of Section~\ref{sec:middle} use only $L^2$ estimates and uniform bounds on the coefficients. Thus for a solution $H$ on a finite cylinder, take concentric balls $B_0\Subset B_{\rm out}$ of radii at most $\varrho$ in a single normal coordinate chart away from the two ends. We have
$\|H\|_{W^{2,2}(B_0)}\le C\|H\|_{L^2(B_{\rm out})}$.
Choose concentric balls $B_N\Subset\cdots\Subset B_0$ with fixed positive distances between successive boundary spheres. Take smooth cutoffs $\chi_j$ compactly supported in $B_j$ and equal to one on $B_{j+1}$.

Suppose we have the $W^{2,p_j}$ estimate on $B_j$. Writing the equation in nondivergence form and using the linear growth of its right-hand side in the function and its gradient, we obtain
\[
 \begin{split}
 a:D^2(\chi_j H)&=f_j,\\
 \|f_j\|_{L^{p_{j+1}}(B_j)}
 &\le C_j\|H\|_{W^{1,p_{j+1}}(B_j)}
 \le C'_j\|H\|_{W^{2,p_j}(B_j)} .
 \end{split}
\]
Here $D^2$ denotes the coordinate Hessian. We have included the first-order terms involving the Christoffel symbols in $f_j$. The derivatives falling on $\chi_j$ also leave at most one derivative on $H$.

Evaluate $a$ at the given solution and regard it as a fixed measurable matrix. By our choice of $\delta,\varrho$, the map
$y\mapsto\Delta_D^{-1}(f_j+(I-a):D^2y)$
has contraction constant less than $1/2$ in both Dirichlet spaces, at exponents $p_j$ and $p_{j+1}$. Since $B_j$ is bounded, the fixed point at the higher exponent also belongs to the space at the lower exponent and still has zero trace. At exponent $p_j$ we already have the fixed point $\chi_j H$, so the two agree by uniqueness. This gives the $W^{2,p_{j+1}}$ estimate for $H$ on $B_{j+1}$. Iterating and applying Morrey's inequality yields
\[
 \|H\|_{W^{2,p_N}(B_N)}+
 \|H\|_{C^{1,1-m/p_N}(B_N)}
 \le C\|H\|_{L^2(B_{\rm out})}.
\]
The constant $C$ involves only finitely many cutoffs fixed in advance and is independent of both the axial position of the ball and the upper height $R$.

Since $0\le H\le v$ and $v$ tends uniformly to zero, on sufficiently high interior balls a fixed distance from the ends, $H$ and $DH$ are small enough that the cutoff is inactive. Localizing again on balls compactly contained in this region, we obtain decay through order $k$ by the same Dirichlet argument and interior Schauder estimates as in Proposition~\ref{prop:middle}. As $R\to\infty$, take a diagonal subsequence on compact sets away from the moving upper end. A finite covering of each unit strip by interior balls then gives the $H^k$ decay needed for the asymptotic approximation.

\subsection*{Harnack estimates and the two-dimensional cylinder}

We used Harnack estimates twice in Section~\ref{sec:middle}. First we applied the weak Harnack inequality to determine whether either of the two nonnegative differences, if zero at a point, must vanish everywhere. We then used the Harnack inequality for the positive solution $w$ to bound its values on a whole strip by its positive projection on a single section.

For $m>2$ the equations remain uniformly elliptic, the coefficients are bounded and the source terms vanish. We may therefore take any data exponent $q>m$ in the Harnack estimates~\cite{GT}. In the weak Harnack inequality we may again use the exponent $1$, which is strictly less than $m/(m-2)$. In both estimates we take each ball small enough that its fourfold enlargement lies in a coordinate patch of the open half-cylinder. Since the cut is compact and connected, finitely many such balls suffice for the required Harnack chain.

For $m=2$, that is, $n=3$, we can take $k=6$ and $(p_0,p_1)=(2,4)$. Indeed, on a disk in the plane, $W^{1,2}$ embeds into $L^4$ and $W^{2,4}$ into $C^{1,1/2}$. We can obtain both Harnack estimates directly from the three-dimensional case, avoiding any endpoint exponent.

In local coordinates, absorb the volume density into the coefficients and write the weak equation or inequality in Euclidean divergence form. Introduce an additional variable $y$ and extend the function and all coefficients independently of $y$. Adjoin a diagonal block $1$ to the principal matrix and a zero component to each of the two drift vectors. Since the $y$ derivative of the extended function vanishes, we can first integrate a compactly supported three-dimensional test function in $y$ and then use the original two-dimensional weak equation or inequality. Fubini's theorem gives the required three-dimensional weak formulation. Ellipticity remains uniform.

Take a three-dimensional ball of radius $4s$ whose projection lies in the coordinate disk. On this ball take $q=4$ and the weak Harnack exponent $1<3$. In the concentric ball of radius $2s$, each vertical chord over the disk of radius $s$ has length at least $2\sqrt3\,s$. Thus for a nonnegative function the average on the ball of radius $2s$ is bounded below by a fixed positive multiple of the average on the disk of radius $s$. On the other hand, the infimum on the ball of radius $s$ equals the infimum on the corresponding disk. If the function vanishes at the center, the three-dimensional weak Harnack inequality therefore forces it to vanish throughout the smaller disk. For a positive solution the same extension preserves both the supremum and the infimum when we project the inner ball onto the disk, giving the ordinary Harnack inequality as well. This covers the case of a one-dimensional cut $\Gamma$.

\subsection*{Completion of the proof}

With these strip norms, the inverse on the space with a one-sided weight and the global matching estimate of Section~\ref{sec:track} still apply. By the Harnack chain and interior Schauder estimates the positive scalar projection still controls the second jet of the solution. The rest of the argument involves a two-dimensional system of ordinary differential equations, whatever the value of $m$. In particular, to make the orbit turn in finite time we still choose a regular value of a real function of one real variable. The uniform estimates on the compact cut then give the two strict barriers of \eqref{eq:strict}. The sliding argument of Proposition~\ref{prop:shift-critical} gives a fixed positive translation, contradicting \eqref{eq:order} as in Section~\ref{sec:end}. The supremum is thus attained, and Proposition~\ref{prop:hit} gives a timelike line. Applying the Lorentzian splitting theorem~\cite{GV} and projecting the compact Cauchy hypersurface along the timelike product lines onto the spatial factor completes the proof.
\end{proof}

\paragraph{Two spacetime dimensions.}
For the existence of timelike lines in low dimensions see Ehrlich and Galloway~\cite{EG}. In a two-dimensional spacetime a cut of a horizon by a spacelike Cauchy hypersurface is zero-dimensional. We can deduce splitting directly from the four-dimensional theorem without having to define a stability operator on such a cut.

Let $(M^2,g)$ satisfy the hypotheses above and take its metric product with a flat two-torus. A Cauchy temporal function on $M$ lifts to a function with timelike gradient on the product. If its values along an inextendible causal curve were bounded in one time direction, a tail of that curve would be confined to the product of a compact slab and the torus. This would contradict strong causality, which follows from the existence of the temporal function. The lifted function is therefore a Cauchy temporal function with compact levels. A timelike geodesic in the product projects to a timelike geodesic in $M$, and its torus component is also a complete geodesic. Hence the product is timelike geodesically complete. By flatness of the torus, the Ricci tensor of the product evaluated on a timelike vector equals the Ricci tensor of $M$ evaluated on its timelike projection. Thus the timelike convergence condition holds as well.

By Theorem~\ref{thm:main} the product contains a unit-speed timelike line. Let $c$ denote the constant speed of its torus component. If $c>0$, the projection to $M$ of a segment of parameter length $L$ has proper time $L\sqrt{1+c^2}$. Keep this projection fixed and replace the torus component by a shortest arc traversed at constant speed between the same endpoints. Its length is at most the torus diameter $D_{\rm tor}$. When $cL>D_{\rm tor}$ the new curve is timelike and has proper time at least $\sqrt{L^2(1+c^2)-D_{\rm tor}^2}>L$, contrary to maximality. Thus $c=0$. The projection to $M$ is itself a timelike line, since any longer competitor in $M$ would lift at the fixed torus point to a longer competitor in the product. Applying the Lorentzian splitting theorem~\cite{GV} on $M$ and using compactness of the Cauchy hypersurface, we conclude that $M$ is a flat product of a timelike line and a compact connected one-dimensional Riemannian manifold.

\section*{Author contributions and use of AI}
Rong-Zhen Guo and Bao-Zong Wang jointly conceived and led the project and shaped the exposition of the proof. They designed the verification strategy, combining formalization of key steps in Lean with independent review of the remaining arguments.

OpenAI models, including GPT-6.3 Astra, autonomously explored proof strategies and developed substantial parts of the argument. They also formalized selected steps in Lean and helped draft and revise the paper. Google Gemini assisted with mathematical review, editing and figure preparation. The authors take full responsibility for the paper.

\section*{Code availability}
The repository at \url{https://github.com/GRZealot/bartnik-splitting} contains the manuscript and its source files, two Lean projects formalizing selected arguments in the four-dimensional proof, and scripts for reproducing the checks. The accompanying guide relates the Lean statements to the proof and specifies which geometric and analytic results they take as hypotheses.

\phantomsection
\addcontentsline{toc}{section}{References}
\bibliographystyle{abbrv}
\bibliography{Bartnik_proof_note}
\end{document}